\documentclass[pdflatex,sn-mathphys-num]{sn-jnl}

\usepackage{graphicx}%
\usepackage{multirow}%
\usepackage{amsmath,amssymb,amsfonts}%
\usepackage{amsthm}%
\usepackage{mathrsfs}%
\usepackage[title]{appendix}%
\usepackage{xcolor}%
\usepackage{textcomp}%
\usepackage{manyfoot}%
\usepackage{booktabs}%
\usepackage{listings}%

\theoremstyle{thmstyleone}%
\theoremstyle{thmstyletwo}%

\theoremstyle{thmstylethree}%

\newcommand{\Msun}{\ensuremath{\,{\rm M}_\odot}}                  
\newcommand{\Teff}{\ensuremath{T_{\rm eff}}}                      
\newcommand{\logg}{\ensuremath{\log g}}                           
\newcommand{\as}{\ensuremath{^{\prime\prime}}}                    
\newcommand{\FeH}{\ensuremath{\left[{\rm Fe}/{\rm H}\right]}}     
\newcommand{\plato}{PLATO}                                        
\newcommand{\corot}{\textit{CoRoT}}                               
\newcommand{\kepler}{\textit{Kepler}}                             
\newcommand{\tess}{TESS}                                          
\newcommand{\gaia}{\textit{Gaia}}                                 
\newcommand{\authors}[1]{}
\newcommand{\ion}[2]{#1\,{\sc #2}}

\begin{document}

\title[PLATO Multiple Star Working Group]{The PLATO Multiple Star Working Group (MSWG)}


\author[1]{\fnm{J.}         \sur{Southworth}}\email{taylorsouthworth@gmail.com} 
\author[2]{\fnm{V.}         \sur{Bak{\i}\c{s}}}                                 
\author[3,4]{\fnm{\"O.}     \sur{Ba\c{s}t\"urk}}                                
\author[5,6]{\fnm{P. G.}    \sur{Beck}}                                         
\author[7,8]{\fnm{D. M.}    \sur{Bowman}}                                       
\author[9]{\fnm{D.}         \sur{Brito de Freitas}}                             
\author[10]{\fnm{K.}        \sur{Brogaard}}                                     
\author[11]{\fnm{L.}        \sur{Bugnet}}                                       
\author[12]{\fnm{J. A.}     \sur{Caballero}}                                    
\author[13]{\fnm{\"O.}      \sur{\c{C}ak{\i}rl{\i}}}                            
\author[14]{\fnm{S. L.}     \sur{Casewell}}                                     
\author[15]{\fnm{A. S.}     \sur{Chaturvedi}}                                   
\author[16]{\fnm{E.-P.}     \sur{Christopoulou}}                                
\author[17]{\fnm{P. C.}     \sur{Clark}}                                        
\author[18]{\fnm{N.}        \sur{Cuello}}                                       
\author[19,20]{\fnm{M. S.}  \sur{Cunha}}                                        
\author[21,22]{\fnm{D. R.}  \sur{Czavalinga}}                                   
\author[5,6]{\fnm{H. J.}    \sur{Deeg}}                                         
\author[23]{\fnm{D.}        \sur{de Martino}}                                   
\author[24,21]{\fnm{A.}     \sur{Derekas}}                                      
\author[5,6]{\fnm{A.}       \sur{Escorza}}                                      
\author[25,26]{\fnm{M.}     \sur{Emilio}}                                       
\author[27,28]{\fnm{C. I.}  \sur{Eze}}                                          
\author[29]{\fnm{A.}        \sur{Gallenne}}                                     
\author[12]{\fnm{M. C.}     \sur{G\'alvez Ortiz}}                               
\author[30]{\fnm{R. A.}     \sur{Garc\'{\i}a}}                                  
\author[31]{\fnm{A.}        \sur{Garc\'{\i}a Hern\'andez}}                      
\author[32]{\fnm{K.}        \sur{Gazeas}}                                       
\author[33]{\fnm{K. G.}     \sur{He{\l}miniak}}                                 
\author[13]{\fnm{B.}        \sur{Hoyman}}                                       
\author[34]{\fnm{S.}        \sur{Hubrig}}                                       
\author[35]{\fnm{V. D.}     \sur{Ivanov}}                                       
\author[34]{\fnm{S. P.}     \sur{J\"arvinen}}                                   
\author[36]{\fnm{V. M.}     \sur{Kalari}}                                       
\author[13]{\fnm{B.}        \sur{Kalomeni}}                                     
\author[37]{\fnm{K.}        \sur{Kaplan}}                                       
\author[38,39]{\fnm{V.}     \sur{Kostov}}                                       
\author[ 1]{\fnm{A. C.}     \sur{Kutluay}}                                      
\author[40]{\fnm{G.}        \sur{Li}}                                           
\author[41]{\fnm{A.}        \sur{Liakos}}                                       
\author[42]{\fnm{L.}        \sur{Mahy}}                                         
\author[43,44]{\fnm{L.}     \sur{Mancini}}                                      
\author[45]{\fnm{F.}        \sur{Marcadon}}                                     
\author[1]{\fnm{P. F. L.}   \sur{Maxted}}                                       
\author[46,5]{\fnm{J.}      \sur{Merc}}                                         
\author[47,44]{\fnm{T.}     \sur{Merle}}                                        
\author[48]{\fnm{N. J.}     \sur{Miller}}                                       
\author[31]{\fnm{G. M.}     \sur{Mirouh}}                                       
\author[49]{\fnm{A.}        \sur{Miszuda}}                                      
\author[21,22]{\fnm{T.}     \sur{Mitnyan}}                                      
\author[1]{\fnm{A.}         \sur{Moharana}}                                     
\author[40]{\fnm{S. J.}     \sur{Murphy}}                                       
\author[50]{\fnm{Y.}        \sur{Naz\'e}}                                       
\author[13]{\fnm{S.}        \sur{Ok}}                                           
\author[1]{\fnm{S. P.}      \sur{Overall}}                                      
\author[13]{\fnm{O.}        \sur{\"Ozdarcan}}                                   
\author[33]{\fnm{G. N.}     \sur{Pawar}}                                        
\author[51]{\fnm{I.}        \sur{Pelisoli}}                                     
\author[52]{\fnm{K.}        \sur{Penev}}                                        
\author[34,53]{\fnm{K.}     \sur{Poppenhaeger}}                                 
\author[38]{\fnm{B. P.}     \sur{Powell}}                                       
\author[54,55]{\fnm{A.}     \sur{Rebassa-Mansergas}}                            
\author[56]{\fnm{D. F.}     \sur{Rocha}}                                        
\author[57,47]{\fnm{S.}     \sur{Rosu}}                                         
\author[71]{\fnm{G.}        \sur{Rojas Garc\'ia}}                               
\author[58,59,60]{\fnm{N. Z.}  \sur{Rui}}                                       
\author[61]{\fnm{V.}        \sur{Schaffenroth}}                                 
\author[1]{\fnm{B.}         \sur{Smalley}}                                      
\author[62]{\fnm{K. G.}     \sur{Stassun}}                                      
\author[63]{\fnm{D. J.}     \sur{Stevens}}                                      
\author[31]{\fnm{J. C.}     \sur{Su\'arez}}                                     
\author[64]{\fnm{M. I.}     \sur{Swayne}}                                       
\author[65]{\fnm{L.}        \sur{Szabados}}                                     
\author[65,66]{\fnm{R.}     \sur{Szab\'o}}                                      
\author[67,68]{\fnm{J. S.}  \sur{Thomsen}}                                      
\author[69]{\fnm{G.}        \sur{Traven}}                                       
\author[8]{\fnm{M.}         \sur{Uzundag}}                                      
\author[70,55]{\fnm{M.}     \sur{Veresvarska}}                                  
\author[13]{\fnm{M.}        \sur{Yard{\i}mc{\i}}}                               
\author[13]{\fnm{K.}        \sur{Yakut}}                                        
\author[13]{\fnm{M.}        \sur{Y{\i}ld{\i}z}}                                 

\affil[1]{\orgdiv{Astrophysics Group}, \orgname{Keele University}, \orgaddress{\city{Staffordshire}, \postcode{ST5 5BG}, \country{UK}}}                                                                
\affil[2]{\orgdiv{Space Sciences and Technologies Dept.}, \orgaddress{\orgname{Akdeniz University}, \city{Antalya}, \postcode{07058}, \country{T\"urkiye}}}                                            
\affil[3]{\orgdiv{Faculty of Science, Astronomy \& Space Sciences}, \orgname{Ankara University}, \orgaddress{\street{Emniyet Mahallesi, D\"ogol Caddesi, Yenimahalle}, \city{Ankara}, \postcode{TR-06560}, \country{T\"urkiye}}} 
\affil[4]{\orgname{INAF - Osservatorio Astronomico di Padova}, \orgaddress{\street{Vicolo dell'Osservatorio, 5}, \city{Padova}, \postcode{35122}, \country{Italy}}} 
\affil[5]{\orgname{Instituto de Astrof\'{\i}sica de Canarias}, \orgaddress{\city{La Laguna, Tenerife}, \postcode{E-38205}, \country{Spain}}}                                                           
\affil[6]{\orgdiv{Departamento de Astrof\'{\i}sica}, \orgname{Universidad de La Laguna}, \orgaddress{\city{La Laguna, Tenerife}, \postcode{E-38206}, \country{Spain}}}                                 
\affil[7]{\orgdiv{School of Mathematics, Statistics and Physics}, \orgname{Newcastle University}, \orgaddress{\city{Newcastle upon Tyne}, \postcode{NE1 7RU}, \country{UK}}}                           
\affil[8]{\orgdiv{Institute of Astronomy}, \orgname{KU Leuven}, \orgaddress{\street{Celestijnenlaan 200D}, \city{Leuven}, \postcode{3001}, \country{Belgium}}}                                         
\affil[9]{\orgdiv{Department of Physics}, \orgname{Federal University of Cear\'a}, \orgaddress{\city{Campus do Pici, Fortaleza, Cear\'a}, \postcode{60455-900}, \country{Brazil}}}                     
\affil[10]{\orgdiv{Stellar Astrophysics Centre, Department of Physics \& Astronomy}, \orgname{Aarhus University}, \orgaddress{\street{Ny Munkegade 120}, \postcode{8000}, \city{Aarhus C}, \country{Denmark}}}        
\affil[11]{\orgname{Institute of Science and Technology Austria (ISTA)}, \orgaddress{\country{Austria}}}                                                                                                
\affil[12]{\orgdiv{Centro de Astrobiolog\'ia, CSIC-INTA}, \orgname{European Space Astronomy Centre}, \orgaddress{\street{Camino Bajo del Castillo s/n}, \city{28692 Villanueva de la Ca\~nada, Madrid}, \country{Spain}}} 
\affil[13]{\orgdiv{Department of Astronomy and Space Sciences, Faculty of Science}, \orgname{Ege University}, \orgaddress{\street{35100 Bornova}, \city{\.Izmir}, \country{T\"urkiye}}}                 
\affil[14]{\orgdiv{School of Physics and Astronomy}, \orgname{University of Leicester}, \orgaddress{\street{University Road}, \city{Leicester}, \postcode{LE1 7RH}, \country{UK}}}                      
\affil[15]{\orgdiv{Center for High Angular Resolution Astronomy and Department of Physics and Astronomy}, \orgname{Georgia State University}, \orgaddress{\street{P.O. Box 5060}, \city{Atlanta}, \postcode{GA 30302-5060}, \country{USA}}}             
\affil[16]{\orgdiv{Department of Physics}, \orgname{University of Patras}, \orgaddress{\city{Patras}, \postcode{GR-26504}, \country{Greece}}}              
\affil[17]{\orgdiv{School of Physics and Astronomy}, \orgname{Cardiff University}, \orgaddress{\street{Queen's Buildings, The Parade}, \city{Cardiff}, \postcode{CF24 3AA}, \country{UK}}}              
\affil[18]{\orgname{University of Grenoble Alpes}, \orgaddress{\street{CNRS, IPAG}, \city{38000 Grenoble}, \country{France}}}                                                                           
\affil[19]{\orgdiv{Instituto de Astrof\'isica e Ci\^encias do Espa\c{c}o}, \orgname{Universidade do Porto CAUP}, \orgaddress{\street{Rua das Estrelas}, \city{Porto}, \postcode{P-PT4150-762}, \country{Portugal}}}    
\affil[20]{\orgdiv{Departamento de F\'{\i}sica}, \orgname{Universidade de Coimbra}, \orgaddress{\city{Coimbra}, \postcode{3004-516}, \country{Portugal}}}                                               
\affil[21]{\orgdiv{HUN–REN–SZTE Stellar Astrophysics Research Group}, \orgaddress{\street{H-6500 Baja}, \city{Szegedi \'ut}, \postcode{Kt. 766}, \country{Hungary}}}                                    
\affil[22]{\orgdiv{Department of Experimental Physics}, \orgname{University of Szeged}, \orgaddress{\street{H-6720 Szeged}, \city{D\'om t\'er 9}, \country{Hungary}}}                                   
\affil[23]{\orgdiv{INAF}, \orgname{Osservatorio Astronomico di Capodimonte}, \orgaddress{\street{Salita Moiariello 16}, \city{Naples}, \postcode{80131}, \country{Italy}}}                              
\affil[24]{\orgname{ELTE E\"otv\"os Lor\'and University, Gothard Astrophysical Observatory}, \orgaddress{\street{Szent Imre H. u. 112.}, \city{Szombathely}, \postcode{H-9700}, \country{Hungary}}}     
\affil[25]{\orgname{Universidade Estadual de Ponta Grossa}, \orgaddress{\street{Avenida Carlos Cavalcanti 4748}, \city{Ponta Grossa}, \postcode{PR 84030-900}, \country{Brazil}}}                       
\affil[26]{\orgname{Observat\'orio Nacional, R. Gen. Jos\'e Cristino}, \orgaddress{\street{77 Vasco da Gama}, \city{Rio de Janeiro}, \postcode{RJ 20921-400}, \country{Brazil}}}                        
\affil[27]{\orgdiv{Nicolaus Copernicus Astronomical Center}, \orgname{Polish Academy of Sciences}, \orgaddress{\street{ul. Bartycka 18}, \city{Warsaw}, \postcode{00-716}, \country{Poland}}}           
\affil[28]{\orgdiv{Department of Physics and Astronomy}, \orgname{University of Nigeria},  \orgaddress{\city{Nsukka}, \country{Nigeria}}}                                                               
\affil[29]{\orgdiv{Instituto de Alta Investigaci\'on}, \orgname{Universidad de Tarapac\'a}, \orgaddress{\street{Casilla 7D}, \city{Arica}, \country{Chile}}}                                            
\affil[30]{\orgdiv{Universit\'e Paris-Saclay}, \orgname{Universit\'e Paris Cit\'e}, \orgaddress{\street{CEA, CNRS, AIM}, \city{Gif-sur-Yvette}, \postcode{91191}, \country{France}}}                    
\affil[31]{\orgdiv{Departamento de F\'{\i}sica Te\'orica y del Cosmos}, \orgname{Universidad de Granada}, \orgaddress{\city{Granada}, \postcode{18071}, \country{Spain}}}                               
\affil[32]{\orgdiv{Section of Astrophysics, Astronomy and Mechanics, Department of Physics}, \orgname{National and Kapodistrian University of Athens}, \orgaddress{\street{GR-15784 Zografos}, \city{Athens}, \country{Greece}}} 
\affil[33]{\orgdiv{Nicolaus Copernicus Astronomical Center}, \orgname{Polish Academy of Sciences}, \orgaddress{\street{ul. Rabia\'nska 8}, \city{Toru\'n}, \postcode{87-100}, \country{Poland}}}        
\affil[34]{\orgname{Leibniz-Institut f\"ur Astrophysik Potsdam (AIP)}, \orgaddress{\street{An der Sternwarte 16}, \city{Potsdam}, \postcode{14482}, \country{Germany}}}                                 
\affil[35]{\orgname{European Southern Observatory}, \orgaddress{\street{Karl-Schwarzschild-Strasse 2}, \city{Garching bei M\"unchen}, \postcode{D-85748}, \country{Germany}}}                           
\affil[36]{\orgdiv{Gemini Observatory}, \orgname{NSF NOIRLab}, \orgaddress{\street{Casilla 603}, \city{La Serena}, \country{Chile}}}                                                                    
\affil[37]{\orgdiv{Department of Aerospace Engineering}, \orgname{Sivas Science and Technology University}, \orgaddress{\city{Sivas}, \postcode{58000}, \country{T\"urkiye}}}                           
\affil[38]{\orgname{NASA Goddard Space Flight Center}, \orgaddress{\city{Greenbelt}, \postcode{MD 20771}, \country{USA}}}                                                                               
\affil[39]{\orgname{SETI Institute}, \orgaddress{\street{339 Bernardo Ave, Suite 200}, \city{Mountain View}, \postcode{CA 94043}, \country{United States}}}                                             
\affil[40]{\orgdiv{Centre for Astrophysics}, \orgname{University of Southern Queensland}, \orgaddress{\city{Toowoomba}, \postcode{QLD 4350}, \country{Australia}}}                                      
\affil[41]{\orgdiv{Institute for Astronomy, Astrophysics, Space Applications and Remote Sensing}, \orgname{National Observatory of Athens}, \orgaddress{\street{Metaxa \& Vas. Pavlou St.}, \city{Penteli, Athens}, \postcode{GR15236}, \country{Greece}}}      
\affil[42]{\orgname{Royal Observatory of Belgium}, \orgaddress{\street{Avenue Circulaire 3}, \city{Brussels}, \postcode{1180}, \country{Belgium}}}                                                      
\affil[43]{\orgdiv{Department of Physics}, \orgname{University of Rome ``Tor Vergata''}, \orgaddress{\street{Via della Ricerca Scientifica 1}, \city{Rome}, \postcode{00133}, \country{Italy}}}          
\affil[44]{\orgname{INAF - Turin Astrophysical Observatory}, \orgaddress{\street{via Osservatorio 20}, \city{Pino Torinese}, \postcode{10025}, \country{Italy}}}                                         
\affil[45]{\orgname{Private Researcher, Orl\'eans, France}}                                                                                                                                             
\affil[46]{\orgdiv{Astronomical Institute}, \orgname{Charles University}, \orgaddress{\street{V Hole\v{s}ovi\v{c}k{\'a}ch 2}, \city{Prague}, \postcode{18000}, \country{Czech Republic}}}               
\affil[47]{\orgdiv{BLU-ULB, Institut d'Astronomie et d'Astrophysique}, \orgname{Universit\'e Libre de Bruxelles}, \orgaddress{\street{Bvd du Triomphe}, \city{Bruxelles}, \postcode{CP 226}, \country{Belgium}}}    
\affil[48]{\orgdiv{Department of Physics and Astronomy}, \orgname{Uppsala University}, \orgaddress{\street{Box 524}, \city{SE-751 20 Uppsala}, \country{Sweden}}}                                       
\affil[49]{\orgdiv{Astronomical Institute}, \orgname{University of Wroc{\l}aw}, \orgaddress{\street{Kopernika 11}, \city{Wroc{\l}aw}, \postcode{PL 51-622}, \country{Poland}}}                          
\affil[50]{\orgdiv{Groupe d'Astrophysique des Hautes Energies, STAR}, \orgname{Universit\'e de Li\`ege}, \orgaddress{\street{B5c, All\'ee du 6 Ao\^ut 19c}, \city{Li\`ege}, \postcode{4000}, \country{Belgium}}}      
\affil[51]{\orgdiv{Department of Physics}, \orgname{University of Warwick}, \orgaddress{\street{Gibbet Hill Road}, \city{Coventry}, \postcode{CV4 7AL}, \country{UK}}}                                  
\affil[52]{\orgdiv{Department of Physics}, \orgname{The University of Texas at Dallas}, \orgaddress{\street{800 W. Campbell Rd.}, \city{Richardson}, \postcode{TX 75080-3021}, \country{USA}}}          
\affil[53]{\orgdiv{Institute of Physics and Astronomy}, \orgname{University of Potsdam}, \orgaddress{\street{Karl-Liebknecht-Str. 24-25}, \city{Potsdam-Golm}, \postcode{14467}, \country{Germany}}}    
\affil[54]{\orgdiv{Departament de F\'isica}, \orgname{Universitat Polit\`ecnica de Catalunya}, \orgaddress{\street{c/Esteve Terrades 5}, \city{Castelldefels}, \postcode{08860}, \country{Spain}}}      
\affil[55]{\orgname{Institut d'Estudis Espacials de Catalunya (IEEC)}, \orgaddress{\street{c/Esteve Terradas, 1, Edifici RDIT}, \city{Castelldefels}, \postcode{08860}, \country{Spain}}}               
\affil[56]{\orgname{Laborat\'orio Nacional de Astrof\'{\i}sica}, \orgaddress{\street{Rua Estados Unidos 154}, \city{Itajub\'a}, \postcode{37504-364}, \country{Brazil}}}                                
\affil[57]{\orgdiv{Department of Astronomy}, \orgname{University of Geneva}, \orgaddress{\street{Chemin Pegasi 51}, \city{}Versoix, \postcode{1290}, \country{Switzerland}}}                            
\affil[58]{\orgdiv{Department of Astrophysical Sciences}, \orgname{Princeton University}, \orgaddress{\street{4 Ivy Lane}, \city{Princeton}, \postcode{NJ 08544}, \country{USA}}}                       
\affil[59]{\orgdiv{Center for Interdisciplinary Exploration and Research in Astrophysics (CIERA)}, \orgname{Northwestern University}, \orgaddress{\street{1800 Sherman Ave.}, \city{Evanston}, \postcode{IL 60201}, \country{USA}}}   
\affil[60]{NASA Hubble Fellow}
\affil[61]{\orgname{Th\"uringer Landessternwarte Tautenburg}, \orgaddress{\street{Sternwarte 5}, \city{Tautenburg}, \postcode{D-07778}, \country{Germany}}}                                             
\affil[62]{\orgdiv{Department of Physics \& Astronomy}, \orgname{Vanderbilt University}, \orgaddress{\city{Nashville}, \postcode{TN 37235}, \country{USA}}}                                             
\affil[63]{\orgdiv{Department of Physics \& Astronomy}, \orgname{University of Minnesota Duluth}, \orgaddress{\street{1023 University Drive}, \city{Duluth}, \postcode{MN 55812-3009}, \country{USA}}}  
\affil[64]{\orgdiv{SUPA, School of Physics and Astronomy}, \orgname{University of Glasgow}, \orgaddress{\street{Kelvin Building}, \city{Glasgow}, \postcode{G12 8QQ}, \country{UK}}}                    
\affil[65]{\orgdiv{HUN-REN CSFK}, \orgname{Konkoly Observatory}, \orgaddress{\street{Konkoly Thege M. \'ut 15-17}, \city{Budapest}, \postcode{H-1121}, \country{Hungary}}}                              
\affil[66]{\orgname{MTA–HUN-REN CSFK Lend\"ulet ``Momentum'' Stellar Pulsation Research Group, Konkoly}, \orgaddress{\street{Thege M. \'ut 15-17}, \city{Budapest}, \postcode{H-1121}, \country{Hungary}}}    
\affil[67]{\orgname{Max Planck Institute for Astrophysics}, \orgaddress{\street{Karl-Schwarzschild-Stra{\ss}e 1}, \city{Garching bei M\"unchen}, \postcode{85748}, \country{Germany}}}
\affil[68]{\orgdiv{Department of Physics and Astronomy ``Augusto Righi''}, \orgname{University of Bologna}, \orgaddress{\street{via Gobetti 93/2}, \city{Bologna}, \postcode{40129}, \country{Italy}}}  
\affil[69]{\orgdiv{Faculty of Mathematics and Physics}, \orgname{University of Ljubljana}, \orgaddress{\street{Jadranska 19}, \city{Ljubljana}, \postcode{1000}, \country{Slovenia}}}                   
\affil[70]{\orgname{Institute of Space Sciences (ICE, CSIC)}, \orgaddress{\street{Campus UAB, Carrer de Can Magrans s/n}, \city{Barcelona}, \postcode{E-08193}, \country{Spain}}}                       
\affil[71]{\orgname{Instituto de Matem\'atica, F\'{\i}sica y Estad\'{\i}stica, Facultad de Ingenier\'{\i}a y Negocios}, \orgname{Universidad de las Am\'ericas}, \orgaddress{\street{Avenida Jorge Alessandri Rodr\'{\i}guez 1160}, \city{Sede Concepci\'on}, \postcode{4090940}, \country{Chile}}} 


\abstract{\plato\ (PLAnetary Transits and Oscillations) is an upcoming space mission to identify rocky planets by detecting transits in the light curves of solar-type host stars. It is scheduled for launch by ESA in April 2027, will travel to the second Lagrangian point in the Sun-Earth system, and will initially observe a single large field in the southern hemisphere for at least two years. The high-precision time-series photometry obtained by \plato\ will be transformative for many other areas of astrophysics, in particular the study of binary and multiple star systems. The \plato\ Multiple Star Working Group (MSWG) is the substantiation of Work Package 161\,000, part of the Complementary Science set of work packages. The MSWG will co-ordinate work on all types of binary and multiple star systems, covering a wide range of evolutionary phases and addressing a large number of distinct science goals. In this work we introduce the MSWG, explain its relation to the wider \plato\ mission and consortium, discuss the observable effects of multiplicity, and comprehensively outline the science goals that may be addressed using observations from \plato.}




\maketitle

\section{Introduction}

\authors{JSouthworth}

Binary and multiple stars are ubiquitous. The brightest star in the night sky (Sirius) is a binary system containing an A0-1\,Vm star and a white dwarf. The closest stellar system ($\alpha$\,Cen) contains three stars (A, B and Proxima Cen), the second-closest system is Barnard's star and its planetary system, and the third-closest (Luhman 16) is composed of two brown dwarfs.

The first catalogue of binary stars was produced in 1654 by Giovanni Battista Hodierna \citep{2024MNRAS.533.3379G}; the first suggestion that stars in binaries and/or open clusters are gravitationally bound came from the Revd.\ John Michell in 1767 \citep{Michell1767rspt}; and the first observation of orbital motion outside our solar system was by William Herschel in 1803 \citep{Herschel1803rspt}. The explanation of eclipses was put forward by John Goodricke in 1783 \citep{Goodricke1783}, but observations of eclipses can be dated back to those of Algol ($\beta$\,Per) in the Ancient Cairo Calendar around 1200 BCE \citep{JetsuPorceddu15plos}.

Binarity is a natural outcome of star formation \citep{Bate19mn}, after which dynamical and tidal effects act to modify the periods, eccentricities and orientations of their orbits. As a result, every population of stars -- resolved or unresolved -- contains binaries (and higher-order multiples) whose properties have been dictated by the star formation process and subsequently modified by dynamical evolution. Studies of stellar populations must account for this \citep{2017PASA...34...58E,2025ApJS..276...16W} or risk being wrong.

Binary stars are also useful: they present vital opportunities to understand the formation and evolution of stars. Measuring orbital motion is our primary way to determine stellar masses \citep{Serenelli2021}; eclipses are a direct route to measuring stellar radii \citep{Torres2010} and thus densities and surface gravities \citep{Me+04mn3}; and knowledge of the radii of stars in binary systems can be used to determine their effective temperatures precisely and accurately \citep{Miller++20mn}. Comparing these properties to theoretical models allows the models to be critiqued and the absolute ages of stars to be inferred.

Binary evolution makes a wide variety of weird and wonderful objects, including many impossible through single-star evolution. The presence of a companion can cause mass transfer, mass loss, and the redistribution of angular momentum. This results in the formation of contact binaries, common envelopes, post-common-envelope-binaries, cataclysmic variables, X-ray binaries, black-hole binaries, barium stars, millisecond pulsars, gamma-ray bursts, novae, recurrent novae, supernovae, and gravitational wave events. This list is long, but incomplete. Many of these objects have a huge effect on the dynamical and chemical evolution of galaxies, changing any future star formation \citep{Langer2012,Goswami+22aa}.

Whilst the study of binary stars has a long history, it has recently experienced an extraordinary resurgence due to the extensive and high-quality light curves produced by space telescopes such as the \corot, \kepler\ and \tess\ missions \citep{Deleuil+18aa,Prsa2011,Prsa2022}; see ref.\ \citep{southworth2021space} for a review. The forthcoming \plato\ satellite will provide the next contribution to this ongoing revolution, providing a \kepler-like photometric precision and observing duration but for a much larger field of view and number of stars.

The \plato\ Multiple Star Working Group (MSWG) has been formed to co-ordinate work on \plato\ observations of binary and multiple stars. The aim of this paper is to describe the scientific goals which could be addressed with such observations. It is ordered as follows. Section~\ref{sec:plato} provides a summary of the most relevant aspects of the \plato\ mission, spacecraft, and Complementary Science. Section~\ref{sec:pop} outlines current knowledge of the formation and populations of multiple star systems alongside a short history of their observation. Section~\ref{sec:obs} discusses observational signatures of multiplicity: spatial resolution, velocity variations, eclipses and other photometric phenomena. Section~\ref{sec:deb} summarises the scientific value of detached eclipsing binaries (DEBs), including for massive stars, low-mass stars and young stars. It also covers tidal effects and other sources of eclipse timing variations. Sections \ref{sec:sdeb} and \ref{sec:wuma} discuss semi-detached eclipsing binaries and contact binaries, respectively. In Section~\ref{sec:puls} we outline the great variety of results for pulsating stars in binary systems, including high-mass pulsators, SPB stars, $\gamma$\,Doradus and $\delta$\,Scuti pulsations, classical pulsators and solar-like oscillators. Section~\ref{sec:planet} discusses multiple stars in the context of extrasolar planets: eclipsing binaries as transiting-planet false positives, planets on S-type and P-type orbits, and their use for probing star-planet interactions. Section~\ref{sec:evolvedbinaries} covers the products of advanced binary- and multiple-star evolution: post-common-envelope binaries, hot subdwarfs, cataclysmic variables, X-ray binaries and symbiotics, black-hole binaries and chemical peculiarity from mass transfer and loss. We conclude in Section~\ref{sec:conc}.


\section{The PLATO Mission}
\label{sec:plato}

The \plato\ (PLAnetary Transits and Oscillations of stars) satellite was selected on 19 February 2014 by the European Space Agency (ESA) as an M3 mission in the Cosmic Vision 2015-2025 Programme. Its expected launch is in 2027 via an Ariane 62 rocket, and it will occupy a Lissajous orbit around the second Lagrangian point of the Earth-Sun system. Its primary mission will last for 4\,yr but the spacecraft will contain sufficient fuel to last for 8.5\,yr if required. A full description of the mission has been presented by \citet{Rauer+25exa}. Points relevant to the study of binary and multiple stars are summarised below.

\subsection{The spacecraft}

The primary aim of the mission \citep{Rauer+25exa} is to advance our understanding of extrasolar planetary systems by: determining the properties of a wide range of transiting extrasolar planets (TEPs); assessing the dependence of TEP properties and occurrence rates on the stellar parameters; analysing the dependence of the occurrence rates of terrestrial planets on their birth environment; and identifying the best TEPs for characterisation of their atmospheres by transmission spectroscopy. The second aim is to study the internal structure of solar-type stars, specifically the hosts of TEPs, via asteroseismology. Together, these satisfy the baseline science goal of detecting an Earth-sized planet in a 1-yr orbit around a 10th-magnitude G0\,V star, and determining the planetary radius to 3\% and the system age to 10\%.

To achieve these aims, the \plato\ satellite will contain 24 normal cameras (N-CAMs) and two fast cameras (F-CAMs), all pointing at approximately the same area of sky. The N-CAMs are the primary scientific instruments, and the F-CAMs are supplied predominantly for operational reasons. \plato\ will rotate around its optical axis by 90$^\circ$ every three months to keep its solar panels illuminated by the Sun, so its target stars will change position in the focal plane every quarter (as was done by the NASA \kepler\ mission \citep{Borucki_2010_Kepler}).

The N-CAMs each have a 20-cm aperture and 12-cm pupil and four 4510$\times$4510 pixel CCDs. They have a field of view (FOV) of 1037\,deg$^2$ sampled at 15\as\,pixel$^{-1}$ and a transmission curve from 500\,nm to 1000\,nm \citep{Borner+24exa}. Individual exposures are 25\,s long, and the cameras will adopt a staggered CCD readout strategy to smooth the electrical requirements and avoid cross-talk. The 24 N-CAMs are grouped into six sets of four cameras with an offset of 9.2$^\circ$ per group, leading to a total FOV of 2132\,deg$^2$. They will observe stars of magnitude $V = 4$--16, and stars brighter than $V=8$ will be saturated.

The F-CAMs have a smaller FOV of 610\,deg$^2$. Each has a CCD read out by frame transfer, allowing a 2.5\,s exposure time. The CCD imaging windows cover 4490$\times$2245 pixels at a scale of 15\as\,pixel$^{-1}$. The blue and red cameras have transmissions of 505--700\,nm and 665--1000\,nm, respectively. They will observe stars in the magnitude range $V = 4$--8.2.

\subsection{The mission}

For the first two years \plato\ will observe a single field in the southern hemisphere, called LOPS2 (Long-duration Observation Phase South 2) and centred at RA $=$ 06:21:14.5 and Dec $=$ $-$47:53:13 \citep{Nascimbeni+25aa}. This field covers all of the constellations of Pictor, Columba, Dorado, Caelum, Reticulum and Puppis, and part of Canis Major, Carina, Volans, Mensa, Horologium, Eridanus, Lepus, Vela and Hydrus. Within this field are at least 108 known TEPs, six transiting brown dwarfs (BDs), 64 planets found by radial velocity (RV) measurements, and thousands of binary stars. After two years, \plato\ may observe other fields or continue to observe LOPS2; the decision will be made closer to the time.

The main science goals of \plato\ will be approached using four samples of stars: P1, P2, P4 and P5 (P3 was dropped during the development of the mission). All target objects will be placed into the \plato\ Input Catalogue (PIC; \citep{Montalto+21aa}) and loaded into the satellite before launch. The samples are \citep{2026arXiv260403369M}:
\begin{itemize}
    \item P1: the bright sample. The P1 sample will consist of at least 15\,000 dwarf and subgiant stars of magnitude $V \leqslant 11$ and spectral types F5--K7.
    \item P2: the brightest sample. P2 is a subset of P1, being the 1000 brightest stars ($V \leqslant 8.5$).
    \item P4: the M-dwarf sample. The P4 sample will comprise at least 5000 M-dwarfs of magnitude $V \leqslant 16$ \citep{Prisinzano+26aa}. M-dwarfs are of particular interest because their small size allows the detection of similarly smaller planets, and their faintness means their habitable zones \citep{Kopparapu+13apj} are at much shorter and more accessible orbital periods.
    \item P5: the statistical sample. This will contain at least 245\,000 F5--K7 dwarf and subgiant stars with magnitudes $V \leqslant 13$.
    \item Prime sample: this is a set of approximately 15\,000 stars for which follow-up observations of planet candidates will be obtained by the \plato\ Ground-based Observing Program. The prime sample contains stars from all samples above (the entire P2 and P4 sample, and selected stars from the others), but is dominated by bright G-dwarfs in the P5 sample \citep{Nascimbeni+26aa}.
\end{itemize}
Stars outside these samples will not be observed by default, but can be if requested through the Guest Observer (GO) program.

The distance of \plato\ from Earth means telemetry is a major limitation, as it was for \kepler\ but not the \tess\ mission \citep{Ricker2015}. This is dealt with by implementing several options for what data are returned to Earth from the N-CAMs \citep{Rauer+25exa}. Imagettes will be possible for the highest-priority objects. Light curves calculated on-board will be available at cadences of 600~s and 50~s. Centroids at 50-s cadence will be available in addition to light curves for those targets where it is scientifically justified. Centroids are likely to be important for many science cases, based on experience from the \kepler\ mission: among other uses they were utilised to validate TEPs \citep[e.g.][]{Twicken+18pasp} and determine the identities of eclipsing binaries (EBs) \citep{Abdulmasih+16aj}.

\plato\ data will be released to the community via the \plato\ ArXiv (PAX\footnote{\url{https://pax.esac.esa.int/plato/}}). A variety of data products will be available with differing levels of reduction. The release timescales depend on when \plato\ starts its observations of LOPS2, the type of target, and the access privileges for individuals. Some data are expected to be publicly available by early 2028.

\subsection{Complementary Science}

Experience from past space missions aiming to detect a sample of TEPs (e.g.\ \corot, \kepler\ and \tess) is that a large fraction of the scientific results have come from outside the core goals of the mission, primarily but not limited to stellar physics. A flavour of this can be found in lists of publications arising from the \kepler\footnote{\url{https://keplergo.github.io/KeplerScienceWebsite/kpub-kepler.html}}, K2\footnote{\url{https://keplergo.github.io/KeplerScienceWebsite/kpub-k2.html}} and \tess\footnote{\url{https://heasarc.gsfc.nasa.gov/docs/tess/tpub.html}} missions (some of which are no longer maintained).

\begin{figure}
\includegraphics[width=\columnwidth]{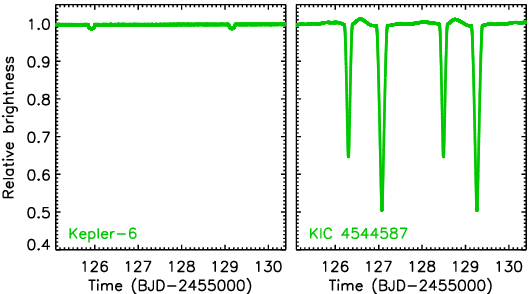}
\caption{\label{fig:compareK6KIC4544587} Fragments of the \kepler\ light curves of the TEP Kepler-6
(left) and EB KIC 4544587 (right), shown on the same axis scales for comparison. Kepler-6 is a typical
transiting hot Jupiter \citep{Dunham+10apj} with a radius of 1.2\,R$_{\rm Jup}$ \citep{Me11mn}.
KIC 4544587 is an eccentric EB with deep eclipses and pulsations \citep{Hambleton+13mn}.}
\end{figure}

Fig.~\ref{fig:compareK6KIC4544587} gives a comparison between light curves for a typical transiting hot Jupiter (Kepler-6) and deeply-eclipsing binary (KIC 4544587). The implication is that photometric survey satellites designed to detect small planets must perform photometry to a high enough precision to yield excellent light curves of EBs as a by-product.

A \plato\ Complementary Science programme has been established to co-ordinate work on scientific areas which are not within the core science. A Guest Observer (GO) programme will be run for anyone to propose targets for observation. The GO programme was allocated 8\% of the data rate from \plato, competitively awarded via anonymous peer review.

The Complementary Science programme\footnote{\url{https://fys.kuleuven.be/ster/research-projects/plato-cs}} comprises a variability catalogue (WP\,160\,000), binary and multiple stars (WP\,161\,000), pulsating stars (WP\,162\,000), magnetism and rotation (WP\,163\,000), stars with mass loss (WP\,164\,000), young stellar objects (WP\,165\,000), galactic structure (WP\,166\,000), and transient phenomena and extragalactic science (WP\,167\,000). Of these, WP\,161\,000 is the trigger for the current work. The Complementary Science programme is not able to influence the implementation of the \plato\ mission and has no dedicated access to \plato\ data, but instead exists to co-ordinate work on these topics and the resulting applications for GO data.


\section{Populations of binary and multiple stars}
\label{sec:pop}

\subsection{Binary star formation}

The star formation process is complex, involving gravitational attraction, thermal pressure, rotation, turbulence, asymmetry and magnetic fields, and with length and time scales covering many orders of magnitude. It is described in detail in many graduate-level textbooks and review papers so need not be outlined here. However, the formation of binary stars is relevant and an area of active research. A valuable goal is tying formation theories to observed distributions of mass, mass ratio, and orbital separation \citep[e.g.][]{2012MNRAS.419.3115B,Guszejnov++17mn}. These distributions will also depend on metallicity \citep{Bate19mn}.

There are (at least) three main physical processes relevant for the formation of binary and multiple stars \citep{2018MNRAS.475.5618B,Offner2023}: fragmentation of a core or filament, fragmentation of a massive accretion disc, and dynamical interactions. The relative importance of these phenomena is unknown but testable in future from the properties of populations of multiple-star systems, and observations of the earliest stages of star formation.

\textbf{Fragmentation of a core or filament} is the process by which parts of gaseous structures experience separate gravitational collapse to make multiple protostellar cores \citep[e.g.][]{GuszejnovHopkins15mn}. The main drivers of this are rotation and turbulence, which provide the necessary inhomogeneity. The number of stars formed depends on the ratios of the thermal, rotational and  gravitational energy \citep{2011ASPC..447...47K}. A fast-rotating core is prone to fragmentation and the formation of a binary system \citep{Tohline02araa}; turbulence causes accretion of material with a range of angular momenta, giving rise to misaligned spin axes, accretion discs, and protostellar outflows \citep{Offner2023}. Radiative feedback affects the binary fraction, with a larger number of binaries forming when the radiative feedback is episodic \citep{2015MNRAS.447.1550L}. Magnetic fields enhance variations in density, causing an increase in the number of binary stars formed \citep{2002ApJ...568..743B}.

\textbf{Fragmentation of a massive accretion disc} allows the formation of multiple-star systems at a slightly later evolutionary stage than core fragmentation \citep{1989ApJ...347..959A,1994ApJ...436..335L}. It requires a sufficiently massive disc, gravitational instability, efficient cooling, and increasing disc mass due to infall of matter from the environment \citep{2025MNRAS.536.3518C}. A secondary component within the accretion disc may accrete faster than the primary component, resulting in a binary system of two stars of similar mass -- a twin system \citep{1997MNRAS.285...33B}. Disc fragmentation can produce relatively tight binaries as well as hierarchical multiple systems \citep{2011ApJ...730...32S}.

\textbf{Dynamical interactions} occur during and after the formation of stars and are required to form close binaries ($a < 1$\,au) which are otherwise impossible due to the size of the first hydrostatic core \citep{Larson69mn,1986ApJS...62..519B}. Binaries are created, modified, and torn apart by interactions in young star clusters \citep{2011ASPC..447...47K}, and capture processes can occur during as well as after the star-formation process \citep{2023A&A...674A.196K}. Higher-multiplicity systems can form on unstable orbits, resulting in chaotic orbital evolution leading to stars being ejected or even colliding \citep{2001MNRAS.321..398M}. Close binaries can be formed from wider triple systems with a third body on an inclined orbit, via Kozai-Lidov cycles with tidal friction \citep[KCTF;][]{FabryckyTremaine07apj}. \citet{2026arXiv260900426M} has found that almost all massive close binaries were formed by disc migration during the protostellar phase.

The final stellar population, including such aspects as the binary fraction and mass ratio distribution, is a combination of the mechanisms above. This makes it complex to infer binary formation scenarios from observations of end products of the star-formation process.

\subsection{Populations of multiple stars}

The intrinsic properties of multiple-star populations are difficult to observe because of a multitude of selection biases. Objects with shorter periods are preferentially found by eclipses and RV variations, both of which are affected by orbital parameters such as inclination and eccentricity. Longer-period systems are very difficult to detect via these methods but can be identified from high-resolution imaging, at the cost of detection efficiencies that depend on the angular resolution achieved, distance to the system, and flux ratio between the components.

The binary and multiplicity fractions strongly depend on stellar mass \citep{DucheneKraus13araa,Offner2023}, with the multiplicity fraction rising from $19 \pm 3$\% for late-M dwarfs \citep{Winters+19aj} to above 90\% for O-stars \citep{Sana+14apjs}. \citet{Shan++15apj} used EBs observed by the \kepler\ mission to deduce that M-dwarfs have on average $0.11 \pm 0.03$ companions with orbital periods between 1 and 90\,d, highlighting possible future work based on \plato\ mission data. It is also worth noting that about 20\% of companions to AFG stars are white dwarfs (WDs; \citep{Moe2017}). Approximately 14\% of solar-type stars are primaries of triple systems, and the tightest binaries (periods below 3\,d) are almost exclusively in triple systems \citep{Tokovinin14aj}.

The distribution of orbital separations is log-normal (also called a Galton distribution) with a broad peak at 10--100\,au \citep{DuquennoyMayor91aa,Raghavan_2010,Winters+19aj,Offner2023}. There is a deficiency of brown-dwarf companions at shorter orbital separations ($<$0.5\,au) which is termed the brown-dwarf desert \citep{grether}. This is not seen for wider companions. The mass-ratio ($q$) distribution is typically found to be approximately flat, with a tail-off to low mass ratio which is hostage to severe selection effects, and a peak close to 1 corresponding to twin systems (usually defined as having $q \geq 0.95$ \citep{2019MNRAS.489.5822E}). Short-period binaries have an excess of twin systems \citep{2000A&A...360..997T}, and M-dwarf binaries are predominantly twin systems with relatively small orbital separations.

Binary and multiplicity fractions also depend on metallicity, which is expected because opacity affects the efficiency of radiative cooling in the star-formation process. \citet{Badenes+18apj} found that metal-poor stars ($\textrm{[Fe/H]} \leqslant -0.5$) have a multiplicity fraction a factor 2--3 higher than metal-rich stars ($\textrm{[Fe/H]} \geqslant 0.0$). This has been confirmed by \citet{Moe++19apj} based on observations of giant stars with different metal abundances. This trend weakens and becomes more complex at wide separations \citep{Moe++19apj,2022ApJ...931..124N}. \citet{Mazzola+20mn} found that a high abundance of $\alpha$-elements is associated with a decrease in the multiplicity fraction, suggesting that the opacity of $\alpha$ elements affects the star formation process. However, this dependence on metallicity is not seen for massive stars or wide binaries \citep{Offner2023}.

Age also affects binarity due to dynamical interactions \citep{Zunigafernandez+21aa}. \citet{Jaehnig+17apj} found evidence for a decline in the fraction of SBs, by a factor of 3--4, from the pre-main-sequence to stars of the age of the Pleiades cluster (125\,Myr). \citet{Offner2023} propose that this result is due to selection effects.

\subsection{History of binary star catalogues}

Cataloguing binary stars has a long-standing history. Starting from the 
$17^{\rm th}$ century, multiple catalogues of binary stars have been constructed and shared with the scientific community. See \citet{tenn2013_doublestars} for early studies on binary star catalogues. To summarise, the total number of sampled binary stars exceeded 60,000 when all catalogues were consolidated into the Index Catalogue of Visual Double Stars \citep{jeffers1963_index_catalogue_vds}. During that time, measurements of binary stars relied on ground-based observations.

Catalogue studies gained considerable momentum after the era of space photometry began in the 1960s. \textit{Hipparcos} led to the identification of 343 new EBs \citep{kazarovets1999_hipparcos_variablestars} and 2269 EBs were catalogued with the help of \corot\ light curves \citep{Deleuil+18aa}. The \kepler\ mission further enabled the expansion of the inventory and improvement of the methodology, yielding thousands of EBs. The first \kepler\ EB catalogue listed 1879 EBs \citep{Prsa2011} and then this list expanded into a catalogue of 2878 EBs \citep{2016KirkKepler}.

The increasing number of EBs has enabled the use of advanced scientific techniques to classify large samples: \citet{matijevic2012} provided a machine-learning based methodology to further classify 2165 EBs within the \kepler\ field according to the physical morphology of EBs represented in the photometric data. Subsequently, a similar methodology has been followed by \citet{kochoska2017_gaiaEB}, where they classified the sample from \citet{2016KirkKepler} using \gaia\ light curves. In addition to the developments via \kepler\ data, the \tess\ mission has substantially contributed to the cataloguing effort. For instance, \citet{Justesen_Albrecht_21} produced a catalogue of EBs in the southern hemisphere observed during \tess\ sectors 1-13. \citet{Prsa2022} advanced this effort to produce an all-sky catalogue of EBs using \tess\ sectors 1-26, resulting in 4584 EBs with classification based on the methodology of \citet{matijevic2012}. Following that, \citet{IJspeert2021} compiled an all-sky catalogue of OBA-type EBs with determined ephemerides, which was later expanded into a larger catalogue of 69,057 targets including the F-type binaries \citep{IJSpeert2024}. In parallel, \citet{Mowlavi2023} provided an all-sky catalogue of candidate EBs based on \gaia\ DR3 photometry. Their number was reported as 2,184,477, and 86,918 of these were further processed to derive orbital solutions. Approximately 117,000 of these EB-candidates are within LOPS2.

\begin{figure}
    \centering
    \includegraphics[width=0.95\linewidth]{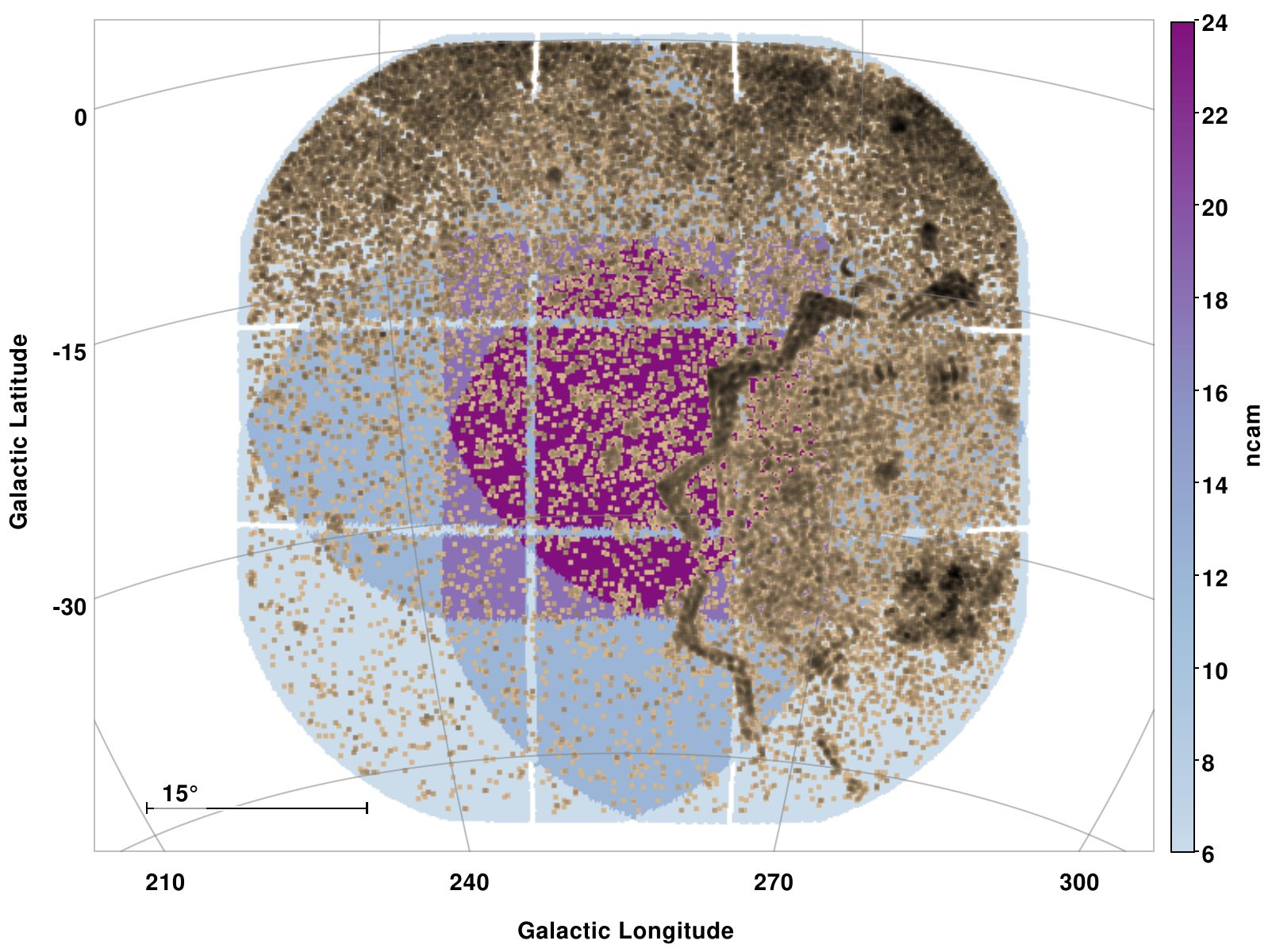}
    \caption{Sky distribution of EB candidates within the \plato\ LOPS2 field (light brown squares), selected from the \plato\ Variability Catalogue. The colour map represents the number of \plato\ cameras (\texttt{ncam}), mapping the regions covering 325/153/847/824 $\rm deg^2$. The pattern reminiscent of a flower is an artefact of the TESS observing strategy.}
    \label{fig:lops2_ebs_skydist}
\end{figure}

Given the increasing number of known EBs, it is useful to form a preliminary picture of the EB population within the \plato\ LOPS2 field prior to the launch. To do so, we used the first version of the \plato\ Variability Catalogue \citep{kliapets_2026}, which provides a probabilistic classification of variables using a deep neural network and a feature-based gradient-boosted decision-tree ensemble. We selected targets with \texttt{class = ECLIPSE} and \texttt{max\_prob > 0.7}, yielding a sample of 134,629 high-confidence EB candidates within the LOPS2 field. Fig.~\ref{fig:lops2_ebs_skydist} shows the sky distribution of the given sample, showing that the upcoming \plato\ mission is likely to have a substantial number of EBs among its observed targets, underscoring the importance of a dedicated LOPS2 EB catalogue for target selection before or during the mission. Motivated by this preliminary picture, a dedicated effort is currently underway within WP 161\,000 to compile a catalogue of EBs and their most important properties within the LOPS2 field, the results of which will be presented in due course.

\section{Observational signatures of binarity}
\label{sec:obs}

\subsection{Astrometric binaries}

Astrometric binaries are binary systems in which orbital motion is observed via changes in the position of one or both stars. The category of astrometric binaries splits neatly into resolved systems, where both stars are seen, and orbital motion changes their angular separation and position angle, and unresolved systems where only one component is observable so its orbital motion must be measured relative to more distant stars.

Resolved systems are much easier to observe because the position measurement of one star can be made relative to its extremely nearby companion. The first orbital motion outside the Solar system was observed in this way: \citet{Herschel1803rspt} observed the Castor double-star system for 23.5 years and, with the addition of an angle measurement taken by James Bradley a further 20 years earlier, deduced that the orbital period of the system was 342 years and 2 months. The most recent measurement of the period is $459.1 \pm 2.1$ years \citep{Torres+22apj}, underlining the remarkable achievement of Herschel in making his initial measurement.

Orbital motion in unresolved astrometric binaries must be assessed from position measurements of the visible component versus whatever comparison stars are available nearby, so is much harder to detect due to the increased positional uncertainties. Orbital motion in the visible component could also be diluted by light from its companion, which moves in antiphase so acts to cancel out the measured change in position. In this case the presence of the companion is inferred from the periodic or non-linear motion of the primary star (or the photocentre of the system) across the celestial sphere. Eclipses and RV measurements exhibit strong selection biases toward particular orbital configurations, specifically shorter periods, higher mass ratios, and edge-on orbits, whereas astrometry can be effective in the study of binary systems with longer periods and any orbital inclination, being highly complementary to these methods.

An initial orbit determination for such systems is performed by analysing the relative positions projected onto the plane of the sky. Through this analysis, dynamical parameters (e.g., period, semi-major axis, eccentricity, and inclination) are effectively decorrelated from geometric parameters (e.g., position angle of the ascending node and longitude of periastron), allowing both sets of parameters to be determined independently and with high precision \citep{descamps2005orbit}.

The \gaia\ mission\footnote{\url{https://www.cosmos.esa.int/web/gaia/}} has revolutionised this field by providing high-precision astrometric parameters \citep{prusti2016gaia}. A primary indicator of an unresolved binary system is the astrometric noise, often quantified by the Unit Weight Error (UWE) or its renormalised versions (RUWE and LUWE). \cite{penoyre2022astrometric} demonstrated that UWE and Proper Motion Anomaly (PMA) peak for systems with orbital periods close to the time baseline of the survey (approximately 34 months for \gaia\ EDR3). While \plato\ itself is not an astrometric mission, its bright-star sample ($V \lesssim 13$) will fully benefit from the revolutionary astrometric precision of \gaia\ (DR4 expected by \plato's launch), enabling the robust identification of unresolved astrometric binaries via metrics such as RUWE, LUWE, and PMA. Furthermore, \plato's high-precision photometry can detect eclipses or transits in systems already flagged by these astrometric signatures; by combining \plato's light curves with \gaia's astrometric `wobble', it will be possible to determine full 3D orbits and precise dynamical masses for both stellar and sub-stellar companions \citep{deeg2024ground}. Linking \plato's asteroseismic ages with the orbital architectures of wide binaries will provide unprecedented insights into the formation and secular evolution of multiple star systems \citep{goupil2024predicted}.

Many astrometric binaries harbour additional components \citep{PribullaRucinski2006}. \plato\ will be instrumental in identifying compact hierarchical triples by searching for additional eclipses or eclipse timing variations (ETVs) in systems already flagged as having accelerated solutions or astrometric anomalies in \gaia\ data \citep{bashi2024searching}.

\subsection{Spectroscopic binaries}

Spectroscopic binaries (SBs) are those where orbital motion is detectable by periodic changes in the RV of the components, caused by the Doppler-Fizeau effect. Systems where orbital motion is visible in one or both components are denoted `SB1' and `SB2', respectively. If additional sets of spectral lines arise from further stars in a system, it could be labelled as `SB3' or `SB4' etc. SB2+ systems can be detected from a single spectrum showing multiple sets of spectral lines.

The first known SB1 was Algol ($\beta$ Persei), whose nature was proven by the observation by \citet{Vogel1890an} that the brighter component was receding from the Sun before primary eclipse but moving towards the Sun after this eclipse. The first two SB2 systems were Mizar ($\zeta$\,UMa) and Menkalinan ($\beta$\,Aur), discovered by Fleming and Maury and announced in the Fourth Annual Report for the Henry Draper Memorial \citep{Pickering90harpa}.

The importance of SBs lies in the information on the stellar masses encoded in their orbital motion. For SB2 systems it is possible to determine the quantities $M_1 \sin^3i$ and $M_2 \sin^3i$, where $M_1$ and $M_2$ are the masses of the two stars and $i$ is the orbital inclination relative to the plane of the sky. If $i$ is known, the masses can be determined; if $i$ is not known then these quantities are lower limits on the masses. This is not possible with SB1 systems, for which only a `mass function' is accessible, unless other information is available. For SB2 systems, the mass ratio $q=M_2/M_1$ can be measured to high precision.

SBs are a fundamental component of the close-binary population and are essential for establishing the intrinsic multiplicity rate, as the majority of them do not exhibit eclipses and therefore remain undetected by photometric surveys alone. So far, extensive effort has been spent on finding and characterising SBs both individually and via large spectroscopic surveys such as APOGEE \citep{fernandez2017apogee}, LAMOST \citep{zhao2012lamost,qian2019lamostmedium}, GALAH \citep{traven2020} and \gaia-ESO \citep{merle2017gaia}. \citet{Merle+26mn} have presented the S$_{\rm B^{\rm X}}$ catalogue, which is a literature compilation currently containing information on approximately 4000 SBs. In addition to that, \gaia\ DR3 \citep{Arenou2023} provided orbital solutions for 443,205 binary star systems, including SBs. The known SB2 systems are biased towards shorter orbital periods -- as this gives larger RV variations -- and relatively bright secondary components (usually less than 2.5-3 magnitudes fainter than the primary). SB1 systems can be detected out to much longer periods and with secondary stars that are either much fainter than the primary or are compact objects with few or no spectral lines.

Surveys for SBs are important as they are sensitive to binary systems at intermediate periods, between EBs (biased to short periods) and astrometric binaries (biased to long periods). The study of SBs with \plato\ is primarily in support of EBs, because when a binary system is SB2 \emph{and} eclipsing it is possible to determine the masses and radii of the component stars directly (see below). Also, some SB1 systems can effectively be treated as SB2 binaries when emission lines from the secondary (e.g.\ H$\alpha$ or \ion{Ca}{ii}) allow its RV to be measured and obtain an SB2 solution \citep{2002A&A...389..524G}. In addition to this, SB orbits can be used to determine in advance the times when a system may show eclipses.

As we advance to obtaining more rich time-domain spectroscopic observations with ongoing and future facilities such as 4MOST \citep{deJong2019,Walcher2019}, WEAVE \citep{2024MNRAS.530.2688J}, and WST \citep{2024arXiv240305398M}, the yield of recognised multiple stars is both revealing new insights into their populations and benefiting the accuracy of analysis of single stars. This is important for studies primarily interested in Galactic archaeology, since it has been shown that mistaking a binary star for a single star can introduce non-negligible systematic biases in the derived stellar parameters and elemental abundances (up to 300\,K in \Teff\ and 0.1 dex in \logg\ and \FeH\ \citep{2010ApJ...719..996S,2018MNRAS.473.5043E}). Combining cross-survey information about the multiple nature of stellar systems is therefore crucial to investigate such biases, and \plato\ will contribute to this.

Cepheid variable stars belonging to SBs are important for calibrating the period-luminosity relationship valid for this type of pulsating variable stars. While it is notoriously difficult to determine physical properties (e.g.\ mass and luminosity) of solitary stars, binarity helps in the characterisation of individual components \citep{Gallenne_2025_01_0,Evans_2024_08_0,Gallenne_2018_11_0}. Determination of stellar mass based on binarity can help solve the long-standing problem of the mass discrepancy for Cepheids, which is the systematic difference between stellar mass values derived from pulsation and evolutionary models. As a result of ever-deeper studies, the frequency of binaries among classical Cepheids now exceeds 80\% \citep{Kervella2019a} and a significant fraction of these stellar pairs should be SBs.

\subsection{Photometric effects of binarity}

\subsubsection{Eclipses}

Eclipses are one of the most prominent photometric effects of binarity, arising from periodic occultation of the components of a binary system whose orbital plane is orientated sufficiently close to the line of sight. This occultation of one component by the other causes a drop in the observed flux, resulting in characteristic minima in the light curve of the system. The morphology and depth of eclipses depend on the orbital geometry and the physical properties of the stellar components and are used to constrain the stellar radii, orbital inclination, and other properties \citep[see e.g.][]{2025ApJS..277....1W}. In binary systems, eclipses can be total such that they may show flat-bottomed minima, which allows robust determination of photometric parameters, or partial/grazing, which may have more degenerate solutions \citep{2004MNRAS.351.1277S, 2012ocpd.conf...51S}. For binaries with total eclipses and periods longer than 10-20\,d, the duration of totality may be on the order of 1-2\,hr, which is sufficient to take a high-resolution spectrum of just one component star \citep[e.g.][]{Helminiak2024}.

Eclipses are of great importance in stellar astrophysics and are a ``royal road'' to constraining stellar astrophysics \citep{1948HarMo...7..181R,2012ocpd.conf...51S}, enabling direct and model-independent  measurement of  stellar masses, radii, and surface properties with unprecedented precision when combined with RVs. High-precision time series photometry in eclipses, coupled with sufficient RV measurements, allows to routinely reach accuracy and precision in radii below 0.5\%, and in some cases approaching 0.1\% \citep{Maxted2020_AIPhe, Miller2026_LLAqr, Martin2024_CMDra}. Thus, EBs provide stringent tests of stellar structure and evolution models \citep{1991A&ARv...3...91A, Torres2010, 2026ARA&A..64..223S}.

The inherent periodic nature of eclipses makes precise eclipse minima timing possible, which enables direct measurement of the binary orbital period and the construction of the observed-minus-calculated (O$-$C) diagrams. The O$-$C diagrams can reveal period changes driven by mass transfer or angular momentum loss (AML), apsidal motion in eccentric binaries, or the presence of additional bodies in hierarchical systems \citep{sterken2005oc, Conroy2014}.

\subsubsection{Reflection effect}
\label{sec:reflectioneffect}

The reflection effect is the increase in brightness of the part of a star which is facing towards a close companion. As the star orbits, this brighter part of its surface will rotate into and out of view of the observer, leading to a change in brightness. The reflection effect imprints an approximately sinusoidal change in the brightness of a star with a period equal to the orbital period. In a binary system, we observe the sum of the reflection effects of the two stars, which are antiphased and thus destructively interfere. In the case of a twin system, the reflection effects of the two stars cancel each other out, but when the stars are quite different it is possible to have a large reflection effect.

The strength of the reflection effect depends on the area of the stellar surface, so it scales according to $(R/a)^2$, where $R$ is the radius of the illuminating star and $a$ is the semi-major axis of the relative orbit \citep{MorrisNaftilan93apj}. It also scales with the geometric albedo: the fraction of the incident light which is reprocessed and re-emitted locally. It also decreases for lower orbital inclinations, but can be observable in systems which are not eclipsing.

An extreme example of the reflection effect is provided by the HW Vir-type stars: EBs composed of a very hot B-type subdwarf (sdB), typically a core-helium-burning star on the extreme horizontal branch, and a cool MS companion (of spectral type K or M) in a very short-period orbit ($P<1$~d). At least one such system, AA Dor, lies within the LOPS2 field boundaries \citep{Zwintz2026_SCV}. Hot subdwarfs are the topic of Section~\ref{sec:hot_sd}.

\subsubsection{Ellipsoidal effect}
\label{sec:ellipsoidaleffect}

The ellipsoidal effect is a change in the brightness of a star which is deformed from a sphere and is rotating. In the case of close binaries, the stars are deformed by the gravitation of their companion, and this deformation is synchronised to the orbital motion. The ellipsoidal effect arises because the projected surface area of a star changes during the orbit as seen by a distant observer. This effect is approximately sinusoidal but at half the orbital period of the system, so -- unlike the reflection effect -- the ellipsoidal effects from the two stars constructively interfere and are greatest when the stars are identical. As with the reflection effect, it decreases at lower inclinations but is still observable in non-eclipsing systems.

The ellipsoidal effect depends on the amount of distortion of the stellar shapes, which in turn depends on their volumes, so it scales as $(R/a)^3$ \citep{Morris85apj}. Its dependence on the distance between the components implies that, in eccentric orbits, there is a variation of its amplitude with the orbital phase. The effect is strongest near pericentre, where it manifests itself as a significant increase in brightness (like in Fig.~\ref{fig:compareK6KIC4544587}) called an orbital hump. In some cases, the sudden loss of hydrostatic equilibrium caused by tidal forces induces pulsations, a phenomenon known as a ``heartbeat star'' \citep{HambletonHB}. Eccentric ellipsoidal binaries are further described in Section~\ref{sec:ecc_ell_bins}.

\subsubsection{Doppler boosting effect}

Doppler boosting is a relativistic effect with two contributions, both of which affect the observed brightness of a star due to its motion relative to the observer. It was first observed by \citet{Maxted++00mn} in the sdB star KPD 1930+2752. It is useful because it imprints the velocity of a star into its light curve, and can therefore be used in determining the masses of stars in binary systems \citep{Bloemen+11mn}.

The first contribution, Doppler beaming, is an effect where light from a star is relativistically beamed in the direction of its motion \citep{LandauLifshitz62book}. The second contribution is the redshift or blueshift of light from the star into or out of the wavelength range being observed. In this case, the Doppler boosting can either increase or decrease the measured brightness of the star depending on its RV, spectrum, and the passband used for the observation.

The Doppler boosting effects of the two stars in a binary system are antiphased, as the effects depend on the instantaneous RVs of the stars. The effect seen by an observer is therefore the difference in the two Doppler boosting effects, which cancels for identical stars and becomes the largest in cases where the brighter component is the less massive.


\section{Detached eclipsing binary stars}
\label{sec:deb}

\begin{figure}
\includegraphics[width=\columnwidth]{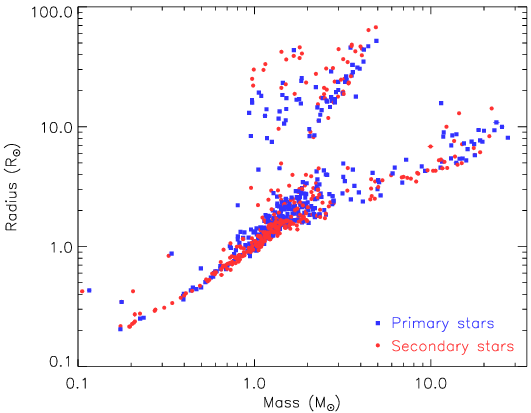}
\caption{\label{fig:plotMR} Mass-radius diagram showing all DEBs included in DEBCat.
Blue and red points, respectively, show the primary and secondary stars. Errorbars are
plotted but in most cases are not visible because they are smaller than the points.}
\end{figure}

\begin{figure}
\includegraphics[width=\columnwidth]{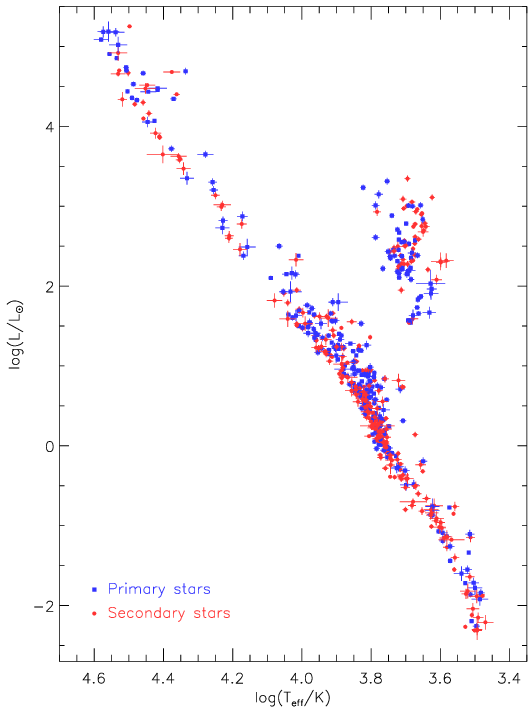}
\caption{\label{fig:plotHRD} Hertzsprung-Russell (HR) diagram showing all DEBs included in
DEBCat. Blue and red points, respectively, show the primary and secondary stars. Errorbars
are plotted but in most cases are not visible because they are smaller than the points.}
\end{figure}

Detached eclipsing binary stars (DEBs) are irreplaceable for stellar astrophysics as they provide a means to determine the physical properties of normal stars directly and using only geometry and celestial mechanics\footnote{Limb darkening must be included when modelling light curves, but can be fitted for in high-quality data to avoid any dependence on theoretical models.}. Analysis of the light curves yields the fractional radii of the system (the stellar radii expressed as a fraction of the semi-major axis: $r = \frac{R}{a}$) and the orbital inclination ($i$). Modelling of spectroscopic radial velocities gives the minimum masses ($M \sin^3i$) and projected semi-major axis ($a\sin i$). Combining these two sets of information immediately gives the true masses and radii of the component stars.

The properties of DEBs have been used for over a century to help understand how stars form -- their use predates the discovery of nucleosynthesis (see \citealt{Bethe39phrv}) on which stellar evolution critically depends. \citet{Russell14obs} pointed out that early ideas on the evolution of stars (that they were born as hot stars and gradually drifted down the main sequence to the M-star regime as they aged) was inconsistent with the properties of a sample of 87 eclipsing binaries presented by \citet{Shapley13apj}. Compilations of precisely-measured physical properties of DEBs have been presented in multiple review papers over the years \citep{Popper80araa,1991A&ARv...3...91A,2010A&ARv..18...67T}. An up-to-date and maintained catalogue is DEBCat (the Detached Eclipsing Binary Catalogue\footnote{\texttt{https://www.astro.keele.ac.uk/jkt/debcat/}}; \citep{Me15debcat}), which includes all known systems with mass and radius reliably measured to 2\% precision or better. DEBCat currently includes 400 qualifying DEBs, and their properties are visualised in Figs.\ \ref{fig:plotMR} and \ref{fig:plotHRD}.

In the modern era, DEBs have become an invaluable tool for cross-checking and calibrating theoretical models of stellar evolution. As examples,
\citet{Andersen++90apj} used 13 DEBs containing moderately-evolved stars to demonstrate the importance of convective core overshooting;
\citet{Pols+97mn} used 49 DEBs to investigate the strength of overshooting;
the dependence of overshooting on mass has been studied using DEBs by several authors \citep{Ribas++00mn,Guinan+00apj,Claret07aa,ClaretTorres18apj};
\citet{Metcalfe+96apj} determined the primordial helium abundance from the fully-convective DEB CM\,Dra and \citet{Ribas+00mn} measured the helium-to-metal enrichment ratio from 50 DEBs;
\citet{LastennetVallsgabaud02aa} determined the ages and metallicities of 60 DEBs from their positions in the H-R diagram;
\citet{Chen+14mn} used DEBs to calibrate the temperature vs.\ optical depth relation for low mass stars in the {\sc parsec} theoretical models;
the mixing length for solar-type stars was investigated using LL\,Aqr by \citet{Graczyk+16aa};
\citet{HiglWeiss17aa} used 19 DEBs to study the strength of overshooting and atomic diffusion in theoretical models;
\citet{DelburgoAllende18mn} tested the ability of theoretical models to predict the masses of stars from temperature, radius and \FeH;
\citet{Tkachenko2020,Tkachenko2024} used DEBs to map the mass discrepancy for massive stars and find that theoretical models underpredict the mass of the convective core in massive stars;
and
\citet{Maxted+26mn} used the precisely-measured properties of AI\,Phe to detect differential elemental diffusion between the components.

The directly-measurable radii of these objects enable their use as calibrators of the fundamental effective temperature scale, in combination with \gaia\ parallaxes and absolute photometry. This work was initiated by \citet{Miller++20mn,Miller++22mn} and further refined \citep{Maxted+25mn} with the aim of establishing a network of precisely-characterised stars that can be used as end-to-end tests of data analysis methods for large spectroscopic surveys.

The measured physical properties of DEBs can also be used to define empirical relations connecting the properties of stars \citep{Hertzsprung23ban}. These can be simple mass-radius-temperature relations fitted to samples of stars from DEBs \citep[e.g.][]{Me09mn,Eker+18mn} or more complex relations incorporating surface gravity, temperature and metallicity \citep{Torres2010}. \citet{Enoch+10aa} and \citet{Me11mn} calculated relations giving mass and radius for known density and metallicity, suitable for use in the determination of the properties of transiting planetary systems. \citet{Moya+18apjs} calibrated a large number of relations between mass, radius, temperature, gravity, density and \FeH\ using measurements from asteroseismology, DEBs and interferometry.

DEBs are also excellent distance indicators due to their known radii and temperatures. Whilst this is less important within our galaxy, now we are in the \gaia\ era, they remain very useful in the determination of distances to nearby galaxies. They have been used to determine precise distances to the Large Magellanic Cloud \citep{Pietrzynski+13nat,Pietrzynski+19nat}, Small Magellanic Cloud \citep{Hilditch++05mn,North++10aa,Graczyk+20apj}, M31 \citep{Vilardell+10aa} and M33 \citep{Bonanos+06apj}. In turn, the cosmological distance scale can be anchored on nearby galaxies using distances from DEBs \citep{Freedman+20apj}.

\subsection{Massive eclipsing binary systems}

Massive stars are those born with masses above about 8~M$_{\odot}$, making them progenitors of core-collapse supernovae, with neutron stars (NSs) and black holes (BHs) as compact remnants \citep{Langer2012}. More than 70\% of MS massive stars are members of binary or multiple systems \citep{Sana2012,Offner2023}, with interaction among components being common and important in defining their subsequent evolutionary pathways \citep{MarchantBodensteiner2024}.
Massive stars are intrinsically rare for two reasons: they are an uncommon product of star formation, and they evolve much more quickly than lower-mass stars. While spectroscopic and interferometric surveys have helped find massive multiples, they have been limited by either orbital scales and mass ratio, or both. With the power of space-based photometry, we are now moving towards large-sample studies of massive stars with EBs.

Thanks to its survey approach, many massive EBs are being discovered with the \tess\ mission \citep{IJspeert2021,Prsa2022}. The high-precision of \tess\ photometry has allowed substantial progress to be made in many open questions, such as constraining the origin of the mass discrepancy, unknown mixing processes, and tidal circularisation and synchronisation time scales \citep{Tkachenko2020, Tkachenko2024, IJSpeert2024}). \plato\ provides us with an opportunity to substantially increase the number of massive stars with high-cadence photometry covering a long baseline.

While precise space photometry helps us to improve the number of detached EBs with massive companions in DEBCat, the long time base of \plato\ will allow us to use ETVs to constrain various multiple-star physics of massive stars. For example, evolved massive multiple systems can host compact objects, such as NSs and BHs \citep{MarchantBodensteiner2024}. Thus, \plato\ can help us improve the multiplicity statistics of massive stars. These statistics are also critical inputs to model the progenitors of merged classical Cepheids \citep{2022ApJ...940L..48P}, supernova progenitors \citep{2013MNRAS.436..774E}, and rates of compact object mergers \citep{2022A&A...659A..98S}.

Moreover, with \plato\ we can constrain mass loss, which is an important property to calibrate massive star models \citep{Vink2022_araa}. Close binaries with massive stars tend to interact via Roche-lobe overflow (RLOF) and can lead to massive Algol systems \citep{2021MNRAS.507.5013M,2022A&A...659A..98S} that show orbital period changes. ETVs have been used in combination with spectroscopic data to constrain mass-loss rates in massive stars \citep{2015A&A...581A..37L}, and we can expect to detect conservative mass transfer rates larger than 10$^{-8}$~M$_{\odot}$~yr$^{-1}$ \citep{2015A&A...575A..64N}.

Massive stars are also commonly pulsators \citep{Bowman2020}, with \tess\ detecting pressure- and gravity-mode pulsations associated with $\beta$~Cep and SPB pulsator classes in stars with masses reaching as high as 80~M$_{\odot}$ \citep{Burssens2020}. Pulsators in massive EBs provide a gold standard to calibrate models of massive star evolution --- see review by \citet{2026ARA&A..64..223S}. \plato's impact on the asteroseismology of massive binary stars is discussed in detail in section~\ref{sec:massive_pulsators}.

Apsidal motion periods range from a few years to a few hundred years, faster than those of low-mass stars \citep{Zasche_Wolf_2007,Wolf_2008,Southworth_2020}. Therefore, several apsidal motion periods of massive EBs can be constrained using \plato\ in the first 2 yr of its monitoring. The apsidal motion rate is directly related to the internal stellar density distributions in stars and therefore provides an avenue to study stellar structure complementary to asteroseismology (see section \ref{sec:aps_motion}).

\subsection{Be stars in eclipsing binaries}

The Be phenomenon describes B-type stars with Keplerian decretion discs of material that are formed by ejected material due to their high rotation rates ($\geq0.75$ of critical) and non-radial pulsations \citep{Be_Rivinius_2013}. The binary origin of Be stars is debated \citep{MarchantBodensteiner2024}, as most Be stars are observed to be seemingly single stars \citep{Bodensteiner2020} but binarity can be difficult to detect even with extensive observations. The Be stars show variations in their light curves due to the complex dynamics and interactions of material within the decretion disc and sudden mass ejections from the star itself \citep{Be_Labadie-Bartz_2022}. These properties of the decretion disc can cause variability in Be stars on timescales of hours to months to decades \citep{Be_Labadie-Bartz_2021}. Recent efforts to model the seemingly stochastic behaviour of these discs have led to successful derivations of stellar parameters for their host stars \citep{Be_Pavao_2023, Be_Figueiredo_2025}, opening up an exciting new avenue into the study of these enigmatic stars.

In this context, an important observational challenge is to separate different sources of variability that may coexist in Be binaries: coherent pulsation modes, rotational modulation, episodic outbursts, disc build-up and dissipation, and orbital effects \citep{Be_Rivinius_2013,Be_Labadie-Bartz_2022,Andrade2025}. Long, uninterrupted photometric time series are particularly valuable because disc-feeding events may occur irregularly and may be followed by slower photometric changes associated with the viscous evolution of the decretion disc \citep{Pereira2026}. When combined with spectroscopic diagnostics such as RVs, H$\alpha$ emission, and line-profile variability, such observations can help determine whether outbursts are temporally associated with pulsation beating, rotational phase, orbital phase, or binary interaction \citep{Andrade2025,Pereira2026,Rocha2026}.

The rapid rotation of Be stars has been attributed to mass transfer in an interacting binary system where the donor was an initially more massive star \citep{Be_Pols_1991}, which has lost its envelope following RLOF to the gainer. This involves transferring mass and angular momentum onto a companion (thereby causing it to spin up), and leaving behind a hot stripped star -- known as a sub-dwarf O or B (sdOB) -- or a white dwarf (see review by \citep{MarchantBodensteiner2024}). Such systems add another layer of complexity to the variation seen in Be star light curves, with contributions from both components, and the effect of the companion on the circumstellar disc. There is currently only one known eclipsing Be+sdOB binary, V658~Car \citep{Be_Amorim_2025}. Such systems offer the rare opportunity to obtain estimates for stellar radii and other vital properties for both components, and better inform future spectroscopic observations thereof. An HR diagram showing the positions of stripped stars can be found in ref.\ \citep{2025Ap&SS.370..134L}.

Considering the wide consensus that the origin of the magnetic field in stars with radiative envelopes involves mass transfer, a common envelope evolution, or a merging event
\citep{2009MNRAS.400L..71F,2008MNRAS.387..897T,2016MNRAS.457.2355S}, \citet{2026A&A...710L...5H} used spectropolarimetry to detect possible magnetic fields in a sample of seven Be stars, all showing a proper motion anomaly \citep{Kervella2019c}. Although previous spectropolarimetric studies have reported that magnetic fields in Be stars are weak or absent, in agreement with theoretical studies \citep{2018MNRAS.478.3049U}, this work presented evidence that magnetic fields in Be stars can be as strong as a few hundred Gauss.

Long-term, high-quality photometric observations for a large sample of these systems would enable accurate modelling efforts to be carried out, lead to mass estimates for both components in these systems, and provide interesting targets for spectroscopic follow-up missions. These estimates are crucial to solving the missing link in massive binary evolution theory, in addition to determining the evolutionary pathways they would take. The latter is especially important as these systems are likely progenitors of double-compact objects, future gravitational wave sources \citep{Be_Gotberg_2020}, and hydrogen-deficient supernovae \citep{Sana2012,2013MNRAS.436..774E}, objects which are the targets of many current and future space- and ground-based missions.

\subsection{Low-mass eclipsing binary systems and the radius discrepancy}
\label{sec:radiusdiscrepancy}

The radius discrepancy in low-mass stars has been observed since the first reported analysis of the SB2 EBs CM\,Dra \citep{CMDra_Lacy_1977ApJ...218..444L}, YY\,Gem \citep{YYGem_Leung_1978AJ.....83..618L} and CU\,Cnc \citep{CUCnc_Delfosse_1999A&A...341L..63D}. These are accepted as exemplars of low-mass EBs with components possessing larger radii and slightly lower effective temperatures \citep{Popper_1997AJ....114.1195P, Clausen_1999ASPC..173..265C, Torres_Ribas_2002ApJ...567.1140T, Ribas_2003A&A...398..239R} compared to the theoretical models. Later, \citet{Spada_2013ApJ...776...87S} showed that the discrepancy is not restricted to the low-mass members of EBs, but is also observed among field M dwarfs. It is seen in the components of DEBs as massive as 1\Msun, for example ZZ\,UMa \citep{Me22obs6}.

One useful empirical perspective is that chromospheric activity can systematically suppress effective temperatures while inflating radii in low-mass stars and BDs, approximately preserving bolometric luminosity. In that framework, activity-dependent corrections tied to H$\alpha$ emission can partially reconcile benchmark systems with stellar models and show that magnetic activity must be modelled explicitly when interpreting low-mass EBs \citep{Stassun2012Activity}.

Various explanations have been proposed for the discrepancy, including the effects of metallicity \citep{Berger_2006ApJ...644..475B, Rabus_2019MNRAS.484.2674R}, magnetic fields \citep{Mullan_McDonald_2001ApJ...559..353M}, magnetic activity level \citep{Lopez_Morales_2007ApJ...660..732L} and binarity \citep{2006Ribas}, but none have so far provided a satisfactory explanation for the observed radius discrepancy. Moreover, there are studies that reported no radius discrepancy for the components of some low-mass EBs \citep{Bentley_2009A&A...508..391B, Zhou_2014MNRAS.437.2831Z, Cakirli_2025MNRAS.540..612C}.
While several physical mechanisms have been proposed, recent empirical evidence demonstrates that the degree of radius inflation correlates directly with measured starspot covering fraction, providing the strongest observational support to date for a magnetic origin of the inflation phenomenon \citep{Cao2025}.

Significant observational effort is required to investigate the nature of the discrepancy across the range of low-mass stars.
Besides the individual observational studies on low-mass EBs, the ongoing Eclipsing Binaries with Low Mass companions (EBLM) project \citep{EBLM_2013A&A...549A..18T,2023Univ....9..498M}, which aims to characterise very low-mass stars in EBs, was initiated.
The EBLM project has focused on fully-convective stars ($\lesssim$ 0.35 ${\rm M_\odot}$), compiling precise mass and radius measurements for the building of empirical mass-radius relationships \citep{2017eblmiv,2019eblmV,2024eblmxiii} and showing that the radius discrepancy in this mass range is a more subtle effect than previously thought \citep{2024eblmxi,2024EBLMxii}.

The advent of space telescopes has significantly boosted the observational studies of low-mass EBs. Particularly, the \kepler\ and \tess\ missions made a significant observational contribution to the problem by providing high-precision and uninterrupted photometric observations of stars, including low-mass EBs \citep{2016KirkKepler,Prsa2022,2025KostovTESS}.
This precise space-based photometry generates follow-up studies to accompany the photometrically-observed radii with mass measurements, further constraining low-mass mass-radius relationships and radius inflation \citep{2024Liptak,2025eblmxiv,Cakirli_2025MNRAS.540..612C}.

Benchmark EBs remain especially valuable because they provide direct, model-independent masses and radii. In young systems, comparisons with pre-MS tracks show that current models can deviate strongly below about 1\,M$_\odot$ and that tertiary companions may contribute to the scatter, underscoring the need for more homogeneous samples \citep{Stassun2014PMS}.
The \plato\ mission would provide an excellent opportunity for further observational investigations of low-mass stars in EBs, continuing data contribution in terms of space photometry, constraining mass-radius relationships and further exploring radius discrepancy from fully to partly-convective M-dwarfs.

\subsection{Brown dwarfs in eclipsing binary systems}

BDs are substellar objects with masses below the hydrogen-burning limit ($\sim$0.072–0.075 M$_\odot$), preventing them from sustaining stable hydrogen fusion in their interiors \citep{2000ARA&A..38..337C,2001RvMP...73..719B}. \citet{Eschen24} found that there are seven known transiting BDs from the $\sim$50 known \citep[e.g.,][]{Vowell2025,2025AJ....169...64B,Zhang2026,2025A&A...696A..44B,2025AJ....169..246L} within the \plato\ LOPS2 field. Such objects have similar transit depths to hot Jupiters, and the \tess\ mission has discovered over half of the known sample, with follow up work including spin-orbit alignment \citep{Vowell26, Doyle25}, and high-resolution emission spectra. \plato\ observations of these objects promise improved constraints on their radii, and any future discoveries will help to better populate this sparse region known as the BD desert \citep{2000PASP..112..137M,grether}. These additional constraints will allow  more thorough testing of irradiated substellar models and radius inflation \citep{mukherjee, henderson24}.

Additionally, \plato's long mission lifetime opens up the possibility of observing long-period Jupiters and BDs that \tess\ may be insensitive to. The combination of multi-mission data will further extend the time coverage and reduce the incompleteness of individual missions. The larger statistics will help to address the origin of the BD desert, which is often attributed to differences in formation mechanisms (e.g.\ \citep{MaGe}), although recent studies have struggled to replicate this work when analysing eccentricity and metallicity \citep{Vowell2025,2025AJ....169...64B}.
Furthermore, the \plato\ studies of BDs will benefit from a joint analysis with the long-time-series astrometry of \gaia\ DR4 \citep{Parviainen22}. These astrometric changes are more likely to be detected for a high-mass companion such as a BD, although existing RUWE measurements do not hint at the existence of any of the known transiting systems.

The capability of \plato\ to characterise BD atmospheres is extremely interesting in the context of comparative studies of BDs, exoplanets, and free-floating planets. Questions to be addressed include cloud dynamics, star-planet atmosphere interaction and dayside brightness, which has been addressed for the evolved form of these systems \citep[e.g.][]{Amaro}, but not yet fully for BDs orbiting main sequence (MS) stars other than in the infrared \citep{beatty18,beatty19}. For example, prompted by (not unexpected) variation in dayside brightness between multiple visual (\tess) and mid-infrared (\textit{Spitzer}) wavelength regimes, Parviainen et al.\ \citep{Parviainen22} suggested variation in KELT-1b, between the overlapping passbands of CHEOPS and \tess, which were interpreted as evidence for high dayside albedo by \cite{beatty20} or as a varying albedo or variable cloud cover \citep{Parviainen22}. The \plato\ mission, given its own overlapping passband, could search easily for cloud cover changes in the seven LOPS2 BDs with repeated observations. Isolated BDs show variations in cloud cover over periods of a few days to months \citep{Apai21}.

A particularly interesting and rare case is binaries with two BD components. There are many widely separated well-resolved BD+BD binaries \citep[e.g.,][]{2006Sci...313.1279J,2009ApJ...691.1265L,2026A&A...708A.378C}, but the masses and the radii of their components remain unknown due to the mass-radius-age-temperature degeneracy that affects all BDs. We have as yet only discovered two SB2 eclipsing BD binaries that allow us to constrain their physical parameters: 2M0535$-$05 \citep{Stassun2006BD} and 2M1510A \citep{2020NatAs...4..650T}. They are both young and members of star forming regions or moving groups with known ages, providing a benchmark against which BD structure and evolution models can be verified. Furthermore, these systems bridge the formation mechanisms of stars and planets, because as close binaries they must have formed not unlike binary stars, but their masses place them near the low side of the mass distribution, close to the planetary regime. Finding more such systems, of a wider variety of ranges and masses, would be an important result from \plato, although their faintness in the optical will make this difficult. At the substellar boundary, 2M0535$-$05 remains a cautionary example that activity can alter the observed temperature ordering in an EB, making such benchmarks crucial for interpreting the low-mass end of stellar and substellar evolution \citep{Stassun2006BD}.

\subsection{Young eclipsing binary systems}
\label{sec:young_ebs}

Young eclipsing binaries (YEBs) yield some of the most direct and reliable measurements of stellar masses and radii, since the combined analysis of photometric eclipses and SB2 RV curves provides largely model-independent fundamental parameters \citep{Torres2010,Serenelli2021}. Because these systems probe the pre-MS phase, during which stellar radii, luminosities, and effective temperatures evolve rapidly, they offer stringent empirical tests of theoretical evolutionary models, particularly for low- and intermediate-mass stars \citep[e.g.][]{Stassun2014,Gillen2017}.

Despite substantial progress, important discrepancies remain between models and observations. Many PMS EBs exhibit inflated radii, lower effective temperatures, or luminosities that cannot be reproduced simultaneously by standard evolutionary calculations. Magnetic activity, starspots, accretion history, and remaining limitations in the treatment of convection and stellar interiors have all been proposed as possible explanations \citep[e.g.][]{Stassun2014,Gillen2017}. A larger and more homogeneous sample of well-characterised YEBs spanning a broad range of masses, ages, activity levels, and orbital properties is therefore required to calibrate PMS evolutionary tracks and establish the physical origin of these discrepancies.

Wide-field surveys and space missions such as \kepler, K2, and \tess\ have considerably increased the number of known PMS eclipsing binaries. Recent examples include Mon-735, THOR-42, V1200~Cen, RX~Gru, TOI-450, and MML~48 \citep{Gillen2020,Murphy2020,Marcadon2020,Marcadon2026,Tofflemire2023,MML48_2025}. Nevertheless, the known population remains relatively small and does not yet fully sample the parameter space needed for robust empirical calibration, especially for active low-mass systems, binaries with inflated secondaries, very young systems, and binaries associated with circumstellar or circumbinary material.

A particularly valuable but still rare class consists of YEBs that retain circumstellar or circumbinary material. Infrared excesses, variable extinction, emission-line diagnostics, and spatially resolved millimetre observations can reveal remnant discs, streams, cavities, and accretion structures whose properties can be investigated together with the stellar and orbital parameters. These systems uniquely connect PMS stellar evolution with disc evolution and binary--disc interactions, including accretion, angular momentum exchange, eccentricity evolution, disc clearing, and the formation of inner cavities. They also provide direct observational constraints on the initial conditions for planet formation in binary systems.

The greatest progress will come from combining long-baseline, high-precision photometry with spectroscopic, infrared, and millimetre follow-up. Photometry provides eclipse morphology, rotation, starspot evolution, flares, ETVs, and apsidal motion; spectroscopy yields dynamical masses, temperatures, activity indicators, and accretion diagnostics; and spectral energy distribution modelling or resolved disc observations constrain the distribution and thermal properties of the surrounding material. Such a multi-technique approach will improve empirical PMS mass--radius relations, clarify the origin of radius inflation, reveal how young binaries exchange angular momentum with their natal discs, and test models of early stellar and planetary-system evolution.

The scientific potential of young EBs is particularly well matched to the observing capabilities of \plato. Its long observing baseline, high photometric precision, and continuous monitoring of bright stars will enable the discovery and homogeneous characterisation of YEBs over a wide range of masses and evolutionary stages, while simultaneously tracing rotational modulation, starspot evolution, flares, ETVs, and apsidal motion. Combined with ground-based spectroscopy and infrared or millimetre observations, \plato\ will provide a comprehensive view of the stellar, orbital, and circumstellar properties of these systems. Such a coordinated multi-wavelength approach will substantially enlarge the benchmark sample of PMS EBs, improve empirical calibrations of PMS evolutionary models, and establish YEBs as unique laboratories for investigating the coupled evolution of stars, circumstellar discs, orbital dynamics, and the initial conditions for circumbinary planet formation.

\subsection{Long-period eclipsing binaries}

\begin{figure}
    \centering
    \includegraphics[width=\linewidth]{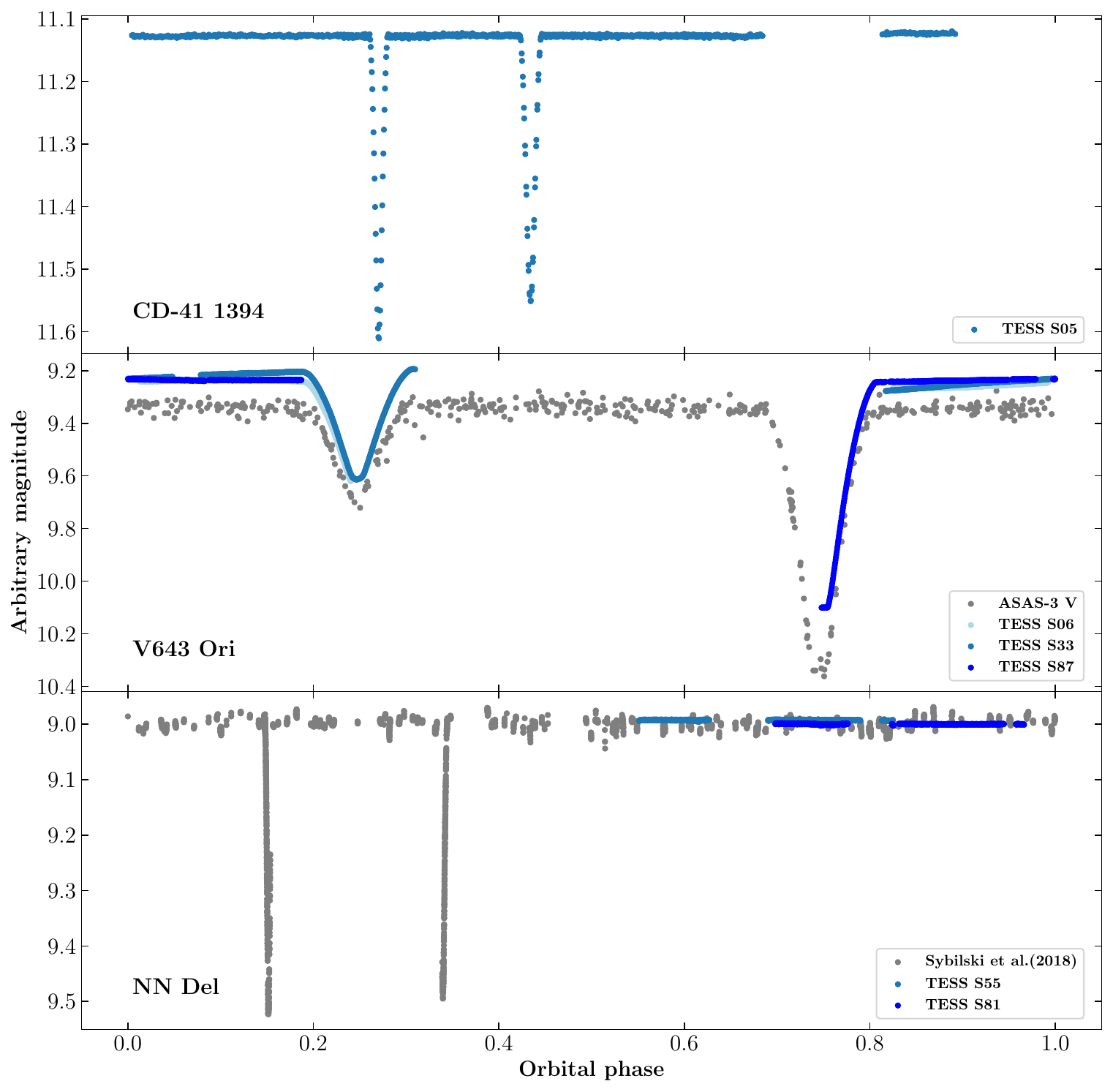}
    \caption{Phase-folded light curves of three long-period systems, showing difficulties with \tess\ data. Top: Single-sector light curve of a 17.6~d system CD~$-$41~1394, showing only one set of eclipses. This system is in the LOPS2 field. Middle: the double-giant 52.4~d system V643~Ori, for which three \tess\ sectors are available (shown with different shades of blue), and still do not fully cover both eclipses. Grey points show the ASAS-3 $V$-band data, used by \citet{Ratajczak2021}. Bottom: the double-main-sequence system NN~Del, which is the longest period MS DEB in the DEBCat catalogue (99.3~d). The available \tess\ data (blue) do not cover the eclipses. Grey points show a $V$-band light curve obtained from the ground \citep{Sybilski2018}.}
    \label{fig:longP}
\end{figure}

Long-period\footnote{The meaning of the term ``long-period'' is vague, and it may refer, depending on the science case, to binaries with orbital periods spanning a large range of values. In this Section we have in mind systems with an orbital period of the order of weeks or longer.} EBs usually come in one of the two flavours: (i) double-MS stars, with no or negligible tidal interactions, useful e.g.\ for benchmarking, or (ii) containing one or two red giants, useful for studies of late evolutionary stages, and often showing oscillations.

\begin{figure*}
    \centering
    \includegraphics[width=\textwidth]{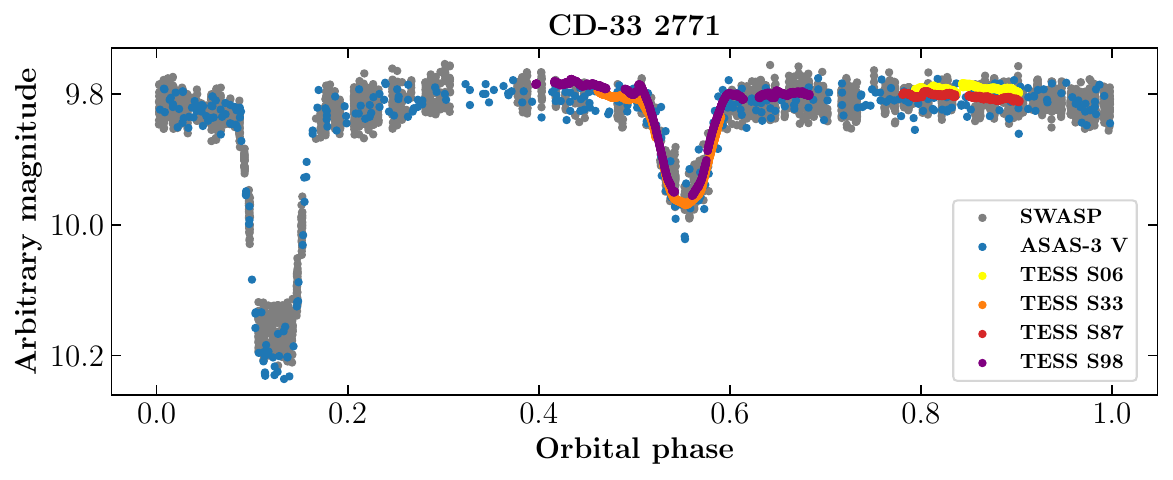}
    \caption{Phase-folded light curves of a 200-d period EB CD-33~2771, located in the LOPS2 field. The SuperWASP (grey) and ASAS-3 (blue) data have been used in \citet{Ratajczak2021}. \tess\ light curves from four sectors -- 06 (yellow), 33 (orange), 87 (red), and 98 (purple) -- cover only a small fraction of the orbit, a single eclipse, and significantly overlap. The \tess\ data alone clearly do not allow for a proper study, and continuous observations with \plato\ are needed.}
    \label{fig:200d}
\end{figure*}

The \kepler+K2 and \tess\ missions are to date the best and most used sources of the high-precision time-series photometry of a large number of EBs. \kepler\ was focused on a smaller region on the sky, thus fewer targets, limiting the number of long-period systems available for more detailed studies. \tess\ and K2 observe(d) individual pointings for only 27 and 80 days, respectively, so are not the optimal missions for gathering data for EBs with orbital periods longer than that. Even though \tess\ returns to observe a certain field after approximately a year, the majority of the sky has been visited no more than four times during the first 7 years of operations (cycles 1 to 96), with the obvious exception of the Continuous Viewing Zones (CVZs) and their immediate surroundings. As a result, many previously known long-period DEBs were not identified in the \tess\ EB Catalogue\footnote{\url{https://tessebs.villanova.edu/}} (only 62 entries for $P>28$~d). They often have just a single or no eclipses in the \tess\ data, and their full phase coverage comes from ground-based surveys with worse precision and cadence (ASAS-SN, SWASP, OGLE), or from dedicated observations. The possibility of having continuous observations for at least 2 years, with quite a large FOV, gives \plato\ a clear advantage in this work. The LOPS2 field partially covers the \tess\ southern CVZ, but still includes areas visited by \tess\ only two or three times.

In the past, with even fewer \tess\ visits per position, several studies relied on a combination of satellite and ground-based data, or simply ignored the available \tess\ photometry, because the eclipses were not covered. For example, \citet{Ratajczak2021} presented seven DEBs with orbital periods between 20 and 200 days, and used \tess\ data for three of them. Similarly, \citet{Rowan25} studied eight systems with periods between 30 and 70 days, using \tess\ data for four, and in \citet{Helminiak2024} there are four targets with $P>20$~d, for two of which the \tess\ data are ignored. Having the full orbital coverage, or at least both eclipses, would definitely be beneficial for those omitted systems. Even for shorter-period systems, e.g.\ those with $P$ between $\sim$15 and 28 days, there is a risk that each eclipse (primary plus secondary) will appear only once during a single \tess\ sector, and precise orbital period measurements must be obtained from elsewhere. Such a situation occurred e.g.\ for AI~Phe \citep[$P\sim24.6$~d][]{Maxted2020_AIPhe} and CD\,-41\,1394 (17.6~d, Fig.~\ref{fig:longP}, to be observed by \plato).

The aforementioned shortcomings are depicted in Fig.~\ref{fig:longP}. Apart from CD-41~1394, it shows two other long-period systems -- V643~Ori \citep{Ratajczak2021} and NN~Del \citep{Sybilski2018,Gallenne2019}. The former is a double-giant system, possibly formed through a merger that occurred in a hierarchical triple. At the time of publication, only two \tess\ sectors were available -- 06 and 33 -- both covering only the secondary eclipse. The analysis therefore had to rely on the ASAS-3 data. The latter is a pair of MS stars on a very long period orbit of 99.3~d, which is the longest among MS+MS pairs listed in the DEBCat catalogue. As seen in the figure, \tess\ still has not covered its eclipses.

An even more interesting case is CD\,$-$33\,2771 (ASAS J061016-3321.3), studied by \citet{Ratajczak2021}, and shown in Fig.~\ref{fig:200d}. It is a pair of red giants (33.3+12.3~R$_\odot$) located in the LOPS2 field. As seen in the figure, \tess\ data cover only one eclipse, and are insufficient for a proper model, but they reveal a low-amplitude ($\sim$3.5~mmag) quasi-periodic ($\sim$4.1~d) variability. This system will be a \plato\ target. The importance of binary stars containing red giants, and perspectives for their studies with \plato, are described later in the text.

In the Large Magellanic Cloud (LMC), a considerable number of EBs composed of evolved giant components have already been studied (e.g.\ \citealt{Graczyk+18apj,2024A&A...692A.110R}). Several were observed by the OGLE project \citep{1997AcA....47..319U,2003AcA....53..291U,Udalski+15aca} with light curves of remarkable coverage in the $I$-band, exhibiting orbital periods greater than 100\,d. This sample consists mostly of low- to intermediate-mass giants—typically faint systems where both components are in a similar evolutionary stage, covering a wide range of metallicities, ages, and physical properties. While the LMC is part of the LOPS2 field, the challenge of observing extragalactic sources is imposed by the relatively large pixel size of the mission, which for a highly crowded region such as the LMC might reduce the quality of the observed data due to additional light collected that does not belong to the observed source. Many of these sources, nevertheless, might be observed with the N-CAMs, and depending on their angular separation with respect to surrounding sources, might hold significant potential for a deeper analysis of these unique extragalactic sources.

\subsection{Eclipsing binaries in star clusters}

The shared birthdate and metallicity of cluster stars enables ensemble studies through observations of colour-magnitude diagrams (CMDs) of open and globular clusters. Pre-interaction EBs in clusters can be assumed to represent the whole cluster population and thus their properties can constrain the cluster distance and age \citep{Southworth2004a,2004MNRAS.351.1277S,Brogaard2010}. This can, for example, be done through mass-radius diagrams. However, by exploiting the fact that the same model has to match the binary component parameters and the cluster CMD, model physics can be constrained along with the cluster age. Examples include helium content and enrichment (NGC 6791, \citep{Brogaard2012}; Hyades, \citep{Brogaard2012}) and convective core overshoot (NGC 2506, \citep{Knudstrup2020}). If multiple EBs are found in the same cluster the constraints are tighter, and sometimes this allows even non-eclipsing binary members to be utilised as well \citep{Brogaard2021b}.

In clusters where solar-like oscillations are measured for giant stars, eclipsing members can be exploited to test and improve asteroseismology. \citet{Brogaard2012} did this as the first independent test of mass estimates from asteroseismic scaling relations. Similar comparisons have been made for NGC 6819 \citep{Handberg2017}, and more detailed work is possible and expected for K2 clusters with both known EBs and oscillating giants like the globular cluster M4 \citep{Kaluzny2013,Miglio2016,Tailo2022,Howell2022} and Ruprecht 147 \citep{Torres2018,Torres2019,Torres2020,Lund2024}.
Such work, which is essential for establishing and improving the accuracy of stellar age estimates through improvements to stellar models and asteroseismic methods, can be continued with \plato, as there are several open clusters in the LOPS2 field. Although the relatively large pixel scale will be a complication for both measurements of stellar oscillations of giant members and eclipses of binaries, we know from \tess\ observations that both are observable, even with a larger pixel scale. \tess\ observations have revealed both solar-like oscillations of giant stars \citep{Li2024,Li2025} and an EB \citep{Torres2020b} in NGC 2516 and several examples of additional EBs in NGC 2232 \citep{Frasca2023}, NGC 188 and NGC 7789 (Brogaard et al., in prep). For massive stars, \tess\ observations of young open clusters have also demonstrated a high pulsator and relatively large EB fraction (see \citealt{Nardini2025, Nardini2026}), which means the \plato\ yield for similar systems should also be excellent.

\plato\ will be useful both for exploitation of known eclipsing cluster members and for the discovery of additional ones. Complementary observations with another space telescope, such as the Danish STars and EoxPlanets (STEP)\footnote{\url{https://step.phys.au.dk}} mission, which is planned to launch in 2027 and thus could perform simultaneous observations with \plato, will be helpful to disentangle contamination in the crowded fields. This will allow significant improvements to open cluster age estimates and stellar model physics, as well as development and refinements of measurement techniques to push lower on the MS and to fainter clusters. The work will therefore also serve as preparation for using binary stars for enhancing the outcome of future high spatial resolution time-series space mission observations of other globular and open clusters \citep[e.g.\ HAYDN;][]{Miglio2021,Miglio2025}.

\subsection{Tidal effects}

Tides govern the long-term orbital and rotational evolution of close binaries, and thereby help set the initial conditions for mass transfer and for the formation of compact binary systems. Tidal dissipation drives these systems toward their equilibrium state: a circular orbit, with both stars rotating at the orbital frequency around axes aligned with the orbital axis \citep{Hut1980}, although the tidal torque can change sign over a range of rotation rates, blurring the notion of a unique synchronised state \citep{Townsend2023}. The dissipation is thought to be caused by turbulent friction acting on the equilibrium tide in convective envelopes \citep{Zahn1977} and by the damping of tidally excited waves, the dynamical tide, in radiative envelopes \citep{Zahn1975}. More recent theoretical work has focused on the dissipation of tidally excited inertial waves in the convection zones of rotating stars \citep{2007ApJ...661.1180O,Barker2022}, on hydrodynamical simulations of the turbulent friction \citep{DuguidBarkerJones2020}, and on resonance locking between the orbit and stellar oscillation modes \citep{ZanazziWu2021}. However, the efficiencies predicted for these mechanisms are uncertain by orders of magnitude \citep[see][for reviews]{Ogilvie2014,Barker2025}, and observations of binary populations remain the primary way to calibrate tidal timescales. Such observations can draw on three observables: the orbital eccentricities, the stellar rotation rates, and the orientations of the stellar rotation axes. \plato\ is well placed to address open questions to each of these.

\begin{figure}
    \includegraphics[width=\columnwidth]{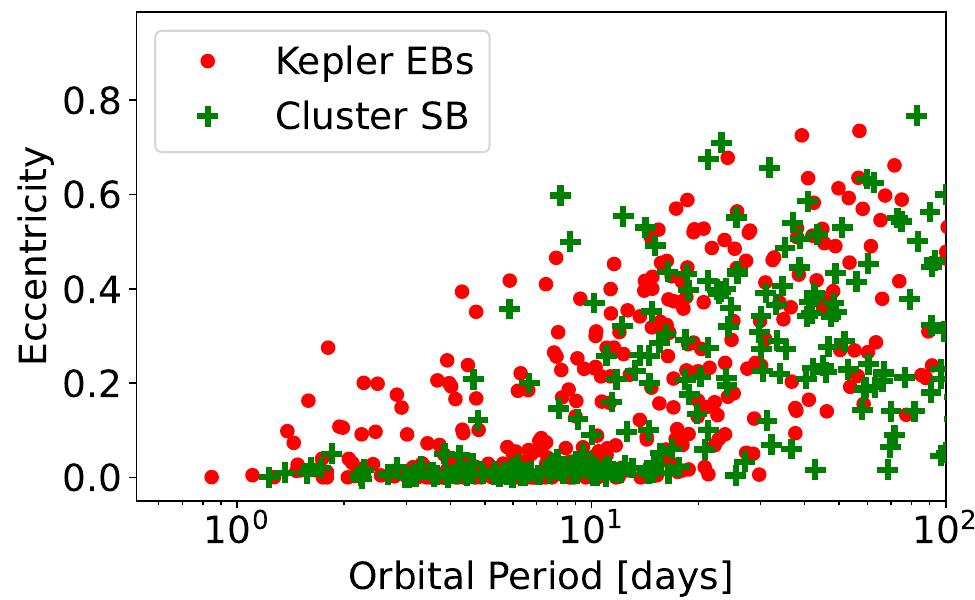}
    \caption{The periods and eccentricities of binary stars from \citet{Windemuth_et_al_19} by \kepler: red circles and RV surveys of open clusters from \citet{Meibom_Mathieu_05} (and references therein): green plusses. The effect of tides is to circularise the short-period orbits, while at long periods tides are too weak to have an appreciable effect on the eccentricity. Error bars have been suppressed for clarity.}
    \label{fig:period_eccentricity}
\end{figure}

Fig.\ \ref{fig:period_eccentricity} clearly shows the effect of tides on the eccentricity of binary stars. One can observe in that figure that binaries with short orbital periods, which experience strong tides, are found in preferentially circular orbits. In comparison, at long orbital periods, where tides are weak, the distribution of eccentricities is rather broad.

\begin{figure}
    \includegraphics[width=\columnwidth]{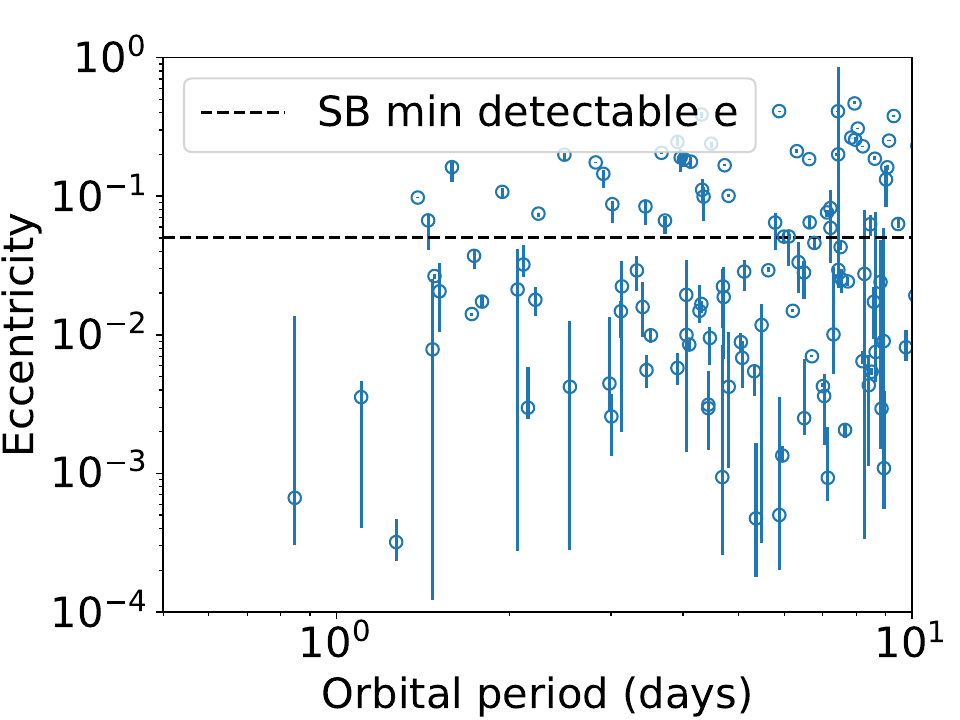}
    \caption{The periods and eccentricities of \kepler\ EBs from \citet{Windemuth_et_al_19} highlighting the value of high-precision photometry in detecting non-zero, yet extremely small orbital eccentricities.}
    \label{fig:kepler_p_e_zoomed}
\end{figure}

High-precision, long duration photometric surveys, like \plato, provide exquisite measurements of the orbital properties, allowing this process to be studied in detail. In particular, the timing and duration of eclipses enable measurements of extremely small deviations from circular orbits compared to other methods, such as RVs. This in turn allows us to probe tidal physics at much shorter orbital (and hence tidal) periods than would be possible without such observations. Fig.\ \ref{fig:kepler_p_e_zoomed} zooms in on the systems with very low eccentricity from \citet{Windemuth_et_al_19}, showing the large number of systems with eccentricity orders of magnitude smaller than is typically detectable by RV observations (typically 0.05 or larger). Such photometric eccentricities require care, though. Values that rest on the fitted eclipse durations, rather than on the displacement of the secondary eclipse from orbital phase 0.5, can be overestimated, and in the \kepler\ catalogue shown in Figs.\ \ref{fig:period_eccentricity} and \ref{fig:kepler_p_e_zoomed} this bias reveals itself as an overabundance of arguments of periastron near $\pm 90^\circ$ \citep{Justesen_Albrecht_21}.

In equilibrium-tide theory, tides damp the orbital eccentricity as long as the stars rotate slower than about 1.6 times the orbital mean motion \citep{Hut1981,EggletonKiselevaHut1998}, which is the case for nearly all close binaries. More rapidly spinning stars, for example young stars, can instead excite the eccentricity. Comparisons of open clusters of different ages suggested that the transition period between circular and eccentric orbits, the circularisation period, grows with age \citep{Meibom_Mathieu_05}. However, the per-cluster determinations rest on a couple of dozen binaries each, and recent large-sample studies find little or no dependence on age: \citet{Zanazzi2022} found that the \kepler\ binaries encode two circularisation periods, near 6\,d for the bulk of the circular binaries and near 3\,d for the envelope of the eccentric systems, and \citet{2023MNRAS.522.1184B} found the transition period of \gaia\ SBs to vary with effective temperature but not with age. The dependence on effective temperature, in contrast, is found consistently, also among samples of EBs \citep{VanEylenWinnAlbrecht2016,Justesen_Albrecht_21,IJSpeert2024}.

The open question is thus when binaries circularise: mainly during the pre-MS, as resonance locking and inertial-wave dissipation would allow, or gradually during the MS, as the cluster comparisons suggested. Here \plato\ can contribute something qualitatively new. Asteroseismology will provide ages, masses, and radii for thousands of stars with detectable oscillations \citep{goupil2024predicted}. For binaries with an oscillating component, circularisation can then be traced as a function of age and stellar structure directly, system by system, rather than through cluster membership. Tidally enhanced magnetic activity can suppress these oscillations in the tightest binaries \citep{Gaulme2014}. The subgiants in the \plato\ samples are of particular interest in this context, as their deepening convective envelopes should circularise orbits out to markedly longer periods. This classical test of equilibrium-tide theory \citep{1995A&A...296..709V} has been revisited with a much larger sample of evolved binaries from APOGEE \citep{2018ApJ...867....5P} and with asteroseismically characterised red giants observed by \kepler\ \citep{Beck2018b}. A recent \gaia-based study of red-giant binaries found evidence that circularisation extends to longer orbital periods than predicted \citep{DewberryWu2025}, adding to the case for empirical calibration.

For the stellar spins, the open question is whether close binaries in fact settle at the predicted synchronous (or pseudosynchronous in eccentric orbits) rotation rates, and why a substantial fraction of them do not (see also Section~\ref{sucsec:tidal_effects_by_pulsation}). The long time coverage, high precision, and high cadence of \plato\ will allow measuring the spin of some low-mass stars in binaries from the spot modulation of their light curves  \citep[e.g.][]{Lurie_et_al_17}, from mode-splitting using asteroseismology, and from the precession rate. While each of these measures suffers from unique selection effects and caveats (e.g.\ differential rotation can affect spot-based periods), taken together they should provide broad coverage and mutual cross-checks.
Since the spin angular momentum is orders of magnitude smaller than the orbital angular momentum, the effects of tides on the spin can be detected out to much larger separations, allowing tidal physics to be probed at much longer orbital (and hence tidal) periods than is possible with eccentricities.

The orientations of the rotation axes are the least explored of the three observables. Ensemble studies combining Rossiter-McLaughlin measurements with apsidal-motion rates indicate that the components of close binaries tend to rotate around axes aligned with the orbital axis, with notable exceptions, and that these exceptions occur preferentially in eccentric systems \citep{Sybilski2018,MarcussenAlbrecht2022,Marcussen+2024}. Rossiter--McLaughlin campaigns are extending such measurements to EBs with M-dwarf secondaries \citep{KunovacHodzic+2020}. The best known exceptions are DI\,Her, whose stars rotate around axes nearly perpendicular to the orbital axis \citep{Albrecht+2009}, and AS\,Cam \citep{Pavlovski++11apj}. These findings resolved a decades-old disagreement between the observed and predicted apsidal motion of the systems, and illustrates that spin directions are also needed for the interpretation of apsidal-motion rates (Section~\ref{sec:aps_motion}), as unrecognised misalignment biases the inferred internal structure constants. The open question here is the origin of the misalignments, and in particular whether the preference for eccentric orbits points to excitation by third bodies or to primordial misalignments that tides have not yet erased.

\plato\ photometry will constrain the orientations of rotation axes in several ways. Starspots that are occulted during eclipses trace the sky-projected obliquity of the eclipsed star, and gravity darkening carries information on the spin directions of rapidly rotating components \citep{Barnes2009,PhilippovRafikov2013}. A combination of these effects with earlier Rossiter-McLaughlin measurements yielded the three-dimensional obliquities of DI\,Her \citep{LiangWinnAlbrecht2022}. Furthermore, in misaligned systems the rotation axes precess around the total angular momentum vector, which slowly changes the projected rotation speeds and the eclipse profiles. Such precession has been inferred spectroscopically for CV\,Velorum \citep{Albrecht+2014}, which lies in the LOPS2 field \citep{Me26obs3}, and the long photometric coverage of \plato\ might make it measurable photometrically. In addition, many of the EBs observed by \plato\ will be bright enough for Rossiter-McLaughlin follow-up observations with small and mid-sized telescopes.

The long time coverage, high precision, and high cadence of \plato\ will allow measurements of the spin of some low-mass stars in binaries from the spot modulation of their light curves  \citep[e.g.][]{Lurie_et_al_17}, from mode-splitting using asteroseismology, and from the precession rate. While each of these measures suffers from unique selection effects and caveats (e.g.\ differential rotation can affect spot-based periods), taken together they should provide broad coverage and mutual cross-checks. Since the spin angular momentum is orders of magnitude smaller than the orbital angular momentum, the effects of tides on the spin can be detected out to much larger separations, allowing tidal physics to be probed at much longer orbital (and hence tidal) periods than is possible with eccentricities.

Combining \plato, \tess\ and \gaia\ photometry can provide extremely long time coverage, useful for detecting apsidal precession, activity cycles, and the latitudinal distributions of eclipsed spots. Including broad-band surveys such as 2MASS, SDSS and PanSTARRS could help probe orbital evolution due to tidal effects. This is further enhanced by asteroseismology, since it can provide independent spin measurements and high-precision ages. High-precision photometry will also help with detecting dynamically relevant third bodies which could be artificially pumping up the eccentricity or affecting the tidal analysis in other ways.

\subsection{Apsidal motion}
\label{sec:aps_motion}

In close eccentric binaries, tidal interactions lead to dynamical deformations of stellar surfaces and non-spherically symmetric gravitational fields. The most prominent manifestation of this effect is the secular change of the longitude of periastron of the orbit, a movement known as apsidal motion. The apsidal motion rate is made of two contributions: the Newtonian contribution arising from the stellar rotation and tides occurring between the two stars, and the general-relativistic contribution \citep{shakura85}. The Newtonian contribution itself is directly related to the internal stellar structure constants of the stars, $k_2$, which depend on the stellar internal density profiles. It is thus a measure of the mass distribution between the stellar core and envelope.
When a star evolves, its $k_2$ decreases, making this quantity a good indicator of stellar evolution \citep{claret19, claret23, claret24}. Convective core sizes, convective boundary mixing, and internal mixing efficiencies affect the evolution of $k_2$ \citep{rosu25}. Measuring the apsidal motion rate hence provides a powerful and independent diagnosis of the density stratification inside stars and the convective core sizes \citep{rosu20a}. Furthermore, apsidal motion allows us to test gravitational theories in the few cases where the general-relativistic contribution dominates the Newtonian one \citep{Gimenez85apj,baroch21}. 

The apsidal motion technique to probe the interiors of stars is a challenging technique that has been known for decades, but was starved of long-baseline spectroscopic and photometric data as well as detailed binary-star evolution models until recently. Its measurement requires either long-baseline high-accuracy spectroscopic observations and/or precise photometric observations. Indeed, the apsidal motion is either measured based on RV curves \citep {rosu20b, rosu22a, rosu22b, rosu23} or on times of minima of the eclipses \citep{claret21, hong16, zasche20, 2024A&A...690A.231W}. \tess\ has revolutionised the field by allowing us to derive apsidal motion rates with better than 1\% accuracy \citep{claret21}. \plato\ will allow us to go one step further and constrain the internal structure of massive stars, crucial to confront stellar evolution models.

\subsection{Eclipse timing}

Accurate and precise determination of mid-eclipse times is of crucial importance for ensemble timing studies. ETVs are generally caused by the presence of a circumbinary companion via the light-travel time effect \citep{1990BAICz..41..231M}, also known as the R\o{}mer delay, or through dynamical perturbations (see e.g.\ \citealt{2015MNRAS.448..946B}). The ETV method has been extensively used to detect compact hierarchical triples (see Section~\ref{sec:multi}) and substellar circumbinary companions \citep{2016A&A...587A..82W,2018A&A...620A..72W,2021A&A...647A..65W,Marcadon2026} from both space-based and ground-based surveys. There are, however, several other effects that can produce ETVs, such as starspot migration \citep{Tran2013,Balaji2015} and apsidal motion \citep{baroch21,claret21}. For example, \citet{Balaji2015} presented a detailed analysis of 414 \kepler\ EBs exhibiting spot-induced ETVs and investigated the influence of binarity on stellar activity. By measuring the apsidal motion in eccentric EBs, it is also possible to test general relativity and stellar structure models.

Due to its simplicity, the classic method of \citet{1956BAN....12..327K} has been widely used for the determination of mid-eclipse times. This method consists in estimating the time coordinate of an idealised vertical symmetry axis of an eclipse and requires a large enough number of data points, equally spaced, covering the eclipse; see also its improvement for high-precision photometry by \citet{2020Galax...9....1D}. Several other techniques, based on a template approach, have been developed over the last decade to extract ETVs from large sky photometric surveys \citep{Conroy2014,2015MNRAS.448..946B,2018MNRAS.480.4557L,2024ApJ...976..242M}. In contrast to the \citet{1956BAN....12..327K} method, template-based techniques are not limited by the number of data points, as only two or three data points are needed to constrain the mid-time of an individual eclipse \citep{2022MNRAS.509..246H}. The quality of the measured mid-eclipse times will then depend on the choice of the template model used to describe the eclipse/light-curve profile. Given the diversity and potential complexity of EB light curves, various template profiles have been proposed in the literature, e.g.\ a chain of $n$th-order polynomials \citep{2008ApJ...687..542P}, a high-order polynomial function \citep{2015MNRAS.448..946B}, or a set of phenomenological model functions \citep{2015A&A...584A...8M,2024ApJ...976..242M}. However, the choice of an inappropriate template model may lead to inaccurate and misleading results, and thus requires careful attention. In this context, the high-cadence and high-precision photometry from \plato\ will offer an unique opportunity to quantify and compare the differences between various eclipse timing procedures used by the EB community.

ETVs of DEBs are suitable for calibrating the internal clocks on space missions that require high timing accuracy. This has been done for \tess\ \citep{2020AJ....160...34V}, CHEOPS \citep{2024A&A...687A.302F} and JWST \citep{2025AJ....169...21S}. and will be done for \plato\ using AA\,Dor \citep{Rauer+25exa}. A deeply-eclipsing binary can give extremely precise timings: \citet{Me26obs2} modelled 40 sectors of \tess\ observations of BS\,Dra and found that the timing scatter between individual sectors was only 0.37\,s.

\subsection{Eccentric ellipsoidal binaries}\label{sec:ecc_ell_bins}

These systems provide an unique laboratory for studying the complex interplay between tidal forces and stellar interiors. They are characterised by high orbital eccentricities and distinctive photometric variations that occur during periastron passage, primarily driven by tidal distortion, gravity darkening, and mutual reflection effects \citep{Thompson+12apj,dong2013exploring}. The resulting light curves exhibit a characteristic pulse shape (leading to their alternative name of ``heartbeat stars''), which can be modelled to provide precise constraints on orbital parameters such as inclination and eccentricity, even in the absence of RV data \citep{nie2017orbital}.

\begin{figure*}
    \includegraphics[width=\textwidth]{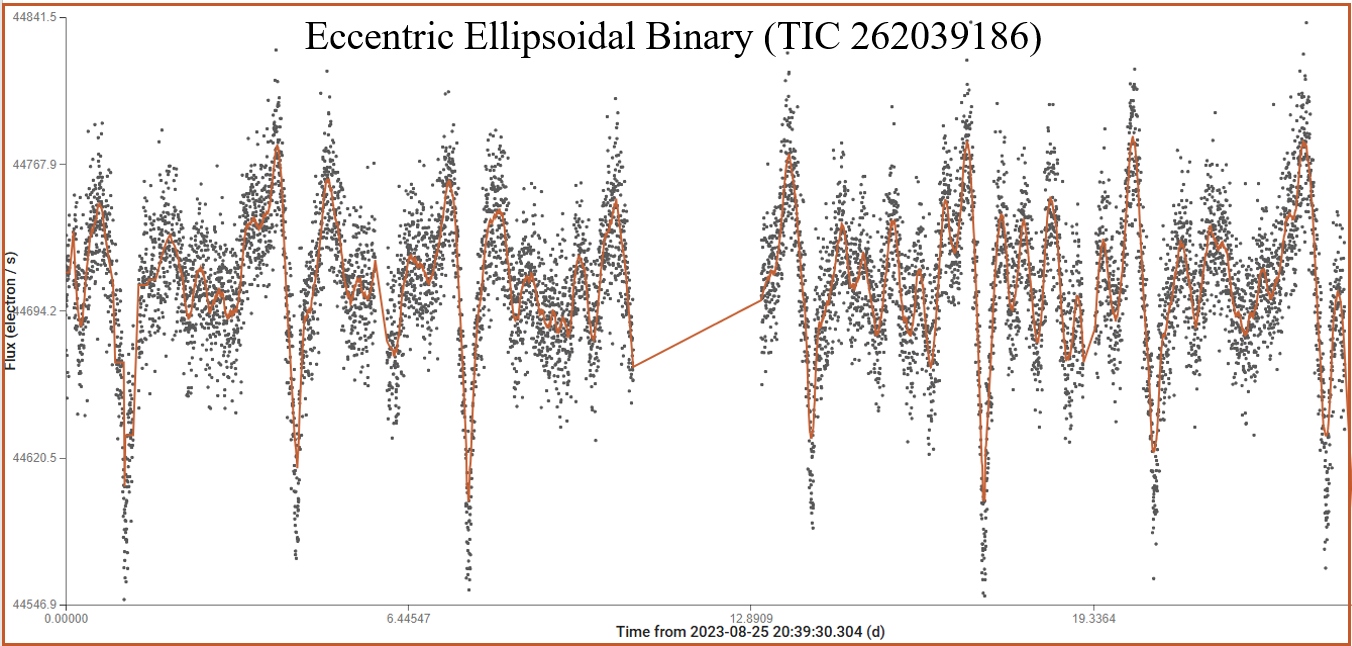}
    \caption{The light curve of eccentric ellipsoidal binary example from \tess.}
    \label{fig:eebinary}
\end{figure*}

Fig.~\ref{fig:eebinary} clearly shows these pulses on the eccentricity of binary stars. One objective for the \plato\ mission in this context would be to combine such high-precision light curves with asteroseismic analysis \citep{Rauer+25exa} to determine the precise ages and internal structures of the components \citep{goupil2017expected}. This synergy will provide unprecedented insights into how tidal effects influence stellar rotation, internal mixing, and secular evolution over time \citep{bolmont2016effect}.

The high-precision photometry from \kepler\ and \tess\ has significantly expanded our census of these systems, revealing diverse architectures ranging from massive stars to low-mass companions \citep{southworth2021space}. Advances in binary modelling, such as representing close systems using prolate ellipsoids, have further refined our ability to extract physical parameters from these light curves \citep{elipe2023close}. Building upon this foundation, \plato's high-precision and long-baseline photometry will enable the detection of low-amplitude Tidally Excited Oscillations (TEOs) across a wide range of stellar masses and evolutionary stages. By mapping these oscillations, \plato\ will allow for a comprehensive mapping of tidal dissipation efficiency, providing critical data to test and refine theoretical models of orbital circularisation and tidal interaction.

A key scientific interest in eccentric binaries is the presence of TEOs, which are triggered when the orbital frequency or its harmonics resonate with the natural oscillation modes of the stars --- see discussion by \citet{2026ARA&A..64..223S}. Observational studies combining RVs and photometry have shown that dynamical tides play a crucial role in the evolution of massive eccentric binaries where tidal interaction is most intense (e.g.\ \citep{ccakirli2023observational}). The high cadence and timing precision of \plato\ will facilitate tests of fundamental physics, including modified gravity theories in the strong-gravity environments of highly eccentric orbits \citep{monreal2024eccentric}.


\section{Semi-detached binary stars}
\label{sec:sdeb}

Semi-detached binary systems are close binaries in which one component fills its Roche lobe while the companion remains within its own Roche surface. When the donor star expands beyond its Roche lobe, usually during post-MS evolution, mass is transferred through the inner Lagrangian point toward the companion via RLOF. This interaction drives significant changes in the masses, angular momenta, and evolutionary pathways of the stars. The transferred material can be directly accreted by the companion (direct-impact accretion) or form an accretion disc, depending on the mass ratio, orbital separation, and stellar properties, producing observable signatures such as photometric variability, emission lines, and enhanced high-energy emission in systems containing compact objects \citep{Paczynski1971, tauris2006formation}.

Semi-detached binaries represent a key evolutionary stage among interacting binary systems and encompass a wide range of astrophysical populations. Classical examples include Algol-type binaries, where the less massive but more evolved donor transfers material to a hotter MS companion, resulting from mass-ratio reversal during binary evolution \citep{Crawford1955, Kippenhahn1967}. Other important classes are discussed in Section~\ref{sec:evolvedbinaries}.

Although the semi-detached phase is generally shorter than the detached phase of binary evolution, it represents a critical evolutionary stage that can determine the future properties of both components. Binary population studies indicate that a significant fraction of close binaries undergo RLOF during their lifetimes, particularly among intermediate- and high-mass stars, where large stellar radii and high binary fractions make interactions common \citep{Sana2012, Moe2017}. Such interactions play a fundamental role in producing stripped-envelope stars, rapidly rotating mass gainers, and compact-object binaries, making semi-detached systems central to our understanding of stellar evolution and the observed diversity of stellar populations in the Galaxy \citep{Langer2012}. Mass transfer in Algol systems changes the chemical composition of the stellar photospheres so can be tracked by spectroscopic abundance analyses \citep[e.g.][]{Kolbas+14mn,Dervisoglu+18mn}.

A particularly important subgroup is formed by oscillating EA (oEA) stars: semi-detached Algols containing a pulsating mass-gaining component \citep{Mkrtichian2004}. Most known oEA systems host $\delta$~Scuti pulsators, although analogous systems are also found among more massive pulsators. Their eclipsing geometry yields precise masses and radii, while stellar pulsations probe the internal structure of the accretor. Therefore, oEA stars provide an unique opportunity to test whether a mass-gaining star can be described as an isolated star with the same present-day global parameters. Statistical studies suggest that the pulsational properties of $\delta$~Scuti stars are most strongly affected in close systems, particularly for orbital periods below approximately 13\,d \citep{ZHANGXB13,LIANIA17}; nevertheless, the individual contributions of mass accretion, rotation, tidal effects, and modified chemical stratification remain uncertain.

The classical Algol paradox, in which the Roche-lobe-filling donor is less massive but more evolved than the MS gainer, provides direct evidence for earlier mass-ratio reversal. In addition to the present masses and radii, surface abundance anomalies, accretion-stream and hot-spot signatures, orbital-period variations, and possible circumbinary outflows can constrain the efficiency of mass transfer and AML. These diagnostics can be ambiguous, however, since magnetic activity of the donor and third-body effects may also affect the orbital period and the observed light curve.

Recent theoretical work has established that mass transfer leaves long-lived asteroseismic signatures in both accretors and donors. Compared with a single star of the same mass and evolutionary state, an accretor may retain a modified hydrogen-abundance profile, a partially rejuvenated convective core, and distinct chemical gradients near the core--envelope boundary \citep{Wagg2024,Miszuda2025,Miszuda2025a,Wu2026}. These structural changes alter the Brunt--V\"ais\"al\"a frequency, density, and sound-speed profiles, thereby affecting gravity-mode period spacings as well as pressure-mode frequency separations. As a result, single-star modelling can yield biased ages and internal parameters for post-interaction stars.
These signatures provide a way to identify post-interaction stars and, potentially, to constrain the amount, timing, and efficiency of mass transfer through asteroseismology \citep{Guo2026}.

The observational picture is consistent with these predictions. In particular, long-term studies of RZ\,Cas show that changes in the pulsation spectrum can accompany episodes of enhanced mass transfer, possibly connected with magnetic activity of the Roche-lobe-filling donor \citep{Mkrtichian2018,Mkrtichian2022}. This illustrates that the interaction may affect pulsations not only through the long-term restructuring of the star, but also through time-dependent changes in the outer envelope, rotation, and accretion rate.

The predicted seismic signatures nevertheless depend on uncertain physical ingredients. The extent of near-core and convective-boundary mixing strongly influences rejuvenation and the post-accretion mean-molecular-weight ($\mu$) gradient. Although the overall seismic imprint of accretion appears robust, its detailed morphology can change substantially with the adopted mixing prescription \citep{Henneco2026}. Studies of merger products further show that commonly used one-dimensional prescriptions do not reproduce the complete internal structure obtained from three-dimensional hydrodynamical calculations, even though they predict readily measurable differences in both $p$- and $g$-mode spectra relative to genuine single stars \citep{Henneco2025}. A major challenge is therefore to disentangle the effects of accretion rate, transferred composition, thermal relaxation, rotation, and internal mixing.

The angular momentum budget of the accretor is another unresolved issue. Disc-fed mass transfer should spin up the gainer to near-critical rotation after the accretion of only a modest amount of mass \citep{Packet1981}, whereas gainers in many classical Algols rotate well below their critical velocities. Direct-impact accretion, in which the mass stream strikes the accretor rather than forming a disc, may reduce the angular momentum delivered to the gainer. Whether this accretion geometry is applicable to the majority of Algol-type binaries, however, remains unclear, as it depends on the mass ratio, orbital separation, and radius of the accretor. Conservative transfer and standard radiative tides also cannot fully explain the observed discrepancy \citep{Dervisoglu2010}; magnetic braking by accretion-generated fields and magnetised winds remains a possible explanation, but it requires strong fields and appreciable mass loss that have not been established as universal in Algols \citep{Dervisoglu2010,deMink2013}. Rotation is also directly relevant for pulsations because centrifugal deformation, rotational mode coupling, and rotationally induced mixing modify mode frequencies and excitation.

Detailed analyses of only a few systems, including KIC\,10661783, AB\,Cas, OO\,Dra, and V1216\,Sco \citep{Miszuda2021,Miszuda2022,Chen2021,Miszuda2025b}, show the observational manifestation of these effects: respectively, helium-enrichment-dependent mode excitation, the impact of mass accretion on radial pulsations, the signature of helium-poor accretion, and the extension of post-mass transfer pulsational diagnostics to the higher masses regime. Together, these systems demonstrate that pulsations retain information about the accretion history that cannot be recovered from present-day orbital parameters alone.


\section{Contact binary stars}
\label{sec:wuma}

\subsection{Astrophysical importance}

Contact binaries occupy a late stage of close-binary evolution, during which the component stars may remain in a long-lived contact configuration or evolve towards stellar coalescence. Here we focus primarily on late-type W~UMa systems; massive overcontact binaries may follow partly different evolutionary pathways. Their variability has been known since W~UMa was identified during the Potsdam Photometric Durchmusterung \citep{Muller1903}. At the time, its very short orbital period made it an unusual and challenging object. In these compact systems, with orbital periods typically shorter than one day, both stellar components lie within a common Roche geometry, where tidal interaction, mass transfer, angular momentum redistribution and magnetic activity continuously affect their structure and evolution. Unlike detached binaries, the two stars can no longer evolve independently, but exchange both matter and energy through a common convective envelope. These late-type interacting systems have traditionally been referred to as W~UMa-type binaries after their prototype, while the more general term \emph{contact binaries}, introduced by \citet{Kuiper1941}, is adopted throughout this review. Owing to their shared-envelope configuration, contact binaries provide unique laboratories for investigating the physics of interacting low-mass stars \citep{Lucy1968,Lucy1976,YakutEggleton2005}.

The astrophysical importance of contact binaries extends well beyond the study of EBs. They provide direct observational constraints on several fundamental processes that remain poorly understood despite decades of theoretical and observational work, including energy transport through a common envelope, AML by magnetised stellar winds, non-conservative mass transfer, tidal synchronisation and the mechanisms leading to binary coalescence \citep{Mochnacki1981,Stepien2006,GazeasStepien2008,Gazeas2021}. These processes influence not only the evolution of close binaries themselves, but also the production of stellar merger remnants, rapidly rotating single stars, blue stragglers and luminous red novae \citep{Stepien2006,GazeasStepien2008}. Consequently, understanding contact binaries is essential for developing a comprehensive picture of close binary evolution.

Contact binary systems also occupy a key position in the evolutionary sequence linking detached, near-contact and interacting binaries. Comparative studies indicate that these classes are not isolated populations but are connected through evolutionary pathways governed by AML, RLOF and long-term mass exchange \citep{YakutEggleton2005}. The observed distributions of orbital period, mass ratio, luminosity and angular momentum suggest that contact binaries are produced through multiple evolutionary channels rather than following a single universal sequence. In this picture, the onset and subsequent evolution of contact depend on the combined effects of AML, mass transfer and the internal evolution of the two components. Determining the relative importance of these processes remains a challenge.

An additional strength of contact binaries is their abundance. Thousands of systems have now been identified across the Galaxy, providing statistically meaningful samples that span a wide range of masses, orbital periods, metallicities and Galactic environments. This abundance allows evolutionary models to be tested not only against individual benchmark systems but also through population studies that explore how binary evolution depends on stellar age, chemical composition and Galactic environment. Contact binaries in open clusters are especially valuable in this context because the age and composition of the host population can be constrained independently; AH~Cnc in M67 provides a well-studied example \citep{Yakut2009}.

\subsection{Current understanding}

Our present understanding of contact-binary evolution has emerged from more than five decades of theoretical developments and increasingly sophisticated observations. The common-envelope model proposed by \citet{Lucy1968} successfully explained one of the defining observational characteristics of contact binary systems, namely the nearly equal surface temperatures of two stars with often substantially different masses. Although this concept has become the cornerstone of contact-binary theory, the physical mechanism responsible for transporting energy through the common envelope remains incompletely understood.

An important empirical distinction was introduced by \citet{Binnendijk1970}, who separated contact binaries into A-type systems, in which the more massive component is hotter, and W-type systems, in which the less massive component is hotter. These groups also differ in typical spectral type, mass and orbital period, suggesting they are evolutionarily different. Whether A-type systems are generally more evolved than W-type systems remains debated \citep{Hilditch1988,Gazeas2006}.

Subsequent theoretical studies demonstrated that thermal equilibrium cannot generally be maintained in contact systems, leading to the development of thermal relaxation oscillation (TRO) models, in which binaries alternate between contact and semi-detached configurations while seeking thermal equilibrium \citep{Lucy1976,Flannery1976,RobertsonEggleton1977,YakutEggleton2005}. Although these models successfully reproduce several observed properties of contact binary systems, they do not explain the full diversity of the observed population.

Over the last two decades, evolutionary models have increasingly recognised that contact binaries cannot be understood by considering thermal processes alone. Magnetic braking, systemic mass loss, non-conservative mass transfer, and AML have emerged as fundamental ingredients governing both the formation of contact systems and their subsequent evolution \citep{Stepien1995, Stepien2006, YakutEggleton2005, GazeasStepien2008}. In particular, the study by \citet{YakutEggleton2005}, based on detached, near-contact and contact binaries with accurately determined physical parameters, demonstrated that these systems are naturally linked through multiple evolutionary pathways rather than a single universal sequence. Depending on the initial masses, orbital separation, and efficiency of AML, binaries may evolve into stable contact configurations, experience prolonged near-contact phases, or proceed towards dynamically unstable mass transfer and eventual merger.

Observational surveys have shown that contact binaries constitute a surprisingly heterogeneous population. Their mass ratios span more than an order of magnitude. Their orbital periods range from approximately 1\,d to the from the well-established short-period cut-off near 0.22\,d \citep{Rucinski2007}. This cut-off is not absolute \citep{2021ApJS..256...11B}: CRTS J163819.6+034852 (0.2053\,d) is a totally-eclipsing system with a mass ratio of 0.16 \citep{2023ApJ...952..141P}. Likewise, fill-out factors, magnetic activity levels, spot coverage, and orbital-period behaviour vary considerably. These differences strongly suggest that contact binaries should not be regarded as a single evolutionary class but instead as systems occupying different evolutionary stages and following different formation channels. This observational diversity provides an important opportunity to test evolutionary models, but at the same time complicates the interpretation of individual systems, particularly when only limited photometric or spectroscopic information is available.

Recent long-term investigations combining space-based photometry with extensive ground-based observations have further demonstrated that many contact binaries exhibit complex orbital-period behaviour driven by multiple physical mechanisms acting simultaneously. Long-term ETV studies have revealed evidence for secular mass transfer, cyclic period variations attributed to magnetic activity or tertiary companions, and, in some systems, indications of additional low-mass components in hierarchical configurations \citep{Qian2003,Kalomeni2007,Tran2013,Rappaport2013,Gazeas2021,Loukaidou2022}. TZ Boo is a characteristic case: 75\,yr of ETVs require two eccentric stellar companions, a 24-yr magnetic cycle, and conservative mass transfer acting at the same time \citep{2024ApJ...961...97Z}. These studies illustrate that interpreting orbital evolution often requires combining photometric, spectroscopic and timing observations spanning several decades, rather than considering a single physical mechanism in isolation.

One of the most significant developments in recent years has been the growing recognition of the importance of multiplicity in the formation and evolution of contact binaries. Numerous observational studies indicate that tertiary companions are common among contact binary systems and may play a decisive role during both their formation and subsequent evolution \citep{PribullaRucinski2006,Rappaport2013}. In FI\,Boo, for example, the tertiary may have caused the initial orbital shrinkage through Kozai cycles, before magnetic braking brought the inner pair into contact \citep{2013AJ....146..157C}. Dynamical interactions within hierarchical multiple systems can cause AML from the inner binary, promote orbital shrinkage, and trigger RLOF through ZLK cycles followed by tidal dissipation. At the same time, long-term ETV studies have demonstrated that orbital-period variations often result from the combined effects of tertiary companions, magnetic activity, and stellar surface phenomena, making the interpretation of contact-binary evolution considerably more complex than previously assumed \citep{Tran2013}. Consequently, contact binaries should increasingly be investigated within the broader framework of hierarchical multiple stellar systems, where dynamical evolution, magnetic activity, and binary interactions operate simultaneously.

Classical benchmark systems illustrate this diversity particularly well. AW~UMa remains a key case, since high-resolution spectroscopy gives a mass ratio larger than that usually inferred from Lucy-type photometric light-curve solutions and also reveals complex line-profile perturbations associated with the secondary component \citep{Rucinski2025}. It therefore provides an important test of how far the standard common-equipotential description can be applied to contact binaries. XY~Leo offers a different example: the system contains a contact binary and a detached binary, and its long-term ETVs may point either to an additional body or to magnetic-activity-related changes \citep{Kocak2026}. Another relevant case is 1SWASP J093010.78+533859.5, which also contains both a contact and a detached EB, with spectroscopic evidence for an additional component \citep{Lohr2013,Koen2014,Koo2014,Lohr2015,Zasche2019,Gazeas2021}. Such systems show that contact binaries are often part of more complex stellar architectures than is apparent from the light curve alone.

These examples show that contact binaries cannot be understood from single-band light curves alone; spectroscopy, eclipse timing, multi-colour photometry and long-baseline space observations are all needed. Long-duration, uninterrupted \plato\ photometry will therefore provide an ideal complement to high-resolution spectroscopy and ground-based ETV analyses of benchmark systems such as AW~UMa, XY~Leo and 1SWASP J093010.78+533859.5. Because \plato\ will provide high-precision broad-band photometry rather than simultaneous multi-colour light curves, complementary ground-based multi-band photometry will remain essential for constraining temperature differences, spot properties and third-light contamination in selected systems.

Despite this substantial progress, a coherent evolutionary picture has yet to emerge. Existing models reproduce many individual characteristics of contact binaries but frequently fail to explain the observed population as a whole. In particular, the relative importance of TROs, magnetic braking, AML, tertiary companions, and non-conservative mass transfer remains uncertain. Resolving these issues requires observational constraints that extend well beyond the analysis of individual binaries and instead characterise large, homogeneous samples observed with sufficient precision and temporal coverage to follow their long-term evolution.

\subsection{Contributions from \kepler, \tess\ and \gaia}

The last decade has witnessed a fundamental transformation in contact-binary research through the advent of space-based photometric surveys and high-precision astrometry. Together, the \kepler, \tess\ and \gaia\ missions have moved the field from the detailed investigation of individual systems towards the study of statistically significant binary populations. Their complementary observational capabilities have provided unprecedented insight into the photometric behaviour, physical properties and Galactic distribution of contact binaries, while simultaneously exposing the limitations of current evolutionary models.

The \kepler\ mission demonstrated the scientific value of uninterrupted, high-precision time-series photometry for interacting binary stars. Continuous observations spanning almost four years enabled eclipse timings to be measured with high precision and revealed subtle orbital-period variations, complex spot evolution, flare activity and long-term changes in light-curve morphology that had remained largely inaccessible from ground-based observations \citep{Prsa2011,Slawson2011,Conroy2014,Lurie_et_al_17}. These observations also revealed that ETVs are common among short-period binaries, providing strong evidence that a significant fraction of contact systems reside in hierarchical multiple systems \citep{Conroy2014}. Furthermore, the long temporal baseline allowed differential rotation, starspot migration and magnetic activity cycles to be investigated directly, illustrating the intimate connection between magnetic activity and binary evolution \citep{Balaji2015,Lurie_et_al_17}.

While \kepler\ revolutionised the detailed study of selected systems, \tess\ extended these investigations to a Galactic scale. Its nearly all-sky survey has identified thousands of new eclipsing and contact-binary candidates covering a broad range of stellar masses, orbital periods and Galactic environments \citep{Ricker2015,Fetherolf2023,Ding2024}. These observations have substantially improved population statistics, facilitated the identification of rare systems such as extreme mass-ratio binaries and potential merger candidates, and enabled homogeneous analyses based on large observational samples \citep{Green2023,Ding2024}. However, the observational strategy of \tess, with individual sectors typically spanning only 27\,d, limits its ability to investigate secular orbital evolution, long-term magnetic cycles and slow ETVs for the majority of contact binaries. Consequently, many evolutionary processes remain only partially constrained despite the remarkable increase in sample size.

\gaia\ has provided an equally important, but fundamentally different, contribution. Accurate parallaxes and homogeneous broad-band photometry have transformed the determination of absolute stellar parameters, allowing contact binaries to be placed within a well-defined Galactic framework. Combined with light-curve modelling, \gaia\ distances have significantly improved the determination of luminosities, radii and empirical period--luminosity and period--luminosity--colour relations for contact binary systems \citep{Li2021,Pesta2023,Poro2024}. Moreover, \gaia\ astrometry has become a powerful tool for identifying wide tertiary companions through astrometric excess noise and related quality indicators, providing an independent observational probe of multiplicity in close binaries. Nevertheless, \gaia\ is not designed to provide continuous high-cadence photometry and therefore cannot directly constrain the temporal evolution of interacting systems.

Taken together, these three missions have fundamentally reshaped the observational foundations of contact-binary research. \kepler\ established the importance of uninterrupted high-precision photometry, \tess\ transformed the field into a population-based discipline, and \gaia\ placed these systems on a reliable physical and Galactic scale. At the same time, they collectively highlighted the principal limitations that continue to restrict progress. The physical origin of long-term orbital-period evolution, the role of tertiary companions, the evolution of magnetic activity, the approach to stellar merger and the relative importance of different evolutionary pathways all require observations that combine high photometric precision, long temporal coverage and statistically meaningful sample sizes. These observational requirements naturally define the scientific parameter space in which \plato\ is expected to make its most significant contribution.

\subsection{Outstanding scientific questions}

Despite the remarkable progress achieved over the past decades, several fundamental aspects of contact-binary evolution remain poorly understood. Perhaps the most persistent problem concerns the physical mechanism responsible for energy transport through the common envelope. Although efficient redistribution of energy is required to explain the nearly equal surface temperatures observed in systems whose components often differ substantially in mass, the physical nature of this process remains uncertain. Existing theoretical models successfully reproduce some observational properties, yet no consensus has emerged regarding the dominant transport mechanism or its dependence on stellar structure, mass ratio and evolutionary state \citep{Lucy1968,Lucy1976,Kahler2004,YakutEggleton2005}. Resolving this problem is central to understanding both the structure and long-term evolution of contact binaries.

The evolutionary pathways leading to, and following, the contact phase are equally uncertain. While detached binaries are generally accepted as the progenitors of contact binary systems, the relative importance of magnetic braking, AML, nuclear evolution and non-conservative mass transfer in driving binaries towards contact remains actively debated. Similarly, the subsequent evolution of contact systems is far from settled. Some binaries may experience long-lived stable contact configurations, whereas others may evolve towards extreme mass ratios, unstable mass transfer and eventual coalescence. The relative importance of these channels, together with the timescales associated with each evolutionary phase, remains poorly constrained by current observations \citep{Stepien1995,Stepien2006,YakutEggleton2005,GazeasStepien2008,StepienGazeas2012}. 

Multiplicity introduces an additional level of complexity. An increasing number of contact binaries are now known to belong to hierarchical multiple systems, suggesting that tertiary companions may play a fundamental role throughout binary evolution. Dynamical interactions associated with third bodies may contribute to orbital shrinkage before contact is established and continue to influence the orbital evolution of the inner binary after contact has formed. However, ETVs produced by tertiary companions are often difficult to distinguish from those arising through magnetic activity cycles, starspot migration or secular period evolution. Reliable identification of these mechanisms requires observations extending over many years 
\citep{PribullaRucinski2006,Conroy2014,Loukaidou2022}.

Magnetic activity remains another major source of uncertainty. Starspots, flares, differential rotation and magnetic cycles influence both the observed morphology of light curves and the determination of fundamental stellar parameters. In many systems, starspot configurations evolve continuously over timescales ranging from weeks to years, introducing systematic uncertainties into light-curve modelling and ETV analyses. The connection between magnetic activity, AML and orbital evolution is still poorly quantified, despite its importance for the secular evolution of late-type contact binaries. 
The O'Connell effect is the clearest photometric signature of this problem. In the largest sample assembled to date, 797 EW systems from ground-based surveys show a significant O'Connell effect, with maxima differing by up to 0.13\,mag \citep{2025ApJS..276...25K}. Notably, 161 of them lie above the Kraft break, where spots generated in convective envelopes are not expected, suggesting that another mechanism must operate.

The processes leading to stellar merger are also only partly understood. The contact-binary progenitor of the luminous red nova V1309~Sco provided the first direct observational evidence that at least some contact systems end in coalescence \citep{Tylenda2011}. However, it is still unclear which observational signatures distinguish binaries approaching merger from systems undergoing stable long-term contact evolution. Long-term monitoring programmes, including the \emph{Contact Binaries Towards Merging} (CoBiToM) project \citep{Gazeas2021,Loukaidou2022}, are aimed at identifying candidate pre-merger systems and constraining the observable behaviour that precedes coalescence. Defining such diagnostics, and estimating merger rates across the Galactic contact-binary population, remains one of the key observational goals for future surveys. Statistical studies show that low-mass-ratio systems tend to have hotter, more massive primaries and descend from more massive progenitors \citep{2025CoSka..55c.478L}. Stability criteria have already been used to identify merger candidates such as CSS J075848.2+125656 and CSS J093010.1-021624 \citep{2022MNRAS.512.1244C}.

\subsection{Scientific opportunities with \plato}

The outstanding questions outlined above share a common observational requirement: long-term, homogeneous, high-precision time-series photometry obtained for statistically significant samples of contact binaries. Although the combined contributions of \kepler, \tess\ and \gaia\ have transformed the observational foundations of close-binary research, none of these missions simultaneously provides the temporal baseline, photometric precision and sample size required to investigate the long-term evolution of contact binary systems in a comprehensive and self-consistent manner. This observational gap defines one of the principal scientific opportunities for \plato.

The observing strategy of \plato\ is particularly well suited to the investigation of interacting binaries. Continuous monitoring extending over at least two years will permit ETVs to be measured over thousands of consecutive orbital cycles, considerably improving sensitivity to slow secular period evolution and low-amplitude ETVs. Such measurements will allow orbital evolution driven by mass transfer and AML to be distinguished more reliably from cyclic variations associated with tertiary companions or magnetic activity. In turn, this will provide substantially stronger observational constraints on the physical mechanisms responsible for the long-term evolution of contact binaries \citep{2021MNRAS.503.2979P,2024ApJ...961...97Z}.

\begin{figure}
\centering
\includegraphics[width=\textwidth]{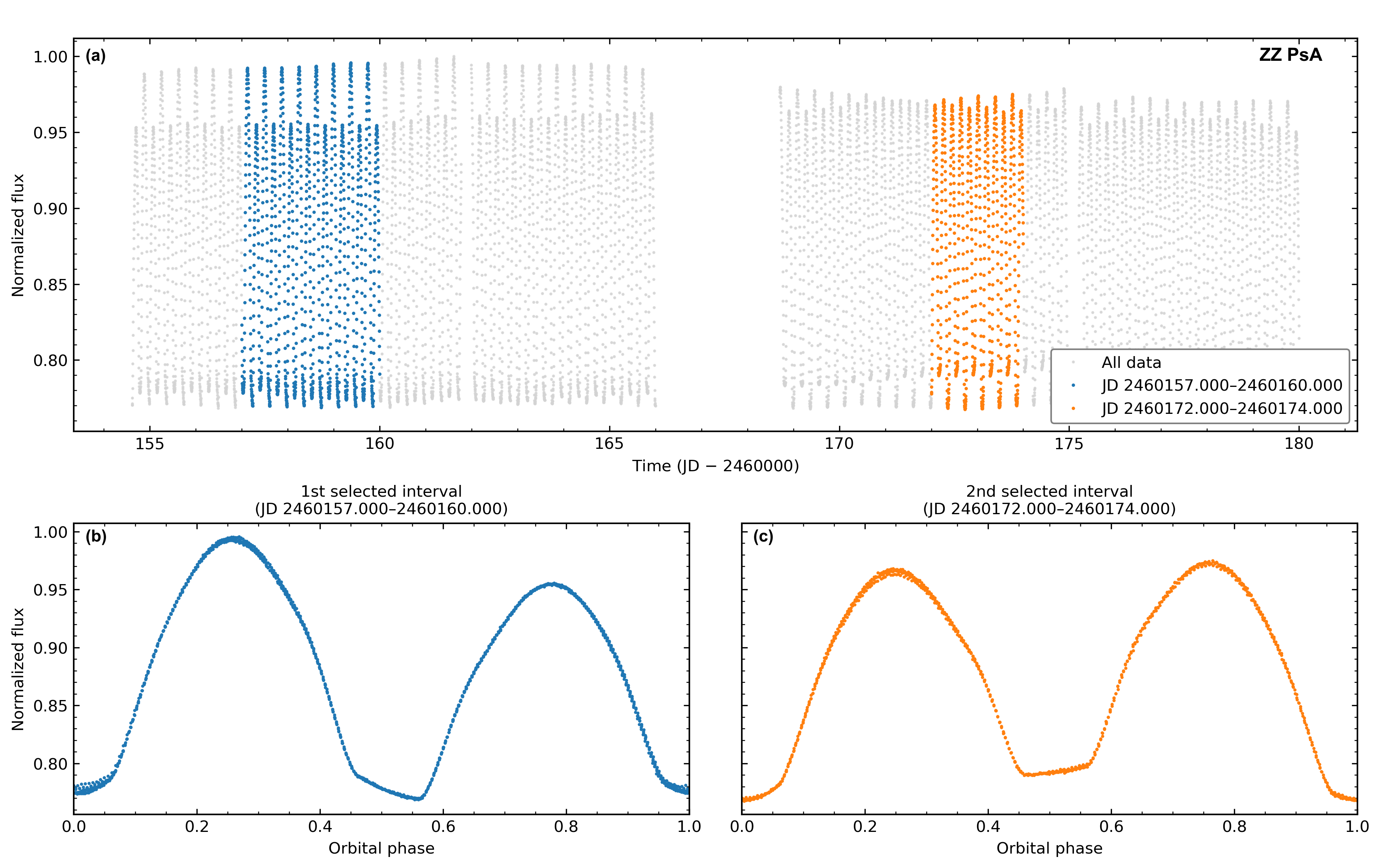}
\caption{\tess\ observations of the contact binary ZZ~PsA illustrating the evolution of the O'Connell effect. Panel (a) shows the normalised 2023 light curve, with the blue and orange points marking the intervals selected for phase folding. Panels (b) and (c) show the corresponding light curves, folded with $P=0.373851$~d, for JD~2460157--2460160 and JD~2460172--2460174, respectively. The change in the relative heights of the two maxima is consistent with evolving magnetic surface activity.}
\label{fig:zzpsa_oconnell}
\end{figure}

Equally important is the opportunity to investigate magnetic activity over timescales that have remained largely inaccessible to previous space missions. Persistent starspot groups, differential rotation, magnetic cycles and flare activity all evolve on timescales extending well beyond the duration of a typical \tess\ sector, while the limited field of \kepler\ restricted such studies to a comparatively small stellar sample. The long-duration observations planned for \plato\ will allow the evolution of surface activity to be followed continuously over at least two years, enabling magnetic variability to be investigated together with orbital evolution within the same observational framework. Such observations are expected to provide important constraints on the relationship between magnetic activity, AML and binary evolution. The evolving O'Connell asymmetry seen in the \tess\ light curve of ZZ~PsA provides an illustrative example of the light-curve morphology changes associated with evolving surface activity that \plato\ will be able to follow over a much longer baseline (Fig.~\ref{fig:zzpsa_oconnell}). Continuous coverage over 2\,yr will also test whether the O'Connell asymmetries of systems above the Kraft break \citep{2025ApJS..276...25K} evolve on the same timescales as spot-driven asymmetries in late-type systems.

\plato\ also offers an important opportunity to investigate contact binaries from a population perspective. Rather than concentrating on a limited number of well-observed benchmark systems, the mission will provide homogeneous observations of large samples analysed with identical instrumental characteristics and reduction procedures. This uniformity is particularly important because current catalogues combine observations obtained with different photometric passbands, cadences, temporal baselines and analysis techniques, making direct comparisons between published samples difficult. A homogeneous \plato\ database will therefore enable statistically robust investigations of orbital-period distributions, mass-ratio evolution, fill-out factors, magnetic activity, multiplicity and the incidence of merger candidates across different stellar populations. Machine-learning classifiers trained on space photometry offer a ready path to the automated identification of contact binaries in the PLATO data stream \citep{2025A&A...703A..32F}.

The scientific return of \plato\ will be strengthened by complementary observations. \gaia\ astrometry will provide distances, luminosities and Galactic kinematics, while ground-based spectroscopy will remain necessary for RVs, chemical abundances and accurate stellar masses. Since \plato\ photometry is broad-band, ground-based multi-colour light curves will also be needed to constrain temperature differences, spot-related variability and possible third-light contamination. Combining these data will lead to more reliable absolute parameters and will allow evolutionary models to be tested against a self-consistent set of observational constraints. This combined approach is essential for separating the effects of stellar structure, orbital evolution and magnetic activity in contact binaries.

Finally, \plato\ will make it possible to address several long-standing questions in contact-binary evolution within the same homogeneous data set. Orbital evolution, magnetic activity, tertiary companions and stellar mergers can then be studied together, rather than as separate and often disconnected problems. This will be a significant step beyond previous studies and will make \plato\ one of the key data sets for understanding the formation, evolution and final fate of contact binaries.

\subsection{Expected scientific legacy}

The scientific legacy of \plato\ will extend far beyond the discovery and characterisation of individual contact binaries. Its greatest contribution will be a homogeneous, long-baseline, high-precision photometric data set suited to investigating the long-term evolution of interacting low-mass binaries on a population scale. Rather than relying on heterogeneous observations obtained with different instruments, cadences and reduction procedures, future studies will be able to analyse statistically significant samples within a single, internally consistent observational framework. This represents a fundamental step towards transforming contact-binary research from the detailed investigation of individual systems into a quantitative population science.

The availability of homogeneous \plato\ observations, combined with \gaia\ astrometry and complementary ground-based spectroscopy, will provide a unique opportunity to establish reliable distributions of orbital periods, mass ratios, fill-out factors, magnetic activity indicators and multiplicity fractions across a broad range of stellar populations. Such data will allow theoretical predictions concerning AML, magnetic braking, thermal evolution and mass transfer to be tested against statistically meaningful observational samples rather than a limited number of benchmark systems. Equally importantly, the identification of binaries approaching dynamical instability or stellar merger will become possible within a much larger evolutionary context, providing the first opportunity to investigate merger progenitors as members of an evolving binary population rather than as isolated objects.

The impact of \plato\ will also extend beyond the study of contact binaries themselves. Since contact binary systems occupy a critical evolutionary stage linking detached binaries, near-contact binaries and stellar mergers, improved observational constraints on their evolution will directly influence our understanding of binary-star evolution as a whole. These observations will contribute to models describing the formation of rapidly rotating stars, merger remnants, luminous red novae and, potentially, some classes of blue stragglers. Consequently, the scientific return from \plato\ will not be restricted to one specific class of interacting binaries but will provide important constraints on several fundamental problems in stellar astrophysics.

Ultimately, the success of \plato\ will not simply be measured by the number of newly discovered contact binaries, but by the quality of the physical constraints that these observations place on binary evolution. By combining continuous high-precision photometry with accurate astrometry and complementary spectroscopy, \plato\ is expected to establish one of the most homogeneous long-baseline photometric samples of contact binaries assembled to date. This sample will serve as a benchmark for future models of contact-binary evolution and will remain valuable long after the completion of \plato's nominal observing programme.

\subsection{Blue and yellow straggler stars}

One of the observable manifestations of the presence of mass transfer in binary systems is the existence of blue straggler stars (BSSs) in open clusters, with locations on the colour-magnitude diagram (CMD) beyond the turn-off point  \citep[e.g.][]{2021A&A...650A..67R}. All existing theories indicate that the origin of the BSSs should be related to mass transfer to an MS star. The mass transfer could be from an evolving primary star caused by RLOF or by collisions between single stars, binary, or triple stellar systems. Because BSSs are often associated with stellar mergers, \citet{2019Natur.574..211S} suggested that the incidence of magnetism in these objects may also be higher, due to the induced differential rotation. The recent results of the incidence of magnetism in a small sample of BSS and YSS (yellow stragglers believed to be in a more advanced evolutionary stage) by \citet{2025A&A...701A..255H} seem to support theoretical considerations. Several rather bright BSSs and YSSs with $V > 11$  belonging to the open clusters at the age of up to 3\,Gyr are located in the LOPS2 field.

\subsection{Massive contact binaries}

As systems in the contact phase directly precede a merger event, \citet{Henneco2024a} investigated which initial binary-star configurations lead to contact and classical common-envelope phases and assessed the likelihood of a subsequent merger. The authors identified five mechanisms that lead to contacts and mergers: runaway mass transfer, mass loss through the outer Lagrange point L2, expansion of the accretor, orbital decay because of tides, and non-conservative mass transfer. They concluded that at least 40\% of mass-transferring binaries with initial primary-star masses of 5-20\Msun\ evolve into a contact phase: $>$12\% likely merge and $>$19\% evolve into a common-envelope phase. According to \citet{2025CoSka..55c.390A}, studies of contact systems are severely hampered by their frequent occurrence in higher order multiple systems. Of the confirmed contact systems, almost 70\% have at least one confirmed companion and about 25\% have more than one additional companion. The majority of these detections come through ETVs due to the light travel time effect, spectroscopic studies, and interferometry. \citet{2025CoSka..55c.390A} suggested that due to the compactness of the inner orbits in such systems, their multiplicity properties may be fundamentally different from those of other O-type systems. \citet{2018pas8.conf..101P} mentioned several other obstacles in studies of contact systems. Spectral lines of the components usually have significant overlap at most binary phases, preventing accurate radial velocity measurements. Further, in such systems surfaces are illuminated by two separate energy sources, making the determination of the temperature distribution difficult.

To test the importance of interaction processes for the generation of magnetic fields in massive stars, \citet{2026A&A...707A...3H} recently studied a sample of contact systems using spectropolarimetric observations. All systems studied show the presence of magnetic fields, with the strongest magnetic fields, of order of a kiloGauss, detected in two contact systems. Interestingly, the authors reported that there is a possible implication of some system characteristics, such as multiplicity, the mass ratio between the components, and a large fillout factor, on the measured magnetic field strength.


\section{Pulsations in binary stars}
\label{sec:puls}

Stars are not static. Over the past century of ground-based observations, and particularly during the last two decades of space-based photometric missions, it has become clear that many stars exhibit intrinsic oscillations \citep{AERTS10, 2021RvMP...93a5001A}. These oscillations are three-dimensional standing waves that propagate throughout the stellar interior, reflect at internal boundaries, and establish characteristic pulsation modes. As they travel through the star, they periodically compress and expand stellar material, producing subtle variations in the stellar brightness and surface velocity that can be detected with high-precision photometric and spectroscopic observations \citep[e.g.][]{Grundahl_2008_SONG, Borucki_2010_Kepler}. By analysing these oscillation modes, asteroseismology enables efficient constraints on stellar global parameters (mass, radius, ages, etc.), and provides direct probing of stellar interiors \citep{2021RvMP...93a5001A}, similar to how seismology reveals the internal structure of the Earth.

Stellar oscillations can be broadly classified according to their dominant restoring forces \citep{AERTS10}. Pressure (p) modes are restored primarily by pressure gradients and predominantly probe the outer layers of stars. Their oscillation frequencies are typically determined by the sound speed, making them sensitive to the stellar envelope and global properties such as mass and radius. In contrast, gravity (g) modes are restored by buoyancy and propagate mainly in the radiative interiors of stars, providing unique diagnostics of deep stellar regions, including convective core properties, internal chemical gradients, and near-core rotation. In evolved stars, mixed modes, which behave as g-modes in the core and p-modes in the envelope, couple the two propagation cavities and enable simultaneous probing of both the deep interior and the outer layers. Together, these different classes of oscillation modes provide complementary constraints on stellar structure and evolution.

The launch of \kepler\ marked the beginning of a new era for asteroseismology, triggering an unprecedented expansion of the field. Continuous, high-precision photometric observations enabled the detection and characterisation of oscillations in hundreds of thousands of stars across the HR~diagram \citep{Kurtz2022}. One of the most transformative achievements has been the measurement of stellar internal rotation throughout nearly the entire course of stellar evolution -- from MS stars \citep{2016A&A...593A.120V,Li_2020_gdor_large_sample, Saio_2021}, through subgiants \citep{Deheuvels_2020, Deheuvels2014} and red giants \citep{2012Natur.481...55B,Gehan2018, Li_Gang_2024_RGB}, to WDs \citep{Corsico2019} -- and across different layers of stellar interiors, from the core to the envelope. These measurements have fundamentally reshaped our understanding of angular momentum transport in stars and have posed major challenges to standard stellar evolution theory \citep{Aerts2019}.

\subsection{Pulsations in massive stars}
\label{sec:massive_pulsators}

The multi-periodic p- and g-mode pulsations in massive stars allow asteroseismology to provide ultra-precise constraints on parameters such as mass and age, but also interior physical processes including the rotation and chemical mixing profiles \citep{Aerts2003, Dupret2004, Burssens2023, Vanlaer2025}. In recent years, larger ensembles of pulsating massive stars have been investigated
\citep{Burssens2020, Fritzewski2025, Thomson-Paressant2026}, but the impact of binarity has yet to be fully explored. Although perhaps not as developed as single-star asteroseismology, binary asteroseismology has great promise (see review by \citealt{2026ARA&A..64..223S}), with \tess\ providing many excellent examples of pulsating massive EBs \citep{SouthworthBowman2022, Eze2024}. The advantage of pulsating EBs is that the model-independent masses and radii from binary modelling are valuable constraints in subsequent forward asteroseismic modelling (see e.g.\ \citealt{Johnston2019, Miszuda2025b}). Moreover, pulsation timing (see section \ref{sec:pulsation-timing}) of $\beta$~Cep stars in EBs has the potential to detect compact objects or higher-order multiples \citep{Moharana_2026}.

Since most massive stars are in multiple systems, the impact of a companion cannot be ignored when studying them. This impact may be in the form of tides, mass transfer, or even a stellar merger \citep{MarchantBodensteiner2024, schneider2025theory}, which mean that single-star evolution is no longer valid. For example, tides can perturb pulsation modes (see Section~\ref{sucsec:tidal_effects_by_pulsation}) but also dynamically change the orbit of a pulsating massive star in a multiple system \citep{2026ARA&A..64..223S}. Therefore, long duration, high-precision photometric time series from \plato\ will help disentangle orbital variability, rotational modulation, and tidally perturbed pulsations, and quantify the impact of tides for a large number of pulsating massive stars.

For interacting massive-star multiple systems, it has been shown theoretically how pulsations constrain the efficiency of mass transfer and the subsequent mixing processes \citep{Wagg2024, Miszuda2025, Henneco2026}. However, a large sample of stars with sufficient data quality are not yet available to test models, which \plato\ will remedy. In some cases, some massive stars can merge (see \citealt{Henneco2024a}), with pulsations being effective at distinguishing genuine single stars from merger products \citep{Henneco2024b, Henneco2025}. For example, binarity, as well as the subsequent unconstrained mixing processes that arise, has been suggested to be an explanation for the unsolved blue loop problem of blue supergiants in the HR~diagram, which pulsations in \plato\ light curves will further elucidate \citep{Bowman2019natast, Georgy2021, Bellinger2024}.

Therefore, complementing \plato\ light curves with ground-based spectroscopy, which allows spectral line-profile variability, projected rotational velocities, and fundamental parameters to places stars in the HR~diagram, will be valuable for distinguishing intrinsic pulsational variability from variability driven by binarity or circumstellar material for pulsating massive stars in multiple systems.

\subsection{Delta Scuti pulsations}

The $\delta$~Scuti stars are fast and multi-periodic pulsators oscillating in the frequency range 4-80~d$^{-1}$. They mostly pulsate in radial and low-order non-radial $p$-modes due to the $\kappa$-mechanism (He\,II partial ionisation zones in the convective zone play the role of a `valve'; \citep{AERTS10, BALONA15}). Recently, it was discovered that they may also pulsate in high-order non-radial modes due to the turbulent pressure in the hydrogen convective zone \citep{2014ApJ...796..118A,GRASS15}. They have masses between 1.5 and 2.3\Msun\ (95\% range, \citep{2026arXiv260722060M}), their spectral classes range between A and F, and they extend from the MS dwarfs up to giants lying mostly inside the classical instability strip \citep{AERTS10}. \citet{MURPHYS19}, using data from \gaia\ and \kepler, derived a sample of 2000 genuine $\delta$~Scuti stars, based on which the boundaries of the classical instability strip on the HR diagram were recalculated.

When $\delta$~Scuti stars are found in binary systems, especially EBs, their pulsation properties offer powerful constraints for asteroseismic modelling, since the binary configuration allows precise determination of stellar parameters such as mass and radius. A relation between the separations in frequency between p-modes and the stellar mean density, analogous to the asymptotic relation for solar-like pulsators, was also predicted for $\delta$~Scuti stars \citep{Reese2008,Suarez2014, Mirouh19}. Thanks to the precise radii and masses derived from binary systems, this relation was confirmed observationally \citep{GH2015,GH2017}.

$\delta$~Scuti pulsation frequencies and amplitudes are not well understood, but young $\delta$~Scuti stars can show regular sequences of frequencies which permit mode identification \citep{Bedding+20nat}. As an example, the EB HD 23642 (V1229 Tau) is a member of the Pleiades open cluster. Its secondary star shows a set of $\delta$~Scuti modes from which its rotation period could be determined \citep{Me++23mn}.

Furthermore, EBs offer a powerful means of identifying the pulsating component because the eclipses act as spatial filters. As one star is progressively obscured by its companion, its contribution to the total observed flux decreases, leading to measurable changes in the amplitudes and phases of pulsation modes. By analysing the pulsation behaviour throughout the eclipse phases, particularly during ingress, totality, and egress, it is possible to determine which component is responsible for the observed oscillations (Fig.~\ref{fig:dsecl}) and, in favourable cases, to constrain the spatial geometry of the pulsation modes through eclipse mapping. This capability is particularly valuable in systems containing $\delta$~Scuti pulsators, where both stars may contribute significantly to the integrated light, making the eclipses an effective diagnostic for disentangling the origin of the variability \citep[e.g.][]{Reed_2005,Johnston+23aa}.

In close binary systems, tidal interactions can influence the internal structure and may excite or suppress specific pulsation modes, modifying the oscillation spectrum. Additionally, rotation plays a significant role in these stars, as they lie just above the Kraft break and exhibit rotational velocities of $v\sin i\sim150$~km~s$^{-1}$ \citep{royer09}. Binarity can thus provide a rich laboratory to study this rotation and its evolution, especially when rotational and orbital axes are aligned. \plato, with its expected frequency resolution and Nyquist frequency, will permit the determination of rotational effects throughout the oscillation spectra, to map the angular momentum evolution of those stars. This will offer strong constraints on models, to quantify how the angular momentum concentration from the formation collapse or angular momentum transfer from binary interactions contribute to the establishment of their rapid rotation \citep[e.g.][]{mirouh22}.

\subsection{Oscillating Algol systems}

\begin{figure}
    \centering
    \includegraphics[width=\columnwidth]{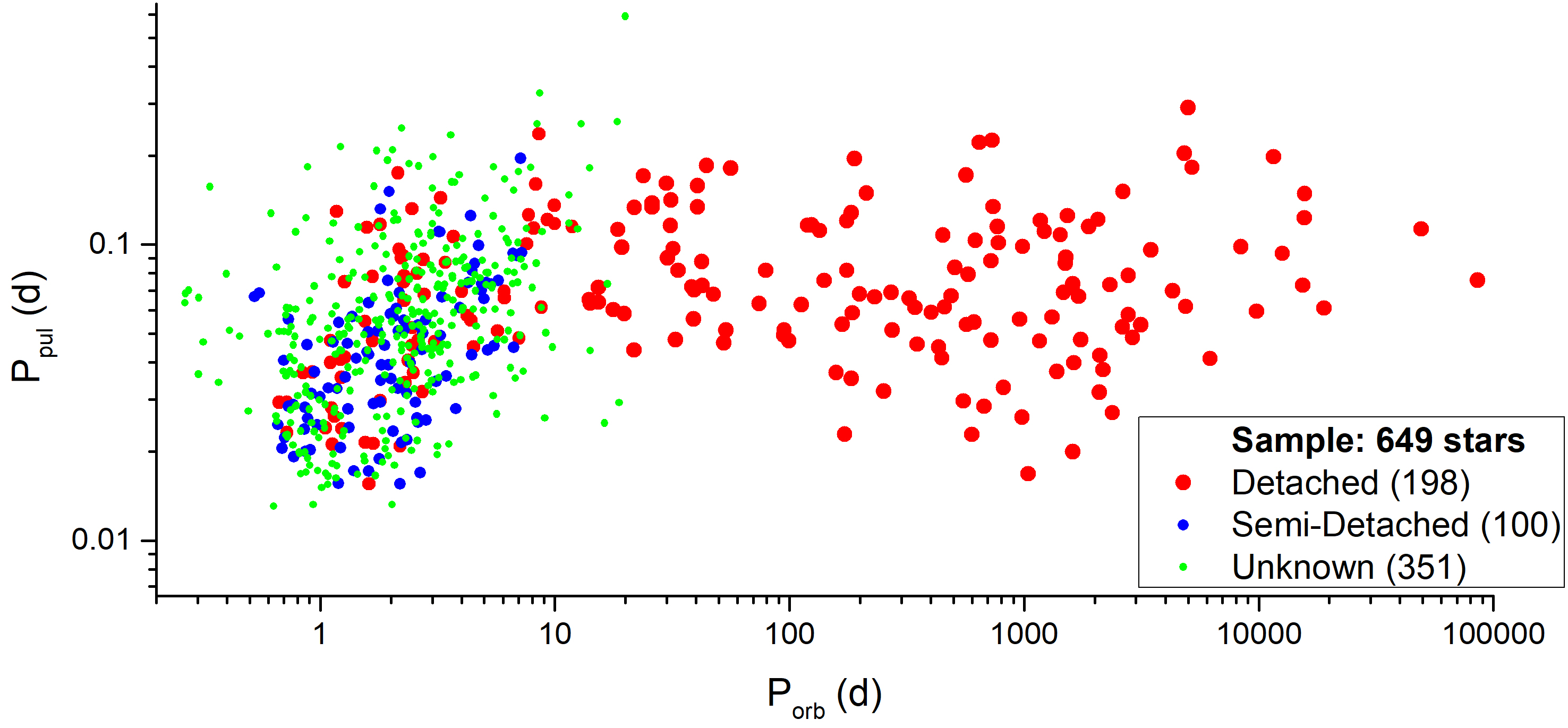}\\
    \includegraphics[width=\columnwidth]{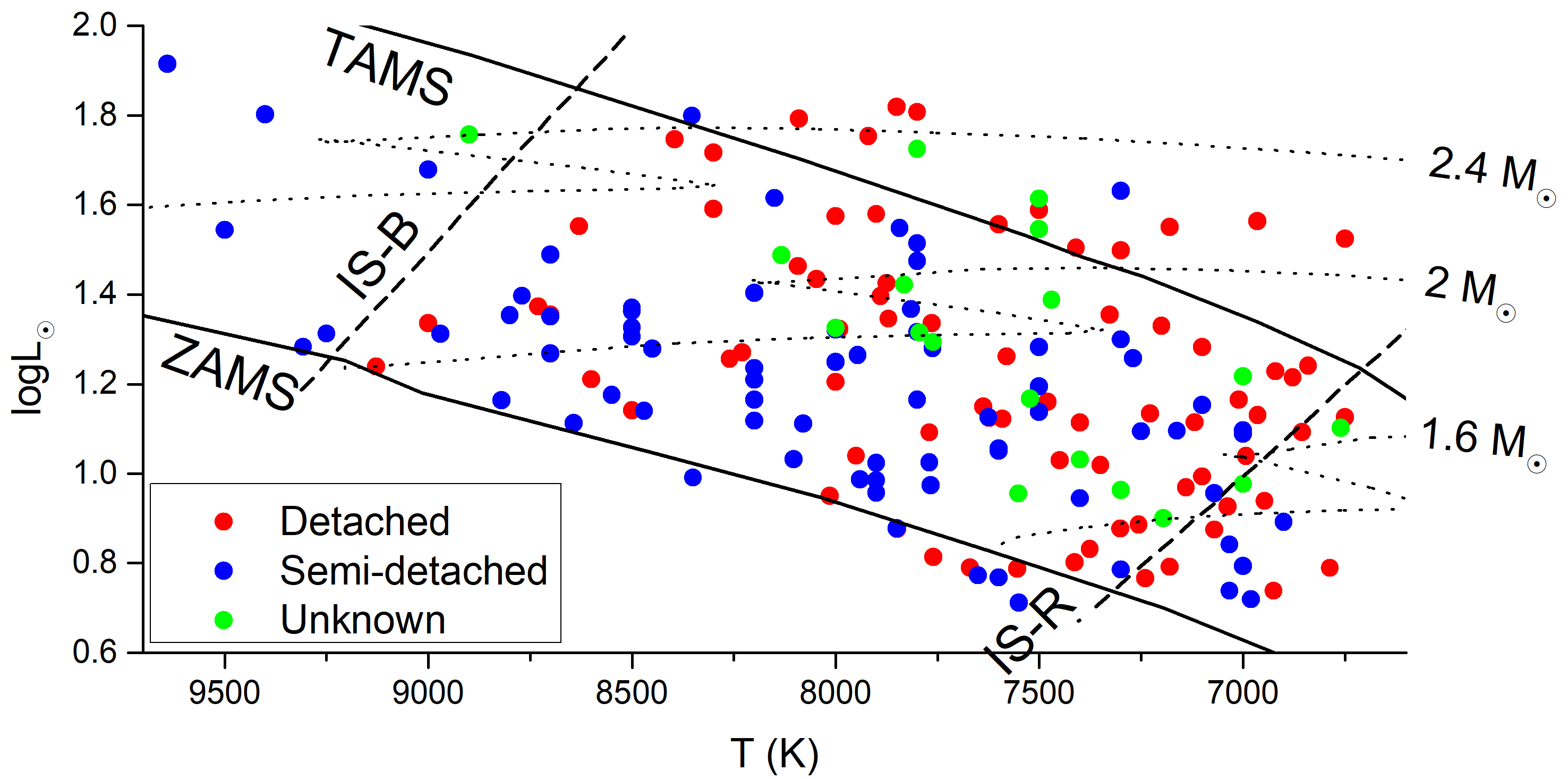}\vspace{-2mm}\\
    \caption{Distribution of $\delta$~Scuti stars in binary systems in the orbital-pulsational periods diagram (upper panel) and in the HR diagram (lower panel). The $\delta$~Scuti stars belonging to detached systems are denoted with red colour, those in semi-detached with blue, and those in systems with unknown Roche geometry with green. The $P_{\rm orb}$-$P_{\rm pul}$ diagrams includes only the cases for which accurate determination of their $P_{\rm orb}$ and $P_{\rm pul}$ has been made, while the $H-R$ diagram includes only those for which their absolute properties have been calculated. Figures are taken from \citet{LIA25a}.
\label{fig:dsbin} }
\end{figure}

\begin{figure}
    \centering
    \includegraphics[width=\columnwidth]{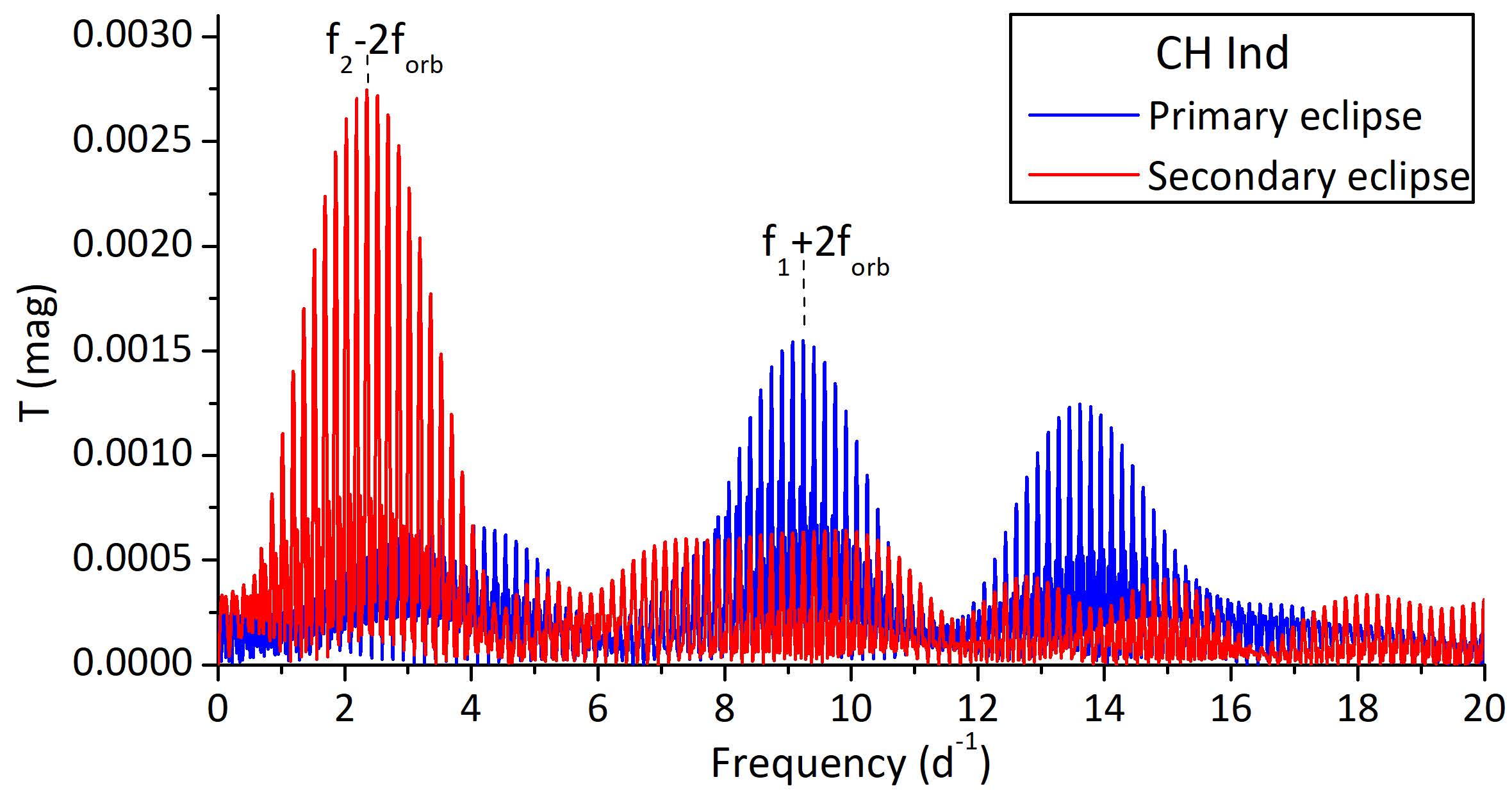}\\
    \caption{Example of pulsation detection during the partial eclipses of a detached EB. The frequency $f_1$ is detected during the primary eclipse and is almost vanished during the secondary. On the contrary, $f_2$ is detected during the secondary eclipse while its amplitude significantly decreases during the primary eclipse. Figure taken from \citet{LIA25b}.
\label{fig:dsecl} }
\end{figure}

\citet{MKRTI02} introduced the term `oEA~stars' (oscillating EBs of Algol type) for characterising the EBs with a $\delta$~Scuti mass accretor component of (B)A-F spectral type. The influence of mass accretion on the pulsations is one of the major open questions in asteroseismology \citep[cf.][]{TKACH09, BOWMAN19_apj}.

\citet{SOYDUGAN06} announced the first connection between orbital ($P_{\rm orb}$) and dominant pulsation ($P_{\rm pul}$) periods for binaries hosting a $\delta$~Scuti member. \citet{LIAKOS12}, after a six-year survey on candidate systems, published a boundary between $P_{\rm orb}-P_{\rm pul}$ beyond which these two quantities can be considered uncorrelated (i.e., $P_{\rm orb}\sim13$~d). \citet{ZHANGXB13} published the first theoretical attempt for this connection. \citet{LIANIA17} published an updated catalogue for these systems, proposed the existence of subgroups with different properties and provided new correlations between fundamental parameters of the pulsators according to the Roche geometry of their host systems. \citet{KAHRAMAN17}, based only on the EBs, suggested an almost doubled threshold for $P_{\rm orb}$. \citet{LIA25a} published a new catalogue with approximately 1000 cases of $\delta$~Scuti stars in binary systems and updated correlations between $P_{\rm orb}-P_{\rm pul}$ for both detached and semi-detached systems (Fig.~\ref{fig:dsbin}).

\subsection{Gamma Doradus pulsations}

\begin{figure}
    \centering
    \includegraphics[width=1\linewidth]{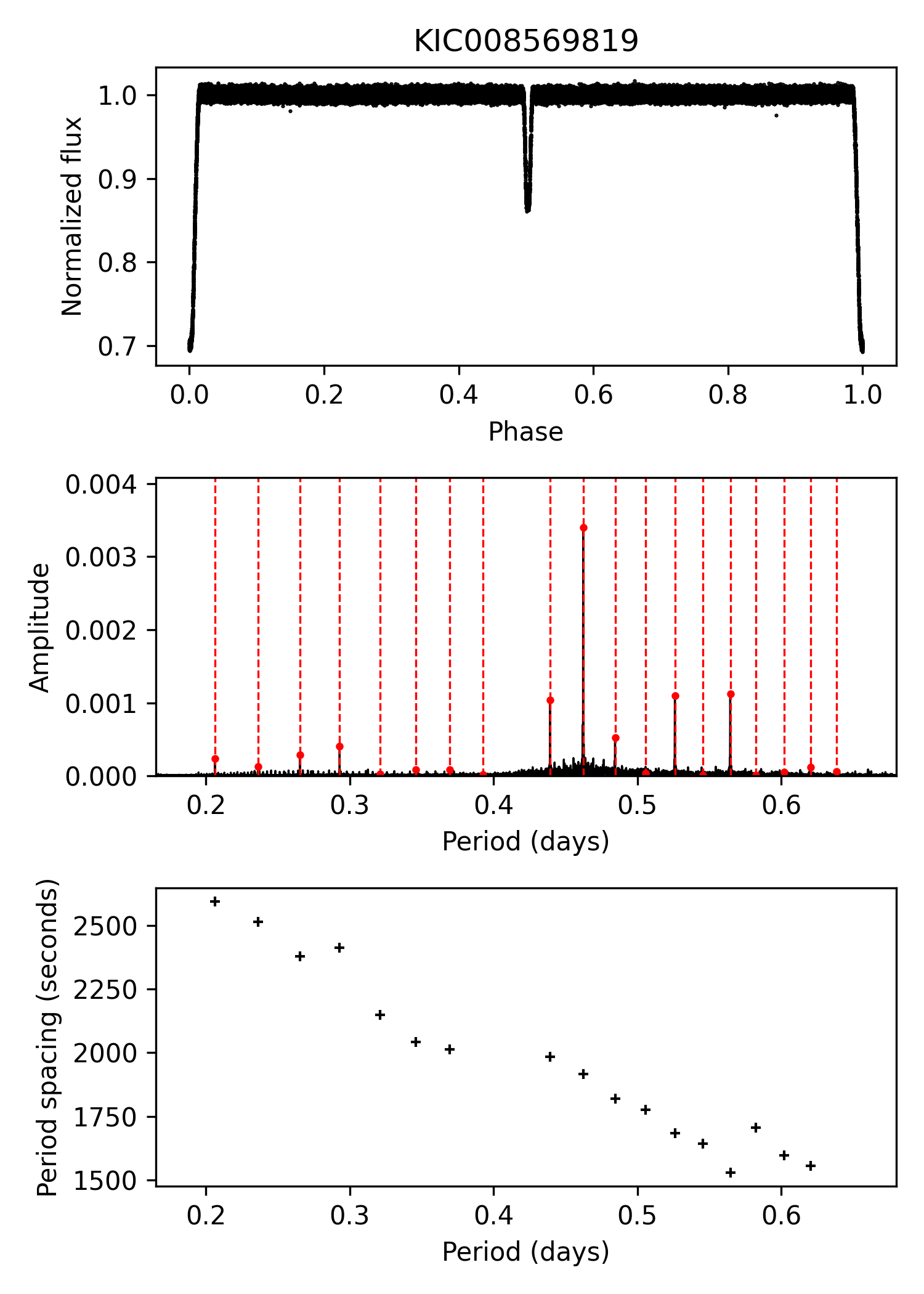}
    \caption{Example of a $\gamma$~Dor pulsator in an EB, KIC 8569819 \citep{Li_2020_gdor_in_EB}. Top: \kepler\ phase-folded light curve showing the eclipses. Middle: amplitude spectrum of the g-mode pulsations, with the identified oscillation modes marked by red symbols and the corresponding period-spacing sequence indicated by the dashed lines. Bottom: The extracted period-spacing pattern, which exhibits the characteristic decrease of period spacing with increasing period due to stellar rotation.}
    \label{fig:gdor_EB_8569819}
\end{figure}

$\gamma$~Dor stars are A- to F-type MS stars with masses typically between 1.4 and 2.0\Msun\ \citep{1999PASP..111..840K}. The pulsations observed in $\gamma$~Dor stars result from g-modes characterised by a high radial order and a low degree. The typical pulsation period ranges from 0.3 to 3\,d \citep[e.g.][]{1994MNRAS.270..905B,1999PASP..111..840K,2018MNRAS.477.2183S, 2018A&A...618A..24V,2019MNRAS.487..782L, Li_2020_gdor_large_sample}. Gravity modes exhibit high sensitivity to the near-core region \citep{2015ApJ...810...16T,2016A&A...593A.120V}. Thus, $\gamma$~Dor stars facilitate the investigation of stellar interiors, such as the asymptotic spacing, $\Pi_0$, and near-core rotation rate, $f_\mathrm{rot}$ \citep[e.g.][]{2016A&A...593A.120V, Li_2020_gdor_in_EB}. Nonetheless, a debate persists concerning the excitation process of $\gamma$~Dor stars. \citet{2000ApJ...542L..57G} and \citet{2005A&A...435..927D} proposed that the convective flux blocking mechanism, functioning at the base of the envelope convection zone, is responsible for the excitation of g-mode pulsations in the envelope. \citet{2016MNRAS.457.3163X} revealed that the radiative $\kappa$ mechanism plays a significant role in the  $\gamma$~Dor stars, whereas in cooler stars, convection and oscillations are more closely connected. The instability strip of $\gamma$~Dor stars is situated between Sun-like stars and $\delta$~Scuti stars. It overlaps with the red edge of the $\delta$~Scuti instability strip \citep{2005A&A...435..927D,2009AIPC.1170..477B,2013MNRAS.429.2500B, Li_2026_NGC3532}.

According to the asymptotic theory, high-order g-modes are expected to exhibit nearly uniform period spacings. For many years, however, identifying g-mode pulsations in $\gamma$~Dor stars from ground-based observations proved extremely challenging because of daily aliasing and the intrinsically low amplitudes of the oscillations. Thanks to the nearly four years of uninterrupted observations provided by \kepler, regular g-mode period-spacing patterns were finally resolved in these stars. Surprisingly, rather than exhibiting the constant spacings predicted by the simplest asymptotic theory \citep[one example is][]{2014MNRAS.444..102K}, the vast majority of $\gamma$ Dor stars show period spacings that decrease approximately linearly with increasing period \citep{VanReeth_2015}, as shown in the bottom panel of Fig.~\ref{fig:gdor_EB_8569819}. This behaviour is now well understood within the framework of the Traditional Approximation of Rotation (TAR), in which the Coriolis force modifies the propagation of gravity waves and introduces a characteristic slope in the period-spacing pattern \citep{2013MNRAS.429.2500B, Ouazzani_2017, 2018MNRAS.477.2183S}. By modelling these patterns, asteroseismology provides direct measurements of the near-core rotation rate and $\Pi_0$, which is closely related to the size and evolutionary stage of the stellar core.

A large number of $\gamma$~Dor stars have now been identified in binary systems, including both EBs \citep[e.g.][]{Lee_JW_2014, Guo_Zhao_2016, Lee_JW_2016, Guo_Zhao_2017, Helminiak_2017, Kjurkchieva_2017, Samadi_Ghadim_2018, Ozdarcan_2017, Sowicka_2017, Zhang_Xiaobin_2018, Lee_JW_2018, Guo_Zhao_2019_4142768, Guo_Zhao_2019_7385478, Zhang_Xiaobin_2020, Sekaran_2021, MeVanreeth22mn, van2023tidally, Kemp_2025} and non-eclipsing binaries \citep{Schmid_2015, Keen_2015}. A comprehensive summary of the known systems was provided by \citet{Li_2020_gdor_in_EB}, who compiled a sample of 35 $\gamma$~Dor stars in binary systems.

Binary systems are fundamental to several critical relationships employed in asteroseismology \citep{2018NewA...62...70I,2020MNRAS.491.5980H}. The determination of masses and radii is rarely achieved with greater accuracy than through the analysis of orbital dynamics and the depths of eclipses. As a result, $\gamma$~Dor stars within binary systems present substantial research opportunities. They offer a dual chance to deepen our understanding of the interior physics of stars by utilising g-modes. Pulsations play a vital role in probing the deep regions of a star, enhancing our understanding of stellar rotation, convective core boundary mixing, envelope mixing, opacity, and magnetic fields \citep[e.g.][]{Mombarg_2021, Garcia2022, Mombarg2023, Takata2026, Ihallaine2026}. To achieve this objective, we require new satellite-based observations and a survey aimed at increasing the number of $\gamma$~Dor stars discovered in EBs. For now, there are only 35 EBs from \kepler\ that have g-mode pulsators \citep{Li_2020_gdor_in_EB}. \plato\ offers an excellent opportunity to obtain continuous high precision photometric data for a much larger sample.

\subsection{Binary systems containing solar-like oscillating stars}

\kepler\ provided the first sample of solar-like oscillating stars in binary systems. Since the discovery of the first, the red giant in KIC\,8410637 by \citet{Hekker2010}, around two dozen EBs with oscillating red giant components have been reported and studied \citep{Frandsen2013,
Gaulme2014, Gaulme_et_al_16, Gaulme2020, Beck2014,  Rawls2016,  themessl2018, Brogaard2018a, GaulmeGuzik2019, Buldgen2019, Benbakoura2021, Jorgensen2021, Brogaard2022, Beck2022, Thomsen2022, Thomsen2025}. \plato\ will observe a similar number of red giants as \kepler\ ($\sim$ 20-30,000) via the scvPIC process \citep{Zwintz2026_SCV}. We can therefore na\"{\i}vely expect a similar number of new detections. This means that the sample size will remain a significant limitation for the EBs even with \plato\ LOPS2, but will increase when additional fields are observed. The amount of EBs can be increased if candidate systems are identified from \gaia, \tess, or other sources and fed into the target selection ahead of time. The first EB in the LOPS2 field with an oscillating red giant has already been identified (TIC\,293937699, \citep{Beck2024}).

Oscillating red giants in EBs are excellent for testing asteroseismology. Seismic analyses, while incredibly precise, are necessarily dependent on the accuracy of stellar evolution models. Fundamental stellar masses and radii from EBs offer a rare chance to compare with independent measurements of equal or higher precision than asteroseismology. This has been used to confirm that asteroseismic scaling relations based on the Sun \citep[e.g.][]{Brown1991, Kjeldsen1995, kallinger2010, Chaplin2011, Hekker2020_ScalingRelations} produce systematically overestimated masses and radii for red giants, by $10-25\%$ (mass) and $3-10\%$ (radius), unless theoretical or empirical corrections \citep[e.g.][]{Mosser2013, Sharma2016, Rodrigues2017, Viani2017, Kallinger2018,Li2023} are introduced to account for the difference in evolution \citep[see e.g.][]{Gaulme_et_al_16, Brogaard2018a, themessl2018, Thomsen2022, 2026MNRAS.549g1069Y}. This finding is corroborated by \gaia\ parallaxes \citep{Huber2017}.


The red giant-hosting EBs have recently been shown as excellent benchmarks for Galactic archaeology as well. \citet{Brogaard2022} and \citet{Thomsen2025} studied old EBs formed in the Milky Way thick disc, and found agreement between asteroseismology and dynamical studies. By forgoing scaling relations in favour of precise modelling of individual oscillation frequencies, agreement with dynamical values of 1.5\% (6-10\%) on the mass (age) can be reached even for stars with metal-poor, alpha-enhanced chemistry \citep{Thomsen2025}. This is especially reassuring for past and future studies seeking to use individual frequency modelling on red giants in order to infer the Milky Way merger history \citep[see e.g.][]{Montalban2021}. While not the main goal of \plato, the mission will be able to offer even further advances in Galactic archaeology, and old binaries in \plato\ can therefore continue the role of independent validators.

\begin{figure}
    \centering
    \includegraphics[width=\columnwidth]{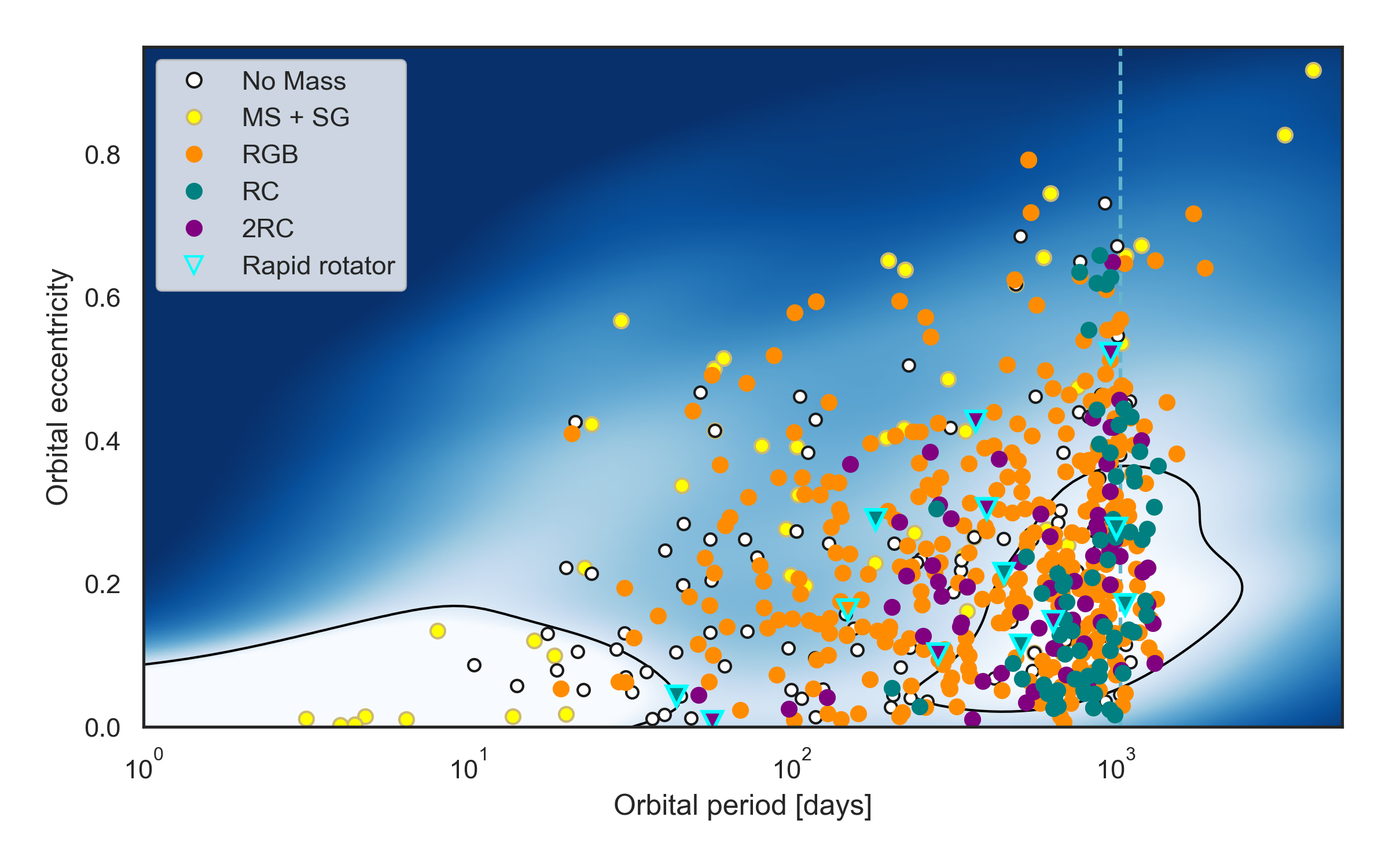}\vspace{-2mm}
    \caption{Orbital parameters of binary systems with seismically inferred evolutionary states. The colour code indicates the evolutionary states of red giants, and oscillating MS+SG primaries are shown in yellow. Stars found to be rapid rotators are marked as triangles.  The 
    colour map represents the KDE of the full SBX catalogue \citep{Merle+26mn}, with black lines outlining regions where the density exceeds seven times the median value. Figure patterned after ref.~\citep{Beck2026}.
\label{fig:epPlaneEvol} }
\end{figure}

As shown by \cite{Mowlavi2023} EBs are particularly rare in the red-giant phase, which was attributed to the eclipse probability dropping drastically below 1\% for orbital periods longer than $\sim$500\,d \citep{Beck2024}. Therefore, the sample size of EBs will likely remain low even with \plato\ LOPS2, and EBs with red giant oscillators in turn might stay limited to the role of testing and validation systems. Furthermore, the sample of EBs nearly exclusively consists of RGB stars as He-core burning stars are found on periods longer than 700\,d (see Fig.\,\ref{fig:epPlaneEvol}), leaving the calibration of scaling relations blind to the MS and the red clump phase \citep{Beck2022}. One of the key differences between the evolutionary states is the density gradient \citep[see e.g.][]{Pinsonneault2025}, which might have a significant impact on the scaling relations.

As an alternative to EBs, astrometric and interferometric binaries hosting solar-like oscillators can offer similar fundamental constraints as well. Before \gaia, this was limited to the nearest stars \citep[see, e.g., ][]{Metcalfe2012, White2013,Bazot2016,Grundahl2017,Marcussen2026}.
Now, however, large samples of astrometric binaries hosting oscillating solar-like oscillators can be identified and studied with \gaia\ data. Since astrometry allows for the measurement of orbital inclination, any system that exhibits an SB2 signature will allow for fundamental measurement of the mass of the oscillator. As suggested by \citet{Beck2024}, astrometric binaries identified in the LOPS2 field offer a promising alternative to the sparse population of EBs, enabling the construction of a larger and more diverse benchmark sample across a broader range of stellar masses, metallicities, and orbital configurations, to overcome biases introduced by small-number statistics. About 1500 systems detected from \gaia\ astrometry \citep{Arenou2023} were selected for the \plato\ scvPIC catalogue. As a proof of concept of this strategy, \cite{Beck2026dyn} provided a full analysis for the MS oscillator, SB2 and \gaia\ astrometric binary system KIC\,9693187.

Another rewarding group of binary systems for testing stellar models and theory of stellar evolution are binary systems, hosting two oscillating stars, so-called asteroseismic binaries. Single-object studies of two oscillating stars have already been demonstrated with \kepler\ data to offer rare, and sometimes unique constraints on stellar evolution theory \citep{Appourchaux2015, Rawls2016, White2017, Beck2018a, Li2018b, Marcadon2018, Murphy2021, Grossmann2025, Schimak2026}. Binaries with two evolved solar-like oscillators are expected to have an initial mass ratio close to unity \citep{Mazzi2025}, and offers the closest we can get -- outside of clusters -- to studying the same star in two different evolutionary phases. New asteroseismic binaries are still being discovered in archival \kepler\ data to this day \citep[see e.g.][]{Bell2019,Espinoza-Rojas2025, Choi2025, Pinsonneault2025}, and predictions from population synthesis suggest that around 0.1--1\% of red giant systems with long-duration time-series could contain a second detectable oscillator \citep{miglio2014, Mazzi2025}. These are expected to be found in moderate quantities in \plato.

\subsection{Asteroseismology of M dwarfs in EBs}

The asteroseismic potential of M dwarfs remains largely unexplored observationally, despite strong theoretical predictions that low-mass stars ($M \approx 0.1$--0.6\Msun) can sustain both radial and non-radial oscillations. Non-adiabatic calculations indicate that modes may be excited through a combination of mechanisms, including the $\epsilon$-mechanism associated with deuterium and $^3$He burning, as well as convective flux blocking in partially convective models, with characteristic periods ranging from $\sim$20~min to a few hours on the MS \citep{RodriguezLopez2012,RodriguezLopez2014}. In addition, their deep or fully convective interiors make M dwarfs natural candidates for solar-like oscillations driven by turbulent convection, albeit with very short periods (minutes) and extremely low amplitudes (of order $\mu$mag in brightness and cm\,s$^{-1}$ in RV), which have so far prevented unambiguous detections in photometric surveys \citep{RodriguezLopez2016,Baran2011a}. High-cadence spectroscopic searches have begun to approach the required sensitivity, placing upper limits at the $\sim$0.5~m\,s$^{-1}$ level and revealing tantalising but unconfirmed signals in the expected frequency range \citep{Berdinas2017,Berdinas2019}.

The observational confirmation of oscillations in M dwarfs would provide direct constraints on their internal structure, convection, and magnetic properties, which are widely invoked to explain the long-standing radius discrepancy observed in low-mass stars (see Section~\ref{sec:radiusdiscrepancy}). In this context, asteroseismology offers an unique and independent probe of the internal stratification and convective efficiency, with the potential to directly test the assumptions underlying stellar models.

In the context of \plato, the large dedicated M-dwarf sample (P4; \citep{Rauer+25exa}) and the availability of long, high-precision, and quasi-continuous photometric time series offer a unique opportunity to probe this regime for the first time at the required sensitivity. While the intrinsic low amplitudes and strong magnetic activity of M dwarfs will continue to challenge individual detections, the combination of long temporal baselines, high cadence, and ensemble statistics may enable either the first robust detections or stringent upper limits on oscillation amplitudes. Crucially, in EBs, even partial seismic constraints would complement the model-independent masses and radii derived from orbital analyses, providing a powerful diagnostic to disentangle the roles of magnetic activity, convection efficiency, and chemical composition in shaping the observed properties of low-mass stars. This synergy between asteroseismology and binary modelling, already transformative for other classes of pulsators, could therefore play a decisive role in resolving the discrepancies between theory and observations in the low-mass regime.

\subsection{Tidally perturbed pulsations}

In close binaries, tidal distortion can cause a star's pulsations to be either wholly or partially aligned with the tidal axis (which passes through the centres of the two stars).
Tidally perturbed (or tidally tilted) pulsators contrast with the standard case in which pulsations are aligned with respect to the rotation axis by the centrifugal and Coriolis forces --- see discussion by \citet{2026ARA&A..64..223S}. Such systems are conceptually similar to the oblique pulsations of rapidly oscillating Ap stars \citep{kurtz1982rapidly}, in which pulsations are misaligned by strong magnetic fields rather than tides. Due to their misalignment with respect to the rotation axis, tidally tilted modes precess in and out of view and, as a result, appear to the observer to undergo amplitude and phase modulation on the rotation period \citep{fuller2020tidally}. In the frequency domain, this causes single modes to appear as combs of peaks which are {exactly} spaced by the rotational frequency (as opposed to the approximately uniform frequency spacing caused by rotational forces).

The first three clear detections of tidally tilted pulsations were made in close binaries ($P_{\mathrm{orb}}\approx1.1$--$1.6\,\mathrm{d}$) containing $\delta$~Scuti stars: HD 74423 \citep{handler2020tidally}, CO Camelopardalis \citep{kurtz2020single}, and TIC 63328020 \citep{rappaport2021tidally}, although other more-complicated systems with clear tidal effects were reported by \citet{balona2018effect} and \citet{BOWMAN19_apj}. Subsequent discoveries have collected a large diversity of tidally perturbed pulsators. Besides MS $\delta$~Scuti stars in close binaries \citep[e.g.,][]{lee2021tidally,jennings2024characterization}, tidally tilted modes have since been discovered in a hot subdwarf \citep{jayaraman2022tidally}, $\beta$~Cephei stars \citep{southworth2020discovery,southworth2021beta,li2025tidally}, a pre-MS $\delta$~Scuti star \citep{steindl2021tidally}, and a number of post-mass-transfer EBs \citep[e.g.,][]{rappaport2021tidally,shi2021hl,kahraman2022mass}.

Furthermore, while p- and f-modes are especially susceptible to tidal tilting, tidally tilted g-modes have also been discovered in a handful of $\gamma$~Dor stars \citep{van2022v456,van2023tidally}, a slowly-pulsating B-type star \citep{jerzykiewicz2020brite}, and at least one hybrid pulsator \citep{jennings2024physical}. Furthermore, a new class of triaxial pulsators, in which both the rotation and tidal axes play a major role, were predicted \citep{fuller2025tidally} and soon after discovered \citep{jayaraman2024tic,handler2025cmi}. In the future, tidally tilted modes may also be discovered in stochastic pulsators via spectral coherence  \citep{rui2025oblique} in a large number of long-duration \plato\ light curves for a wide range of binary systems across the HR~diagram.

\subsection{Probing tidal effects via stellar pulsations}
\label{sucsec:tidal_effects_by_pulsation}

\begin{figure}
    \centering
    \includegraphics[width=1\linewidth,trim=1cm 0.2cm 0cm 1.6cm,clip]{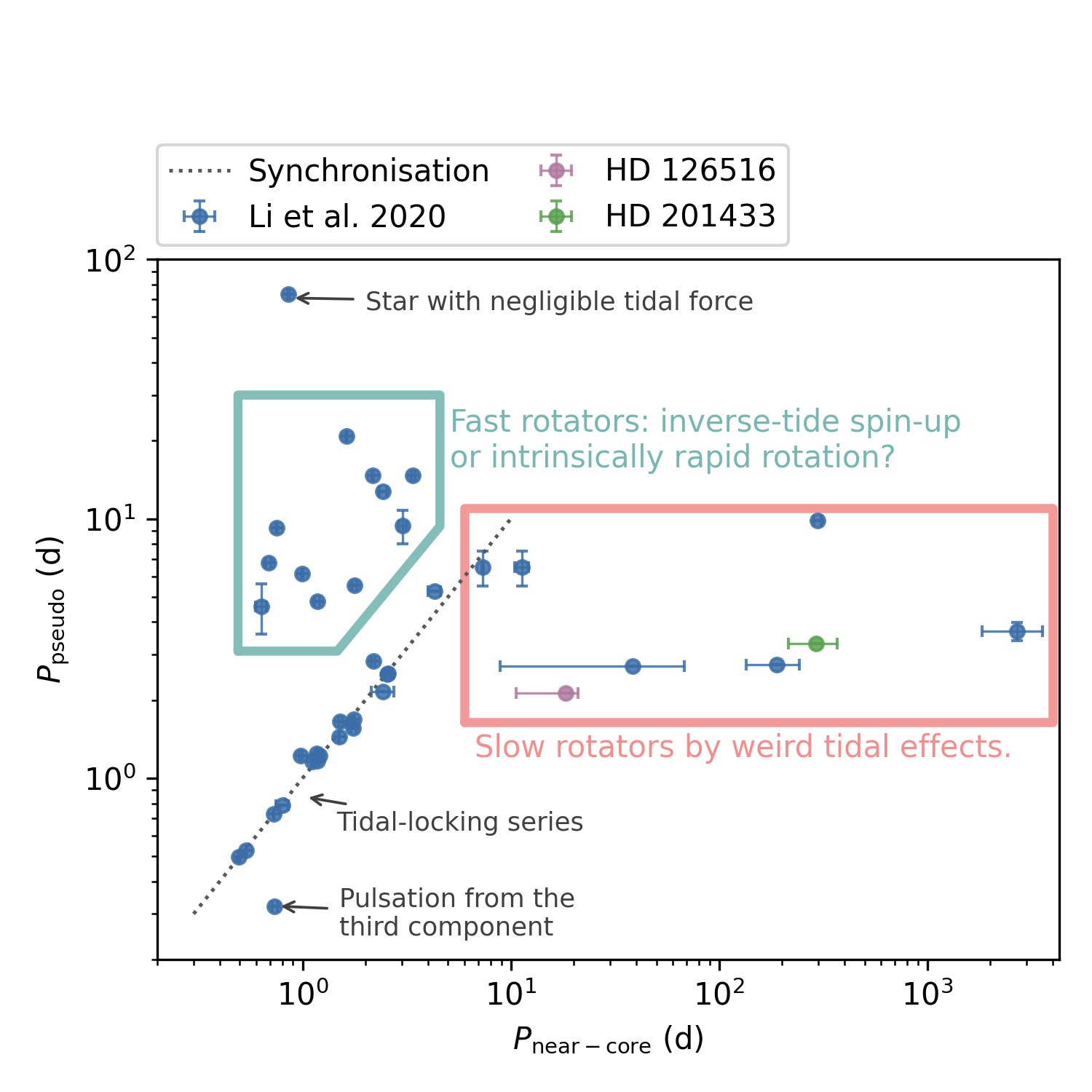}
    \caption{Relation between stellar rotation periods and orbital periods. The x-axis shows near-core rotation periods inferred from g-mode pulsations (\citealt{Li_2020_gdor_in_EB} for most stars and \citealt{Kallinger2017} for HD\,201433), or the surface rotation period inferred from $v\sin i$ for HD\,126516 \citep{Fekel2019}. The y-axis shows the pseudosynchronised period. All stars shown are MS stars with $T_\mathrm{eff} \gtrsim 7000\,\mathrm{K}$.}
    \label{fig:gdor_EB_rotation}
\end{figure}

In close binary systems, tidal forces can strongly influence internal angular momentum transport and element mixing, thereby reshaping their evolutionary pathways. Furthermore, tidal spin--orbit interactions can profoundly affect binary evolution, with implications ranging from supernovae to BH mergers \citep[e.g.][]{Mapelli2021, Fuller2019}. However, the theoretical framework describing stellar tides remains uncertain and is still under debate with limited observational constraints.

To exploit the advantage that g-mode pulsators such as $\gamma$~Dor stars probe near-core rotation rates directly, we focus on early-type stars (hotter than $\sim$7000\,K) that have convective cores and radiative envelopes. In these stars, tidal dissipation is expected to be dominated by dynamical tides, which excite internal stellar waves and drive angular momentum exchange \citep[e.g.][]{Zahn1975}. In the classical picture of tidal evolution, angular momentum transport between stellar rotation and orbital motion leads to orbital circularisation and spin--orbit synchronisation. In eccentric systems, the stellar spin instead evolves toward a pseudosynchronous state at which the orbit-averaged tidal torque vanishes \citep{Hut1981}. However, this paradigm has recently been challenged by both observational and theoretical developments.

Observationally, the \kepler\ mission revealed a large population of EBs exhibiting g-mode pulsations \citep[e.g.][]{GaulmeGuzik2019, Li_2020_gdor_in_EB}. Fig.~\ref{fig:gdor_EB_rotation} summarises current measurements of near-core rotation periods in short-period binaries, where the near-core rotation periods were measured by g-modes. Surprisingly, systems with orbital periods of $\sim$2--13\,d are often found to have near-core rotation periods that are asynchronous with the orbital period \citep{Li_2020_gdor_in_EB}. In some cases, the near-core rotation periods reach hundreds of days, as shown by the region enclosed by the red box in Fig.~\ref{fig:gdor_EB_rotation}. This finding challenges the traditional expectation of efficient tidal synchronisation.

From a theoretical perspective, two possible mechanisms have been proposed to explain the formation of slow rotators in close binaries. First, {inverse tides}, which are driven by tidally excited modes, can transfer energy in the opposite direction to that expected from classical tides, driving stars away from synchronicity and potentially producing very fast or very slow stellar rotation rates \citep{Fuller2021, Fellay2026}. Second, in hierarchical triple systems, a tertiary companion can induce orbital precession of the inner binary. The coupling between this orbital precession and stellar spin precession may trap the star in a highly misaligned, sub-synchronous {Cassini state}, providing another pathway to very slow rotation \citep{FullerFelce2024}.

In addition, advances in tidal theory suggest that the concept of a unique synchronisation state may not be well defined. In particular, it has been shown that the tidal torque may not vanish at a single rotation frequency, but instead changes sign over a range of rotation rates, a phenomenon referred to as blurred pseudosynchronisation \citep{Sun2023, Townsend2023}. This implies that tidal interactions may not drive stars toward exact synchronisation, but instead maintain them within a range of rotation states.

Motivated by the substantial uncertainties in both observations and tidal theory, \plato\ will provide an unprecedented opportunity to investigate tidal interactions in close binaries through the asteroseismology of MS pulsators with $T_\mathrm{eff}\gtrsim7000\,\mathrm{K}$. The large and homogeneous sample of pulsating binaries expected from \plato\ will enable: measurements of internal stellar rotation, by determining the near-core rotation rates from g-modes and, where possible, the envelope rotation from p-modes or surface variability, thereby directly probing the efficiency of tidal angular momentum transport; joint binary and asteroseismic modelling of EBs, combining dynamical masses and radii with seismic constraints to determine stellar ages, internal structures, and evolutionary states with unprecedented precision; and population-level tests of tidal evolution theories, including classical dynamical tides, inverse tides, Cassini-state evolution, and blurred pseudosynchronisation, across a well-characterised sample spanning a wide range of orbital periods, eccentricities, masses, and evolutionary stages.

Compared to previous space missions, \plato\ combines several unique capabilities that are particularly well suited for this science case. Its long observing baseline will resolve rotational splittings and g-mode period-spacing patterns in slowly rotating stars, enabling precise measurements of near-core rotation over a wide range of orbital periods, thus different tidal scenarios. At the same time, the 10-min cadence will significantly extend the accessible frequency range, allowing p-mode pulsations to be detected in many $\delta$~Scuti stars and hybrid $\gamma$~Dor/$\delta$~Scuti pulsators that were inaccessible with the 30-min cadence of \kepler. The simultaneous detection of g- and p-modes will therefore provide direct constraints on both the near-core and envelope rotation rates, opening a new window on radial differential rotation in close binary systems.

Furthermore, the brightness of \plato\ targets will facilitate extensive spectroscopic follow-up, including precise RVs, abundance analyses, Rossiter-McLaughlin observations, and searches for tertiary companions. Combining these complementary observations with binary modelling and asteroseismology will enable accurate determinations of stellar masses, radii, ages, internal structures, spin--orbit geometries, and evolutionary states.

\subsection{Pulsation-timing binary stars}
\label{sec:pulsation-timing}

\begin{figure*}
    \centering
    \includegraphics[width=0.995\linewidth]{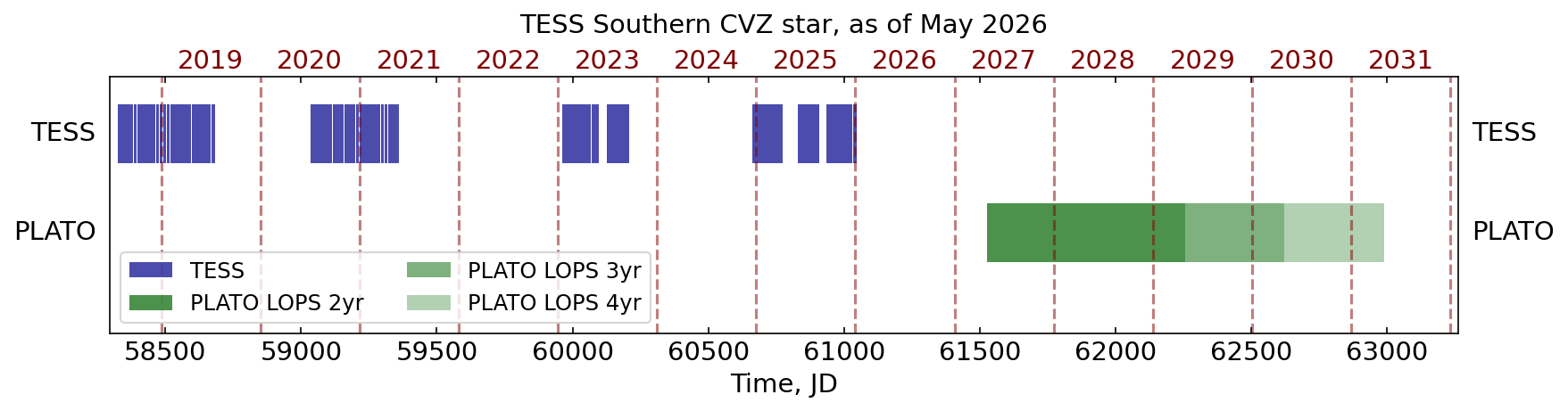}\\
    \caption{Light curve coverage for a typical $\delta$~Sct star observed by TESS in its southern CVZ up to sector 98
(blue). Coverage by PLATO based on a 2, 3 or 4-yr LOPS2 is shown by brightening shades of green. Calendar
years are delimited by dashed brown lines.}
    \label{fig:PLATO-TESS_pulsation_timing}
\end{figure*}

Pulsation-timing binaries probe orbits with periods longer than those typically discovered via eclipses. The geometric probability of an eclipse scales as the inverse of semimajor axis, whereas pulsation timing has a sensitivity that scales linearly with semimajor axis \citep{murphy2018}.

Pulsation timing has so far been most promising for $\delta$~Scuti pulsators, yielding over 350 orbits from \kepler\ light curves \citep{murphyetal2018,murphyetal2020a} and 26 from \tess\ \citep{vaulatoetal2022,dholakiaetal2025}. In both cases, the number of detected systems was much higher than the number that could be characterised, owing to the finite length of the light curves and, in the case of \tess, due to gaps between coverage. Searches using other types of pulsating star are not expected to be as prosperous based on arguments of phase coherence and pulsation signal-to-noise \citep{comptonetal2016}, but some success is being had with \tess\ for subdwarfs \citep{otanietal2025}. Here, we focus on the prospects for $\delta$~Scuti stars with \plato.

A particularly strong case can be made for a pulsation timing survey of the overlapping region between the \tess\ southern CVZ and the \plato\ LOPS2 field. Such targets will benefit from $\sim$7\,yr of \tess\ coverage, consisting of 4$\times$1\,yr of photometry interspersed with 3$\times$1\,yr of gaps, followed by an 18-month gap and then \plato\ coverage (Fig.\,\ref{fig:PLATO-TESS_pulsation_timing})\footnotetext{\url{https://tess.mit.edu/observations}}. The total time-base will exceed 12\,yr, allowing us to probe Jupiter-like orbits. In addition, the orbital period aliases caused by the gaps in \tess\ coverage will be filled by the continuous \plato\ coverage.

In addition to simulating the coverage, we have simulated the detectability of companions to $\delta$~Scuti stars based on expected signal strengths and measured \tess\ noise properties. The former are readily calculable for any combination of orbital parameters \citep{murphyetal2016b}. The noise is estimable by applying a pulsation timing search on a $\delta$~Scuti star that is not known to have a companion. For this, we used TIC\,232606431, chosen because the Fourier transform of its \tess\ light curve was a `good' representation of a $\delta$~Scuti star, and because it had data available in various \tess\ cadences (120, 200, 600 and 1800\,s) with their corresponding reduction pipelines \citep{jenkinsetal2016,huangetal2020a}. In particular, using the time-delay algorithms described in \citet{murphyetal2014}, we noted that faster \tess\ cadences did not necessarily result in lower noise, and that there was significant influence from the quality of the data reduction for each cadence. The best performance came from the 39 sectors of 120-s cadence, reduced by the SPOC pipeline \citep{jenkinsetal2016}, where the time-delay noise in Fourier space was 1.5\,s. From here, we assume that: (i), when the \tess\ time-span increases to 4\,yr for this target, that noise level will drop to 1.0\,s; (ii), since that the time-delay noise level for a good \kepler\ $\delta$~Scuti star with 4\,yr of data is also around 1.0\,s \citep{murphyetal2016c}, \plato\ will achieve a similar signal-to-noise ratio (SNR) in its 4\,yr of observations; and (iii), that combining 4\,yr of \tess\ and 4\,yr of \plato\ observations will result in the noise dropping by $\sqrt 2$ to 0.7\,s. This is a somewhat pessimistic view of the noise reduction, since tests based on subdividing the \tess\ light curves showed that the time-delay noise reduces by $\sim$$T^2$ rather than $\sqrt T$. Using the latest pulsation-timing software might reduce the noise further \citep{heyetal2020b,dholakiaetal2025}.

\begin{figure}
    \centering
    \includegraphics[width=0.995\linewidth]{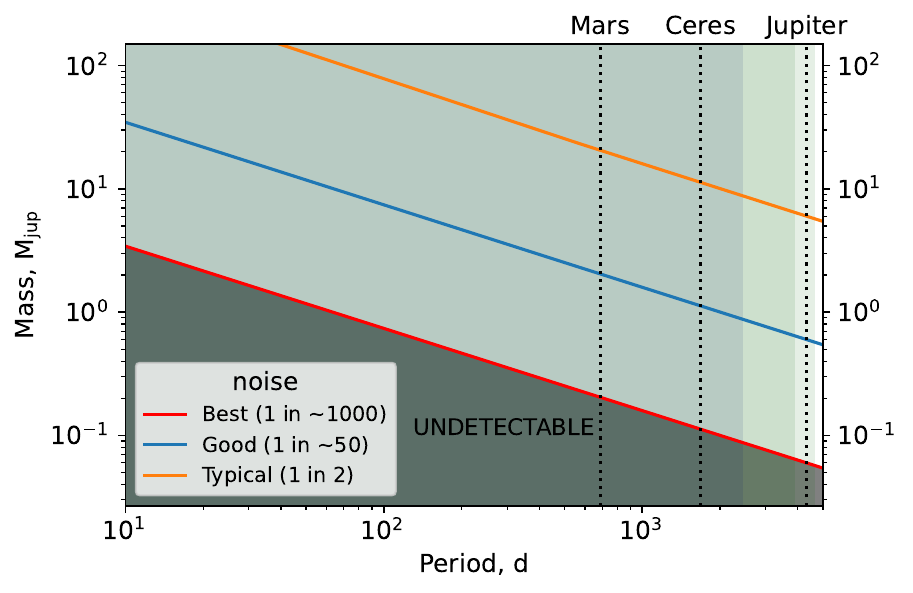}\\
    \caption{Detectable companion masses as a function of orbital period, using pulsation timing of the combined \tess\ + \plato\ sample. Light curve durations are indicated with the shaded green backgrounds, matching Fig.\,\ref{fig:PLATO-TESS_pulsation_timing}. Vertical dashed lines correspond to the orbital periods of Mars, Ceres, and Jupiter respectively. Diagonal coloured lines indicate the noise levels of the typical, good, a best-case $\delta$~Scuti star, as indicated in the legend. Companions lying in the region below the red line will have signals too low to be detected, even in the best case.}
    \label{fig:detection_thresholds}
\end{figure}

The detectability of various companions at different periods based on this noise level is shown in Fig.\,\ref{fig:detection_thresholds}. With \plato+\tess\, we will be able to detect BDs with $P>50$\,d, and calculate their occurrence rate. The SNR requirement to detect objects at the planet/brown-dwarf mass boundary in Jupiter-like orbits is exceeded by a factor of 2 in the `typical' case (50\% of targets). Similarly, for `good' cases ($\sim2$\% of targets) we will exceed the SNR requirement to detect Jupiter-mass planets in Jupiter-like orbits by a factor of two, and in the very best case we might expect to detect a Neptune-mass planet (0.05\,M$_{\rm Jup}$). A complete M-dwarf census at all periods from $\sim$20\,d to 12\,yr will be possible.

The science case for a pulsation timing study is clear. The companions detectable by pulsation timing of intermediate stars are undetectable by any other means. The geometric probability of eclipses is too low, the RV amplitudes are too low even for M dwarf companions given the typically rapid rotation of A and early F stars, and the astrometric wobble from BD and planetary companions will also be undetectable. Yet, with pulsation timing, all of the above will be detectable and their occurrence rates will be calculable. No other photometric survey is capable of probing the demographics of exoplanets around hot stars and at orbits beyond the ice line.

\subsection{Classical pulsators (Cepheids, RR Lyrae stars)}

Similarly to SBs, Cepheid variables in EBs are objects of primary importance in anchoring the period-luminosity relationship valid for these pulsating supergiant variable stars because this relationship is a fundamental tool for establishing the cosmic distance scale.

Classical Cepheids showing EB variability superimposed on the brightness variations caused by stellar pulsation have been found in both Magellanic Clouds during the OGLE project \citep{Udalski+15aca}. Although almost a dozen such stellar pairs are known in the Magellanic Clouds, there is only one known Cepheid belonging to an EB in our own Galaxy: TYC-1031-1262-1, a Type~II Cepheid \citep{2007MNRAS.379L..60A}.

RR Lyrae stars in binary systems have long been searched for. Long-period (years) binaries may theoretically survive, while short-period ones will be destroyed by earlier phases of stellar evolution. The only confirmed RR Lyrae star in a binary system is TU UMa \citep{Liska2016}, identified from large-amplitude periodic O–C variations that were explained by the light-time effect. \citet{Hajdu2015} analysed the O-C variations of RR Lyrae stars in the OGLE database and found a dozen firm binary candidates. Ref.\ \citet{Hajdu2021} later extended this sample and derived a trimodal mass distribution of the possible companions corresponding to WD and MS, red dwarf, and BD binary companions.

Recently, a new binary formation channel for RR Lyrae stars was proposed \citep{Bobrick2024} that would produce high-metallicity RR Lyrae stars in binary systems with much younger ages than conventionally considered (10-13 Gyr). Further research is necessary to establish the effectiveness (and existence) of this proposed formation route.

\citet{Kervella2019a,Kervella2019b} used \gaia\ proper motions to identify classical Cepheids and RR Lyrae stars in binary systems through detecting proper motion anomalies. They determined a binary fraction of likely above 80\% and at least 7\%, respectively.

Based on its potential to perform long, uninterrupted observations, \plato\ will be helpful in confirming binary candidates and finding new ones based on the light-time effect.


\section{Higher-order multiplicity}
\label{sec:multi}

This review has so far concentrated on binary systems, but stellar systems with three or more components also offer important scientific opportunities. The fraction of these ranges from 5-18\% in late-type stars \citep[see][and references therein]{merle2024} to 60-90\% for early types \citep{Moe2017, Offner2023}. Beyond the intrinsic curiosity associated with such systems, they act as critical tracers of stellar formation and evolution.

While recent developments in interferometry have given us the power to observe binary and triple star formation \citep{Looney_2000,Czekala_2017,Lee_2023,Alaguero_2024, Cuello_2026, Ribas_2026}, historically it has been large-scale binary statistics that have helped us constrain the star-formation theories \citep{Fekel1981,Raghavan_2010}. While binary statistics are well established \citep{Sana2012,Moe2017,Tokovinin_2021}, a general idea about multiples is still under construction \citep{Tokovinin_2021,Moharana_2025}. Photodynamical studies of multiple systems provide us with orbital parameters with the help of photometry alone \citep{Borkovits2016,Mitnyan2020,Rappaport2023,Kostov2024b}. Detailed analysis also allows estimates of some spectroscopic parameters. This has helped in building the current idea that most of the compact hierarchical triples (CHTs; the subset of multiples that will be best represented in \plato) are formed similar to close binaries \citep{Moharana_2024}. With \plato, long-term photometric variability in close hierarchical multiples can allow for estimation of mutual inclination and eccentricities of the orbits. Both of these parameters are crucial to improve the understanding of how these multiples are formed.

\begin{figure}
    \centering
    \includegraphics[width=\columnwidth]{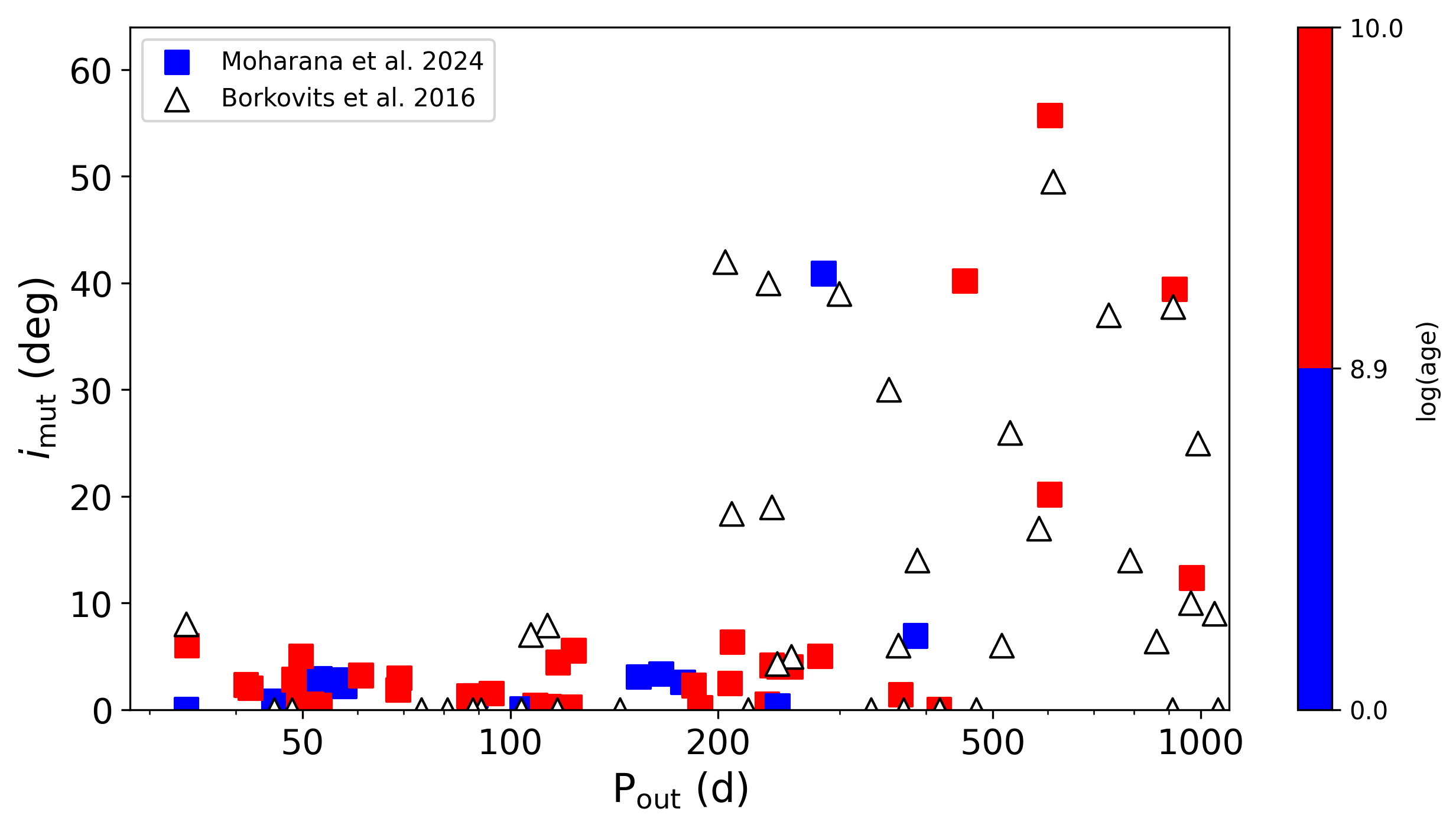}
    \caption{Distribution of mutual inclinations for CHTs with different outer orbit periods. All CHTs below 200~d are near-planar systems.}
    \label{fig:p2vsim}
\end{figure}

A dominant fraction of CHTs are co-planar. This bias could arise from the fact that with space-based photometry we discovered a lot of triply eclipsing triples where the mutual inclination ($i_\mathrm{mut}$) is between 0 and 10 degrees. But this could also be because it is easier to detect short outer-period ($P_\mathrm{out}$) CHTs, which are mostly coplanar. \citet{Moharana_2024} showed that there are indications of a $P_\mathrm{out}$ `coplanarity limit' below which most CHTs are nearly coplanar. The supposed coplanarity limit lies between 150~d and 400~d (Fig.~\ref{fig:p2vsim}). The initial \plato\ run will observe the LOPS2 field for 2~yr. This will allow a robust sampling of the outer orbit of a CHT with such periods. The distribution of $P_\mathrm{out}$ and $i_\mathrm{mut}$ is similar to the eccentricity distribution for binaries, and the limit slightly depends on the age of the system \citep{Moharana_2024}. Such coplanarity could be of tidal origin, and improving the $i_\mathrm{mut}$ measurements at the limit could help us understand the effects of tides in shaping multiple systems.

The evolution of multiple-star systems differs from single and even binary stars, as it is a combination of stellar evolution, interactions, and N-body dynamics \citep{2016ComAC...3....6T}. Population synthesis shows that $\sim$70\% of all triple star systems undergo mass transfer at some point in their lifetime \citep{2020A&A...640A..16T} and a small fraction of all triples ($\sim$3\%) interact due to dynamical instability. Such complex evolution in multiples can explain the great eruption of $\eta$~Carina, which occurred in the nineteenth century \citep{etacar2016,etacar2018}, the formation of blue straggler stars \citep{peretsfab}, red novae \citep{KaminskiVMon}, Type-Ia supernovae \citep{maozwdsne, Merle2022}, asymmetry of planetary nebulae \citep{pnebfromtrip}, compact binaries and runaway stars \citep{ToonenTripEdge}, Thorne-\.{Z}ytkow objects \citep{eisnercht}, and possibly a zoo of products hosting sub-dwarf O-type stars \citep{2022MNRAS.517.2111P}. But almost 20-30\% of these systems can have non-interacting components, for example the discovery of a triple WD \citep{WDTriple}.

With several large-scale surveys established and more on the way, we are therefore moving into a new decade of study of stellar multiples. With \plato\ we will be able to study stellar multiples using the following three methodologies.

\subsection{Eclipse timing variations}
\label{sec:ET}

\begin{figure}
    \centering
    \includegraphics[width=0.95\columnwidth]{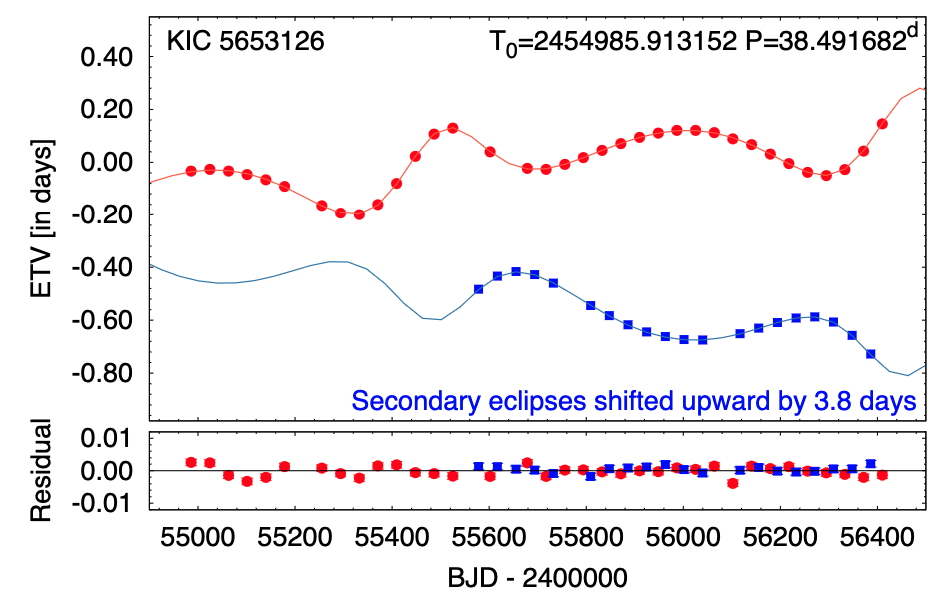} \\
    \includegraphics[width=\columnwidth]{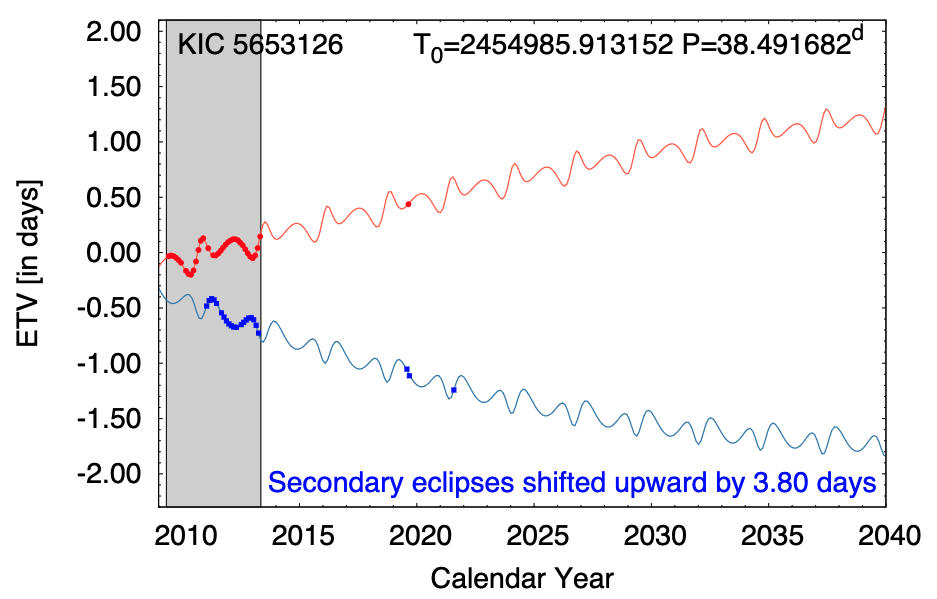}
    \caption{(Top) A zoomed-in view of the ETV signals comprising short-period perturbations. (Bottom) A zoomed-out view of the same target shows long-period and apse-node perturbations on top of other effects. Figures from \citet{Borkovits2022}.}
    \label{fig:dyn_perturbations}
\end{figure}

\citet{Chambliss1992} was the first to use ETVs in EBs to study multiples; now it is one of the first approaches in any photometric survey to look for multiple companions, especially with \kepler\ and \tess. The last two decades have seen a rise in the study of triple systems largely with the help of ETVs.  \kepler, with its precise photometry and comparatively better observing cadence, has been a game-changer. Building upon the work of \cite{Gies2012}, \cite{Rappaport2013} and especially \cite{Conroy2014},  \cite{Borkovits2016} used 5 years of \kepler\ observation to create the first extensive catalogue of \kepler\ triples. \citet{2024A&A...685A..43M} found 125 new hierarchical triples in the \tess\ CVZ. ETVs with space-based photometry have allowed us to measure different dynamical perturbations to simple Keplerian motion in hierarchical multiples. Fig.~\ref{fig:dyn_perturbations} shows short-period, long-period, and apse-node term perturbations that are visible in hierarchical triples \citep{2022Galax..10....9B}. With \kepler\ and \tess\ we have also captured ETV signatures for ZLK cycles \citep{Borkovits2022} and higher-order secular perturbations \citep{2023Univ....9..485B}. \gaia\ DR3 has also contributed to the discovery of triples \citep{Czavalinga2023}. \plato\ can increase the sample of these dynamical systems and also push to identify new kinds of perturbations.

\subsection{2+ eclipses}

\begin{figure}
    \centering
    \includegraphics[width=\columnwidth]{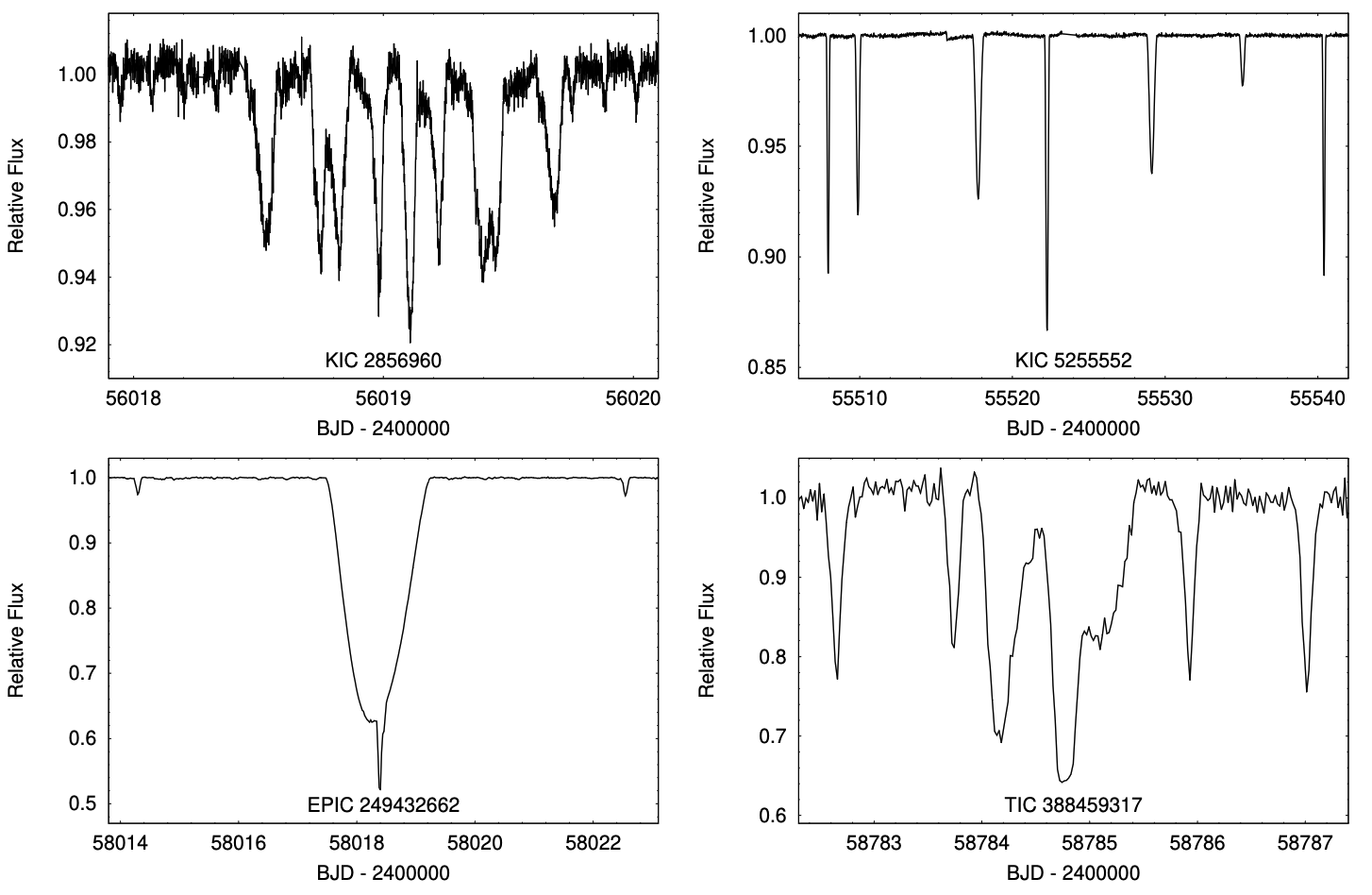}
    \caption{Triply eclipsing systems discovered with \kepler. Figure from \citet{2022Galax..10....9B}.}
    \label{fig:multi_eclipse}
\end{figure}

ETV discoveries also revealed several peculiar morphologies of eclipses in the light curves (Fig.~\ref{fig:multi_eclipse}). Long-term observations using \kepler\ and \tess\ revealed eclipses of more companion(s) along with the EB eclipses in the system \citep{Borkovits2003, Mitnyan2020, Rappaport2022, Rappaport2023, Kostov2024b, 2022A&A...664A..96Z, 2023A&A...675A.113Z, 2024A&A...687A...6Z, 2025MNRAS.539.1015Z, 2025A&A...702A.234Z}. These come primarily in two flavours, namely triply-eclipsing 2+1 triples \citep{2015A&A...584L...8A,Rappaport2022,Rappaport2023} and eclipsing 2+2 quadruples  \citep{Zasche2019, 2023A&A...675A.113Z,2024A&A...687A...6Z,2025A&A...702A.234Z}, both with hierarchical configurations.

More unusual orbital architectures include (2+1)+1 quadruples \citep{2022MNRAS.510.2448H,Borkovits2026}, (2+1)+2 quintuples \citep{Kostov2024b}, and even (2+2)+2 sextuples \citep{Powell2021}, and possibly a ((2+1)+2)+2 septuple \citep{Helminiak_2017,Kemp_2024}. Whilst it is possible to obtain spurious eclipses due to contamination, \plato's continuous observations provide an avenue to constrain orbital periods and confirm the eclipses due to gravitationally bound companions.

\subsection{Eclipse morphology variation}

\begin{figure*}
    \centering
    \includegraphics[width=\textwidth]{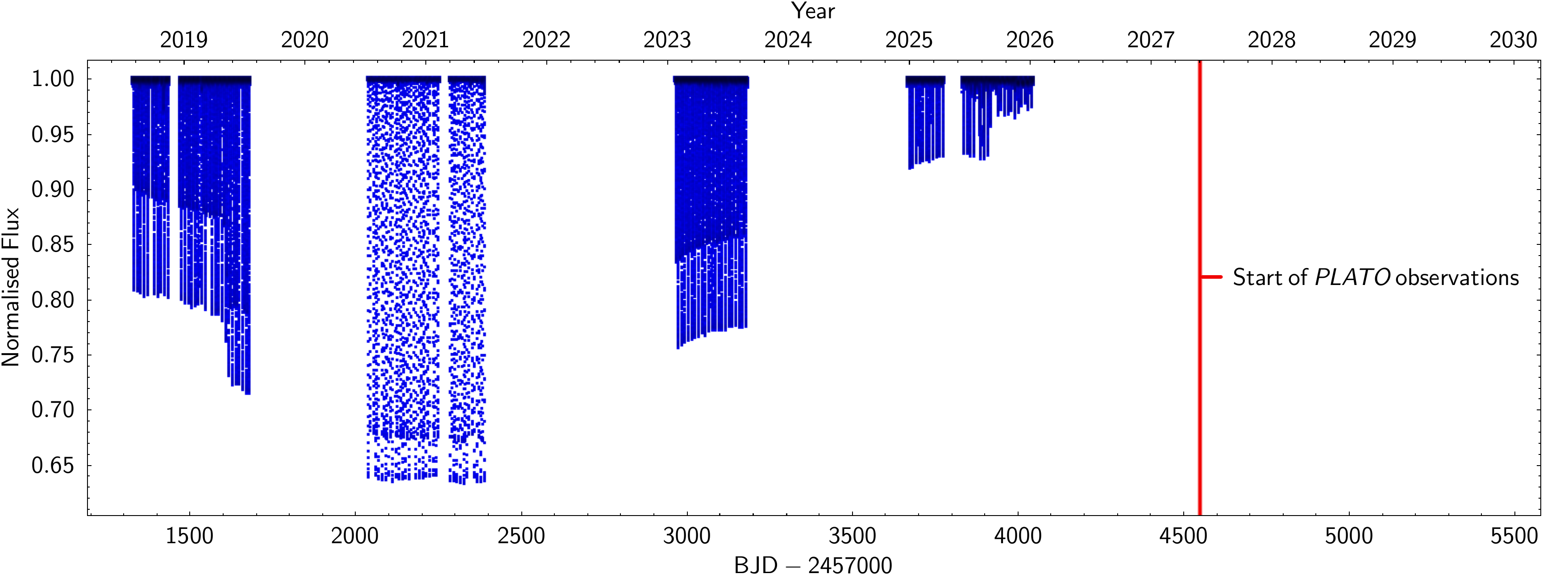}
    \caption{An EDV system with a tertiary orbit of around 300~d observed with 46 sectors of \tess\ observations.}
    \label{fig:edv}
\end{figure*}

The availability of long-term light curves with space-based photometry also reignited interest in EBs that show variations in eclipse depth. Eclipse depth variation (EDV) systems show changes in eclipse depth due to their changing inclination (Fig.~\ref{fig:edv}). This is usually due to the dynamical effects of having a close tertiary. These systems have been found in both \kepler\ \citep{Borkovits2022}  and in \tess\ \citep{Borkovits2020b,2025MNRAS.539.1015Z}. It is important to note that \tess\ observations come with substantial gaps between consecutive visits outside the CVZ, as well as pronounced systematics that often mimic EDVs. This makes EDV measurements from \tess\ quite difficult, and impossible in some cases, which is especially problematic for signals or long period or low amplitude. Here, the long-term monitoring of \plato\ provides a critical advantage and has the potential to dramatically increase the number of known systems with confirmed EDVs.

\section{Binary stars in surveys for transiting planetary systems}
\label{sec:planet}

Surveys for transiting planetary systems operate by defining a sample of stars which are suitable candidates for a transit search. This normally means a sample of F, G and K dwarfs, because such stars form the great majority of the known planet host stars \citep[e.g.][]{2026Univ...12...62S}. This is because their spectra are rich in the absorption lines needed for RV measurements, and their modest size relative to giants means transits are easy to identify due to their large depth and relatively short duration.

Samples of FGK dwarfs for transit surveys are typically not screened for the presence of binary stars, because knowledge of binarity is very incomplete. Binary stars are also of intrinsic scientific interest (as discussed in this work) so may be intentionally retained in, or even added to, target lists. As a result, photometric searches for transiting planets can yield a large number of excellent light curves of binary star systems.

\subsection{Binary stars as false positives in transiting planet searches}

Since the first transit searches for planets, it was realized that a variety of planet-like signals are found, many of which are false alarms from other sources \citep{2003ApJ...593L.125B}. The first type of false alarm is instrumental noise, which can both add to the overall noise budget and mimic transit signals \citep{Pont++06mn}.

The second type is binary stars with grazing eclipses of a similar depth to planetary transits. The eclipse shapes differ but are sufficiently similar to transits to cause confusion in data of low signal-to-noise. These false positives can be distinguished via high-quality light curves or spectroscopic follow-up.

\begin{figure}
\includegraphics[width=\columnwidth]{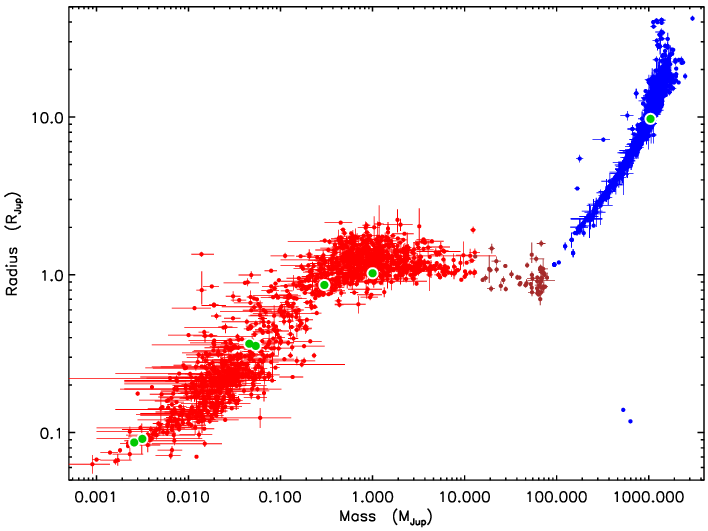}
\caption{\label{fig:m1r1m2r2} Mass-radius diagram showing all known transiting planets (red points) and brown dwarfs (brown points), their host stars (blue points) and the major bodies in the Solar system including the Sun (green circles). Data taken from the Transiting Extrasolar Planet Catalogue \citep[TEPCat; ][]{2026Univ...12...62S} on 2026/07/08.}
\end{figure}

The third type is the transit of a solar-type star by a very-low-mass star companion. These can be indistinguishable from planetary transits because objects of masses from approximately 0.3\,M$_{\rm Jup}$ to 0.2\,M$_\odot$ (i.e.\ giant planets, BDs and late-M dwarfs) can have very similar radii (see Fig.~\ref{fig:m1r1m2r2}). These cannot be differentiated photometrically so must be identified using high-precision RV measurements.

The fourth type is when the light from an EB with deep eclipses is blended with that of a much brighter star, which can dilute the eclipses to depths similar to that of a planetary transit \citep[e.g.][]{Mandushev+05apj}. The EB and the brighter star might compose a gravitationally bound triple system, or they might just happen to lie laterally close in the sky. This type of false positive is of particular importance to telescopes with large pixels, a category that includes \tess, \plato, and ground-based surveys such as SuperWASP \citep{Pollacco+06pasp} and HAT \citep{Bakos+02pasp}. For unbound systems, where lateral distances are usually larger, ground based follow-up photometry with higher spatial resolution has and will be used in their identification \citep{2009A&A...506..343D, deeg2024ground}. Another indicator for such unbound systems are apparent changes in
the position of the photocentre of a target during transit \citep{2010ApJ...713L.103B,2017MNRAS.472..295G, 2026A&A...707A...2G}, with position time-series from \gaia\ being especially promising for that use \citep{2022A&A...667A..14P}.

\subsection{Planets on S-type orbits}

S-type orbits are those where a planet is orbiting one component of a binary star system. These are of interest because the formation and dynamical evolution of these planets may be affected, depending on the orbital separation of the two stars \citep[e.g. ][]{2015pes..book..309T, 2026A&A...708A..37V}. Over 700 such systems are now known \citep{Thebault2025} -- among them, $\gamma$\,Cephei which is arguably the first known extrasolar planet \citep{Campbell++88apj,Hatzes+03apj}.

The characterisation of transiting planets on S-type orbits requires first the identification of the stellar component that is orbited by the planet. The light from the other component acts to decrease the transit depth, causing the planet radius to be underestimated; it also decreases measured RV variations of the host star, causing the planet mass to also be underestimated. \citet{Ciardi+15apj} found that neglect of binarity causes an underestimate of planetary radii by a factor of 1.2 to 1.5 depending on what observations were obtained to search for such companions. High-resolution imaging observations are now standard practice in planet-confirmation studies.

As an example, the WASP-20 system was found to consist of a planet of mass 0.31\,M$_{\rm Jup}$ and radius 1.46\,R$_{\rm Jup}$ orbiting a normal F9\, star \citep{Anderson+15aa}. Subsequent observations using the SPHERE high-resolution imager on the VLT showed that the host star is in fact two stars separated by 0.26$^{\prime\prime}$ and with a flux ratio of 0.46 in the $K$-band \citep{Evans++16apj}. Depending on which star is assumed to host the planet, the planet's mass is 0.40 or 1.00\,M$_{\rm Jup}$ and its radius is 1.38 or 1.69\,R$_{\rm Jup}$ \citep{Bohn+20aa,Me+20aa}.

\subsection{Planets on P-type orbits}

This category is also known as circumbinary planets (CBPs), e.g. planets that orbit both components of a binary. The first transiting CBP system discovered was Kepler-16 \citep{Doyle+11sci} and a total of 14 are known to date. Their orbital periods vary from 50\,d to 1108\,d, and the periods of the inner binary stars are all between 7 and 41\,d \citep{2024arXiv240815307D}.

The light curves of transiting CBP systems are distinctive, and are typically dominated by eclipses from the central binary. Each time the planet passes in front of the central binary, it transits one or both stars in succession. The consecutive transit times, depths, durations as well as their shapes may vary dramatically due to the relative motion of the three components in the system. Dynamical effects may also change the orbital inclination of the planets, causing transits to appear and disappear on timescales of years to decades \citep{2014ApJ...784...14K,2017MNRAS.465.3235M}. In some cases, transiting CBPs (such as in Kepler-16) have also shown significant ETVs caused by dynamical interaction between the binary and the planet, permitting a derivation of the mass of the CBP.

Both the detection of transits and the measure of precise ETVs requires high-precision photometry over long (preferably multi-year) time intervals. \plato\ is well suited to satisfying this requirement, so is expected to discover a significant number of new examples \citep{2014ExA....38..249R}.

The detection of transiting CBPs is being led by the \plato\ Circumbinary Planet Working Group so will not be discussed further here.

\subsection{Circumbinary planets and sub-stellar objects from ETV}

Over the past two decades, the ETV technique has revealed a growing, albeit debated, population of candidate substellar and planetary-mass companions. Almost all of these candidates have been proposed around post-common-envelope binaries (PCEBs) \citep{2025CoSka..55c.301S}. These evolved systems, typically consisting of a hot subdwarf (sdOB) or WD primary and an M-dwarf (dM) secondary, serve as ideal targets because their small total binary masses and short orbital periods maximise the reflex motion amplitude. Furthermore, their steep, sharp V-shaped eclipse profiles enable ultra-precise mid-eclipse timing, resolving subtle, low-amplitude ETV signals across multi-decadal baselines \citep{2023BSRSL..9211197B}.

Applying this strategy has yielded numerous candidate systems across diverse evolved stages, including sdOB+dM systems like HW~Vir \citep{2009AJ....137.3181L, 2021A&A...648A..85E}, Kepler-451 \citep{2015A&A...577A.146B, 2022MNRAS.511.5207E}, and DD~CrB \citep{2021A&A...647A..65W, 2026MNRAS.547ag290B}; PCEBs like NN~Ser \citep{2010A&A...521L..60B} and DE CVn \citep{2018ApJ...868...53H}; and active cataclysmic variables like QS~Vir \citep{2010MNRAS.401L..34Q}, HU~Aqr \citep{2011MNRAS.414L..16Q}, and GK~Vir \citep{2020MNRAS.497.4022A}.

The physical origin of these circumbinary objects remains a central question in post-MS planetary evolution, framed primarily by two competing formation pathways: first-generation (FG) survival of primordial MS planets through common-envelope evolution, and second-generation (SG) formation within a post-common-envelope fallback disc \citep{2013A&A...549A..95Z, 2014MNRAS.444.1698B, 2023A&A...675A.156C, 2023A&A...675A.184L}.

Cross-validating the candidates via other classical detection techniques remains intrinsically challenging: the geometric transit probability is negligible given the wide orbital separations ($a > 1\text{au}$) coupled with the tiny radii of the compact binary components, while RV confirmation is hampered by the extreme contrast between the weak planet-induced RV reflex motion ($\sim \text{m s}^{-1}$) and the massive binary orbital motion ($\sim 100\text{ km s}^{-1}$), as well as the lack of sharp, unbroadened metallic lines in the high-temperature atmospheres of the dominating hot subdwarf or WD primaries. Furthermore, direct imaging attempts, most notably high-contrast VLT/SPHERE observations of the prototype PCEB V471 Tau \citep{2015ApJ...800L..24H}, which ruled out the predicted BD and severely challenged the ETV-derived model, underscore the difficulty of imaging aged, low-luminosity circumbinary companions. Consequently, space-based astrometry from \gaia\ currently offers the most promising avenue for independent cross-validation, already providing valuable supporting evidence for wide-orbit BD candidates in HW~Vir \citep{2023MNRAS.526.2241B}. Looking ahead, astrometric SNR simulations by \citet{2026MNRAS.547ag450B} show that \gaia\ DR4 and DR5 epoch astrometry will possess the sensitivity to evaluate photocentric anomalies in PCEBs, offering the potential to independently test or constrain up to half of the candidate systems in the ETV literature.

Disentangling true gravitational Light Travel Time Effect (LiTE) signals from competing astrophysical phenomena, such as donor-star magnetic activity cycles \citep{1992ApJ...385..621A, 2020MNRAS.491.1820L, 2026arXiv260427609N}, apsidal motion \citep{2026arXiv260427609N}, episodic mass transfer in cataclysmic variables, or intrinsic eclipse profile asymmetries, remains a major challenge. Beyond single-companion LiTE modelling, proposed multi-planet architectures face severe dynamical constraints, as purely Keplerian fits ignore mutual gravitational interactions. While Keplerian LiTE is the standard tool, strong $N$-body interactions can directly drive non-Keplerian timing perturbations, as demonstrated by the MS G+K binary KIC 5095269, the only unevolved system with an ETV-based planetary body, where gravitational forces from a transiting CBP directly perturb the binary's osculating orbital elements \citep{2017MNRAS.468.2932G}. Full Newtonian $N$-body numerical integrations and chaos indicators are therefore strictly necessary to evaluate long-term orbital stability. As demonstrated in multi-companion interpretations of HU~Aqr \citep{2012MNRAS.425..930G, 2012MNRAS.420.3609H}, V1828 Aql / NSVS 14256825 \citep{2021A&A...647A..65W, 2024A&A...691A.115Z}, and NY Vir \citep{2023MNRAS.525.6050E}, formally best-fitting multi-coplanar Keplerian solutions frequently collapse into chaotic trajectories or lead to planet ejection within short timescales.

\subsection{Wide binary stars as probes for star-planet interactions}

Exoplanets in close orbits can be thought of as binary stars with a very unequal mass ratio; they are expected to interact with their host stars in ways similar to stellar binaries, but at a much weaker level \citep{2000ApJ...533L.151C}. Tidal star-planet interactions are expected to cause an angular momentum exchange between the stellar spin and the planetary orbit, and may lead to stellar spin-up for massive planets in short orbits \citep{2007ApJ...661.1180O, 2008ApJ...687.1339K, 2009MNRAS.396.1789P, 2012MNRAS.422.3151H, 2016AJ....152..127P}. Magnetic interactions are thought to cause elevated stellar magnetic activity, for example through persistent hot spots in the outer stellar atmosphere or through episodic flaring triggered by the close-in planet \citep{2005ApJ...622.1075S, 2008ApJ...676..628S, 2014ApJ...795...86S, 2019NatAs...3.1128C, 2022MNRAS.513.4579I, 2024MNRAS.527.3395I}. All these phenomena have in common that they can look like the rotation and magnetic activity characteristics of a younger host star (i.e.\ with faster rotation and higher activity).

Since many exoplanet host stars are not bright enough to determine their ages from asteroseismology, and gyrochronology does not yield reliable ages if used for stars whose rotation has been influenced by the planet, distinguishing star-planet interactions from stellar youth can be difficult. In cases where there is episodic activity enhancement, this can be traced by probing for variations synchronised with the planetary orbit instead of the stellar rotation period, as has been recently achieved for planet-triggered flares in the HIP~67522 system \citep{2025Natur.643..645I}. However, for tidal interaction leading to planet-induced stellar spin-up, the expected effect is an overall increase in stellar rotation and activity, which is not obviously distinguishable from regular stellar behaviour for a younger, faster-rotating star.

Wide stellar binaries can differentiate between stellar youth and planet-induced fast stellar rotation. In systems where there are two cool stars sufficiently separated to not have influenced each other's angular momentum evolution over time, both stars independently follow the spin-down prescribed by gyrochronology; this has recently been probed directly for wide binary stars which agree in spin-down with the results from open stellar clusters \citep{2023A&A...675A.180G}. If one of the stars hosts an exoplanet in a close orbit that influences the star via tidal star-planet interaction, it does not follow the standard spin-down behaviour; therefore, age estimates from gyrochronology and magnetic activity measurements in chromospheric and coronal emission as well as flaring behaviour will be inconsistent for the two stellar components in the wide binary system. This has been probed for small stellar samples with respect to coronal activity, which indeed shows stronger disagreements within wide binary systems where the exoplanet is expected to interact with its host star more strongly \citep{2014A&A...565L...1P, 2022MNRAS.513.4380I}. With \plato, the rotational periods of stars in such systems can be determined and compared against each other with respect to gyrochronological expectations. In addition, asteroseismic age estimates from \plato\ data can provide an additional aspect to study abnormal rotational behaviour of stars with close-in planets.


\section{Automation of analysis methods}

A large number of codes are now available for modelling binary star systems, with a wide variety of sophistication. These range from simple codes that represent stars as spheres, such as {\sc jktebop} \citep{Me13aa,Me23obs2} and {\sc occultquad} \citep{MandelAgol02apj}, through biaxial spheroids, such as {\sc wink} \citep{Wood73pasp} and {\sc ellc} \citep{Maxted16aa}, to codes that implement Roche geometry, such as the Wilson-Devinney code \citep{WilsonDevinney71apj,Wilson79apj}, {\sc phoebe} \citep{PrsaZwitter05apj} and {\sc phoebe2} \citep{Prsa+16apjs}, and {\sc fotel} \citep{Hadrava04pasicz}. There are many more: too many to be listed here. Maintenance and improvement of these codes is important but not widely discussed.

Of more direct relevance is the subject of how to operate these codes in an automated way, given the current profusion of binary-star light curves from space telescopes such as \kepler, \tess\ and \plato. Standard operating procedures usually include manual steps such as obtaining and calibrating the light curves to be fitted, specifying initial parameters from which a fit can be performed, and including spectroscopic data. This is straightforward for individual targets, but becomes a bottleneck in studies of tens or even hundreds of such systems.

Many of the manual operations can in principle be automated either because they are standardisable (e.g.\ download and calibration of light curves from specific telescopes) or through the use of machine learning. \citet{Kounkel+26aj} trained a neural network to estimate the masses and radii of of DEBs from light and RV curves, obtaining precisions of 20\% in these quantities. \citet{OverallMe25rasti} presented a convolutional neural network that can estimate starting parameters with which to perform a full model fit to a light curve, thus bypassing the usual manual input. The {\sc ebop\_maven} pipeline can download \tess\ light curves, convert them into a more usable form, predict input parameters, and run {\sc jktebop} fits. The pipeline is fully automated and thus highly scalable, and development continues.

Similar work has been performed for other types of binary systems. \citet{Xiong+24apjs} have presented a machine-learning pipeline for predicting the properties of semi-detached eclipsing binaries calibrated on light curves from the {\sc phoebe} model. \citet{Wang+24apjs} and \citet{Li++25apjs} have presented a similar model designed for contact binaries. \citet{Ulas26pasp} designed a pipeline to both determine the morphological type of a binary system and estimate its physical parameters. The detection of pulsations in EB light curves has been automated by \citet{IJspeert2021} and \citet{Ulas++25aa}.

\citet{2025ApJS..277....1W} have taken a different approach by training a neural network to emulate full light curve model calculations from {\sc phoebe}. The intention here is that {\sc phoebe} is used to obtain the best model to the data, but the neural network is then used in the subsequent error analysis. Uncertainties are typically obtained via the MCMC approach, which requires evaluation of a model light curve thousands to millions of times: \citet{2025ApJS..277....1W} achieved a speed increase of four orders of magnitude in this step.


\section{Evolved binary systems}
\label{sec:evolvedbinaries}

This section is intended to discuss binary systems which have evolved through case~C mass transfer: an epoch of fast\footnote{fast for astronomical timescales, anyway} mass transfer and mass loss from the primary star as it ascends the red giant branch. This leads to a common-envelope phase, which ends with a PCEB comprising the core of the primary star and its relatively unaffected companion.

The core is a degenerate object and can be a WD, NS or BH depending on the initial masses and orbital period of the system. Such objects evolve to make cataclysmic variables (CVs), X-ray binaries, millisecond pulsars, and even gamma-ray bursts. A second common-envelope phase may occur when the original secondary star experiences RLOF, leading to double-WD binaries (including AM~CVn systems), double NSs (including pulsars) and double BHs (some of which are the progenitors of gravitational-wave event).

\subsection{Post-common envelope binaries}

PCEBs comprise compact binary systems that have emerged from a common-envelope phase. In this section, we focus on detached PCEBs consisting of a WD and a MS or BD companion. Interacting systems, including accreting WD binaries as well as NS and BH systems, are discussed in the following subsections. Thus the term PCEB refers specifically to close but detached WD-MS binaries and WD-BD binaries.

The progenitors of PCEBs are MS binaries with orbital separations sufficiently small ($\lesssim$10\,au; \citep{farihi10}) for the initially more massive star to fill its Roche lobe when evolving off the MS and ascending the giant branch. In most cases, this mass transfer is dynamically unstable, leading to the onset of a common-envelope phase \citep{Santos-Garcia2025}. During this phase, the core of the giant donor and the companion orbit within a shared envelope composed of material that is not accreted by the companion. Frictional interaction between the embedded binary and the envelope leads to a rapid loss of orbital energy and angular momentum, causing a dramatic shrinkage of the orbital separation \citep{webbink2008common}. If sufficient energy is deposited into the envelope, it is ejected, leaving behind a close binary composed of the exposed core of the giant, now a WD, and the MS/BD companion.

PCEBs are the immediate outcome of common-envelope evolution and therefore provide one a direct observational window into this short-lived and poorly understood phase of binary evolution. Despite its central role in the formation of a wide range of compact binaries, including CVs, double WDs, and progenitors of Type Ia supernovae, the physics of the common-envelope phase remain uncertain. In particular, the efficiency with which orbital energy and angular momentum are transferred to and unbind the envelope is still poorly constrained, and current prescriptions rely on simplified parameterisations \citep{Zorotovic2010, Toonen+Nelemans13, Santos-Garcia2025}.

The observed population of PCEBs offers constraints on these processes, both at the population level \citep{Camacho2014, Cojocaru2017} and through detailed studies of individual systems  \citep{Torres2025}. Their orbital period distribution, component masses, and separations encode information about the outcome of the envelope ejection phase. Eclipsing PCEBs are especially valuable, as they enable precise and model-independent measurements of stellar masses and radii, providing as well stringent tests of mass-radius relations for WDs and low-mass MS stars \citep{Parsons2017, Parsons2018}, as well as rare objects such as sub-dwarfs \citep{Rebassa2019} and BDs \citep{Parsons2025}. In addition, irradiation (reflection) effects and ellipsoidal modulation in non-eclipsing systems allow the determination of orbital periods and system geometries across a broader range of inclinations \citep{Rebassa2008, Rebassa2019}. Pulsating WDs in PCEBs also hold the potential to provide an independent probe of the internal structure of the remnant \citep{Pyrzas2015}.

By combining these complementary observables, PCEBs are of high value for testing both the immediate outcome of the common-envelope phase and the subsequent evolution driven by AML mechanisms such as magnetic braking and gravitational wave radiation. In this context, \plato\ will provide a significant step forward in the time-domain characterisation of detached PCEBs. Although the number of systems within the LOPS2 field and the fraction exhibiting detectable photometric variability remain uncertain, the mission's impact will be driven by the quality, cadence, and duration of its light curves. \plato\ will deliver long-baseline, high-precision, and high-cadence photometry. For eclipsing PCEBs, this implies ETV measurements with unprecedented precision and temporal coverage. This will allow detailed investigations of orbital period variations, providing a powerful probe of tertiary companions \citep{Yates2026MNRAS.547ag358Y}.

Beyond EBs, \plato's photometric precision will make it possible to detect and characterise low-amplitude variability in non-eclipsing PCEBs, including irradiation effects, ellipsoidal modulation, rotational variability of the cool companion and pulsations of the WD primary. Such signals are often below the detection limits of current ground-based surveys such as the Zwicky Transient Facility. As a result, \plato\ will help mitigate observational biases that currently favour strongly variable systems.

Compared to \tess, whose observing strategy prioritises all-sky coverage, with most fields observed for only about one month, \plato's long and continuous monitoring will be well suited to detecting changes in light curve morphology and orbital properties. While \kepler\ has demonstrated the power of space-based photometry for compact binaries, its limited sky coverage and target sample limited the number and diversity of PCEBs that could be studied. \plato\ will extend this approach to a new population of brighter systems, facilitating high-quality ground-based follow-up observations.

Finally, \plato\ will be highly complementary to both wide-field surveys and targeted high-speed photometry. Candidate PCEBs identified through astrometric and photometric surveys such as \gaia\ \citep{Rebassa2025} can be monitored with \plato\ to obtain precise time-domain characterisation, while detailed eclipse modelling and atmospheric studies can be performed with instruments such as HiPERCAM. Even if limited in number, the resulting sample of well-characterised detached PCEBs will provide benchmark systems for constraining common-envelope evolution, calibrating AML prescriptions, testing mass-radius relations and linking the detached population to their future evolution toward interacting binaries.

\subsection{Hot subdwarfs}\label{sec:hot_sd}

Hot subdwarf O- and B-type stars (sdO/B) represent an interesting evolutionary group of compact objects, which are found in the HR diagram in between the MS and the WDs at temperatures from 20\,000~K to 65\,000~K. Most of them (the sdBs) are core-helium-burning objects that occupy the extreme blue end of the horizontal branch (EHB). The hotter, much less frequent, sdO stars are often found close to the helium MS or have already evolved to helium-shell burning.

\begin{figure*}
    \centering
   \includegraphics[width=\linewidth]{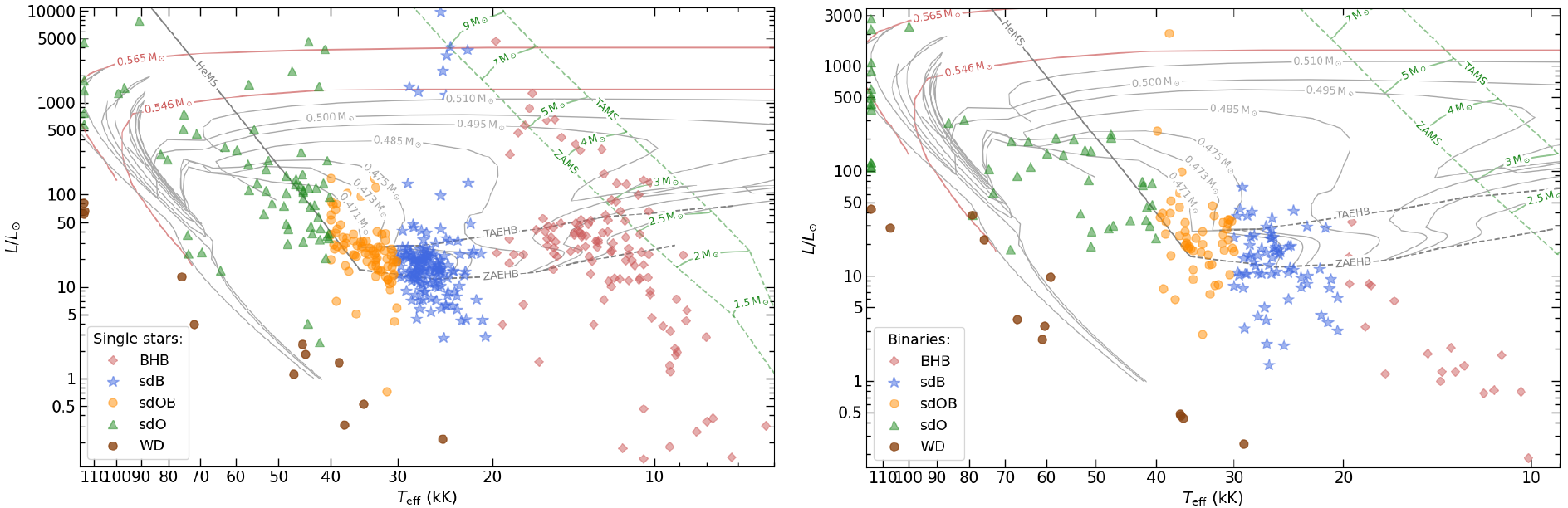}
    \caption{HR diagram of the hot subdwarfs and blue horizontal stars in the LOPS2 field. Binaries are composite binaries, where the companion is detected in the spectral energy distribution.}
    \label{sdb_plato}
\end{figure*}

\begin{figure}
    \centering
    \includegraphics[width=\linewidth]{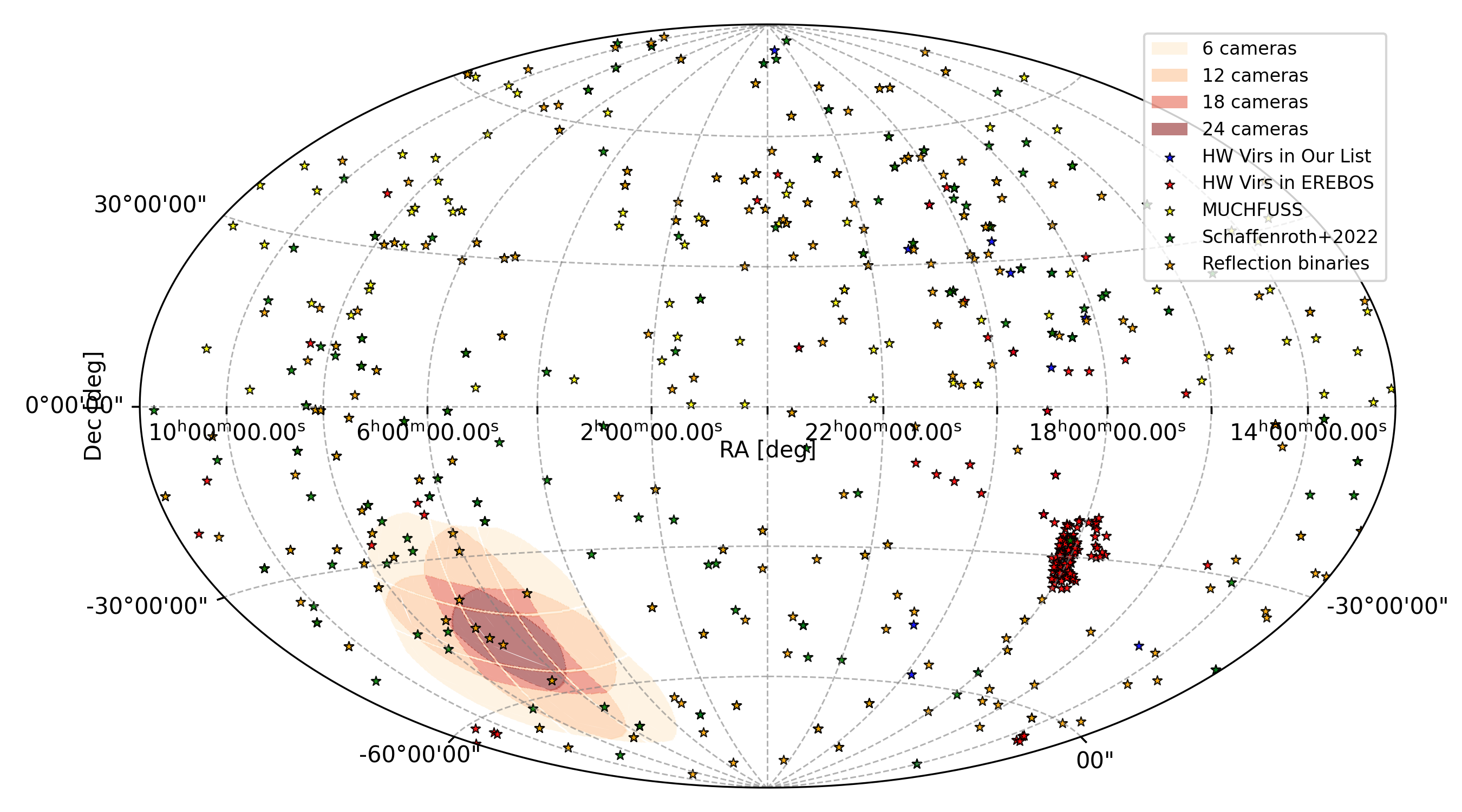}
    \caption{Distribution of the eclipsing and non-eclipsing reflection effect binaries with hot subdwarf stars on the sky and in comparison to the LOPS2 field.}
    \label{hwvir_plato}
\end{figure}

Unlike typical horizontal branch stars, these objects have been stripped of nearly their entire hydrogen envelope near the tip of the red giant branch, retaining only a small fraction of their total mass in the envelope, which prevents them from ascending the asymptotic giant branch and instead directs them toward the WD cooling tracks \citep{2009ARA&A..47..211H, 2016PASP..128h2001H}. While single-star scenarios exist, the consensus has shifted towards binary interaction as the primary formation mechanism involving three distinct channels: stable RLOF, which typically produces wide binaries with periods between 500 to 1500~d with FGK-type MS companions; common-envelope evolution, leading to short-period systems from less than one hour to 30~d with WD or low-mass M dwarf or BD companions; and the merger of two helium WDs. Even in the case of mergers, which result in single hot subdwarfs, binary evolution is the necessary precursor \citep{2002MNRAS.336..449H, 2003MNRAS.341..669H}. Therefore, hot subdwarf stars are ideal objects for studying low- and intermediate-mass binary evolution and interactions. By characterising multiple systems with hot subdwarf primaries, we can help the efforts towards calibrating the poorly constrained parameters of binary evolution, such as the critical mass ratio for stable and unstable mass transfer, the conservativity of mass transfer, as well as mass-transfer efficiency and AML, which are fundamental to our understanding of stellar populations across the Galaxy.

Building on their complex formation history, the variability observed in hot subdwarf binaries serves as a powerful diagnostic tool for probing both their internal physics and their orbital architectures. In close systems, photometric variability is often dominated by extrinsic effects, such as the reflection effect (Section~\ref{sec:reflectioneffect}), eclipses, and/or ellipsoidal variations (Section~\ref{sec:ellipsoidaleffect}) \citep{2015A&A...576A..44K, 2022A&A...666A.182S, 2023A&A...673A..90S}. The analysis of these variations allows us to constrain the radii, masses, and orbital separation of the hot subdwarf and its companion, which are the most important parameters for distinguishing between different formation channels. Moreover, the analysis of the \tess\ light curves has shown that the light curves of the longer-period binaries often show low-amplitude rotational signals by stellar spots on the FGK-type companions \citep{2020A&A...642A.180P} with periods of typically a few days. In these composite binaries, the companion can be detected in the spectral energy distribution and/or the optical spectrum. The variations can be used to determine the rotation periods of the companions and they carry signatures of a past mass-transfer episode.

Furthermore, a significant subset of sdB stars exhibit intrinsic pulsations, categorised into short-period p-modes (V361 Hya type) with periods of a few minutes and long-period g-modes (V1093 Her type) with periods of a few hours. They are driven by the $\kappa$-mechanism associated with an iron-group opacity bump \citep{1997ApJ...483L.123C, 2003ApJ...597..518F}. More than 75\% of the long-period hot subdwarf binaries show variations, and we expect more than 100 long-period subdwarf binaries showing variations in the LOPS2 field. Studies of \kepler\ light curves have also shown that g-mode pulsations are very common, and close to 100\% of the hot subdwarfs in the instability strip show such pulsations; p-mode pulsations are only seen in 10\% of the hot subdwarfs \citep{2010MNRAS.409.1470O}. These pulsations offer a unique window for asteroseismology, allowing us to determine fundamental parameters such as core mass, envelope thickness, and internal rotation rates with high precision \citep{2021FrASS...8...19L,2018OAst...27..157R,2019A&A...632A..90C,2021A&A...651A.121U, 2024A&A...684A.118U}. By monitoring these variations, we can distinguish between the different binary formation channels, as the pulsational properties and tidal signatures are intrinsically linked to the star's previous mass-loss history and the nature of its companion \citep{2012A&A...544A...1T, 2014A&A...570A.129T}. Moreover, through these pulsations, we can investigate how the core structure of hot subdwarf stars compares with those of core-helium-burning red giants following standard single-star evolution \citep{ghasemi25,cunha25,mosser26}, revealing the detailed structural effects of their non-standard evolutionary pathways.

\plato\ will provide a transformative opportunity to study these systems; its high-precision photometry and long-duration monitoring will enable us to detect very low-amplitude signals, obtain high-S/N light curves, and derive accurate periods.  In total, there are approximately 400 hot subdwarfs with magnitudes below 17 mag in the LOPS2 field. Several studies have shown that about one third of hot subdwarfs have short periods, one third have long periods, and the remainder show no evidence of a companion.
The analysis of \tess\ light curves of hot subdwarf candidates \citep{2022A&A...666A.182S, 2023A&A...673A..90S,2020A&A...642A.180P} has shown that all reflection-effect systems ($\sim10\%$ of all hot subdwarfs) above an inclination of $10-20^\circ$ can be detected in space-based light curves. The ellipsoidal deformation has a small amplitude of significantly less than 1\% to a few percent in the strongest cases. In about 10\% of the hot subdwarfs with WD companions (about 20\% of all hot subdwarfs) it could be observed with \tess. There are already 33 known short-period systems with low-mass companions \citep{2018A&A...614A..77S, 2019A&A...630A..80S, 2022A&A...666A.182S, 2023A&A...673A..90S} in the LOPS2 field, 21 of which are EBs and 12 are non-eclipsing reflection systems (for which we can also constrain the parameters with space-based light curves). In total, we would expect to find about 40 systems. Additionally, we expect at least 20 ellipsoidal systems. At least one of these should be a type Ia supernova progenitor, given their estimated space density \citep[$0.22\pm0.13$~kpc$^{-3}$,][]{Pelisoli2021}, \plato's FOV, and the fact that hot subdwarfs should be detected out to $\approx 3$~kpc. With only a handful such systems known, any addition to the sample is valuable.


\subsection{Cataclysmic variables}

CVs are interacting binaries in which a WD accretes material via RLOF from a near-MS donor star \citep{Warner1995cvs..book.....W}. Systems are thought to emerge from a common-envelope phase, after which the detached WD-MS binary loses angular momentum until the secondary fills its Roche lobe and mass transfer begins \citep{Paczynski1976IAUS...73...75P, Zorotovic2011A&A...536L...3Z, Knigge2011ApJS..194...28K, Kalomeni2016ApJ...833...83K}. Once semi-detached, the evolution is regulated mainly by magnetic braking above the $\sim$2--3\,h orbital-period gap and by gravitational radiation below it, driving the binary toward the period minimum near $\sim$80\,min and beyond as a period-bounce system \citep{Gansicke+09mn, Knigge2011ApJS..194...28K}. CVs are numerous Galactic compact binaries: a significant fraction lie within the local volume accessible to \gaia-based samples \citep[e.g.][]{Pala2020MNRAS.494.3799P}, and their discs peak in the optical to near-IR, making them bright, accessible benchmarks for accretion theory and an important class for any wide-field optical mission, including as candidate sources for the Galactic gravitational-wave foreground.

Although the general evolutionary picture of CVs is now reasonably well established, several key aspects of their long-term evolution remain uncertain. The efficiency of AML, the origin of the orbital-period gap, the location of the observed period minimum, and the response of donor stars to prolonged mass loss continue to be among the principal unresolved problems of compact binary evolution \citep{Rappaport1983, Patterson1984, Knigge2006, Knigge2011ApJS..194...28K}. These uncertainties are closely linked to the secular evolution of the donor star and ultimately determine the mass-transfer rate, orbital evolution and the evolutionary pathways followed by CVs. Recent studies based on homogeneous \gaia\ samples have reinforced this picture by showing that important properties of the observed Galactic CV population, including the space density, the fraction of period-bounce systems and the WD mass distribution, remain difficult to reconcile with current evolutionary models \citep{Pala2020MNRAS.494.3799P}. Together with the growing evidence for multiple evolutionary channels leading to classical CVs, evolved-donor systems and AM~CVn binaries \citep{Kalomeni2016ApJ...833...83K}, these results highlight the need for new observational constraints capable of directly testing the secular evolution of interacting compact binaries.

\plato\ will provide an important step towards addressing these questions by combining uninterrupted long-term monitoring with homogeneous, high-precision photometry of large samples of CVs. Such observations will make it possible to investigate orbital-period changes, ETVs, donor-star variability, accretion-state transitions and other forms of long-term photometric variability within a single observational framework, bridging the gap between short-timescale accretion phenomena and secular binary evolution. Rather than simply enlarging the known sample of CVs, \plato\ will establish an homogeneous photometric benchmark against which evolutionary models can be tested. In combination with \gaia\ astrometry and dedicated spectroscopic follow-up, these observations will place new constraints on donor-star evolution, AML, mass-transfer processes and the evolutionary links between PCEBs, CVs and their descendants \citep{Knigge2011ApJS..194...28K,Kalomeni2016ApJ...833...83K,Pala2020MNRAS.494.3799P}.

\begin{figure}
   \includegraphics[width=\columnwidth]{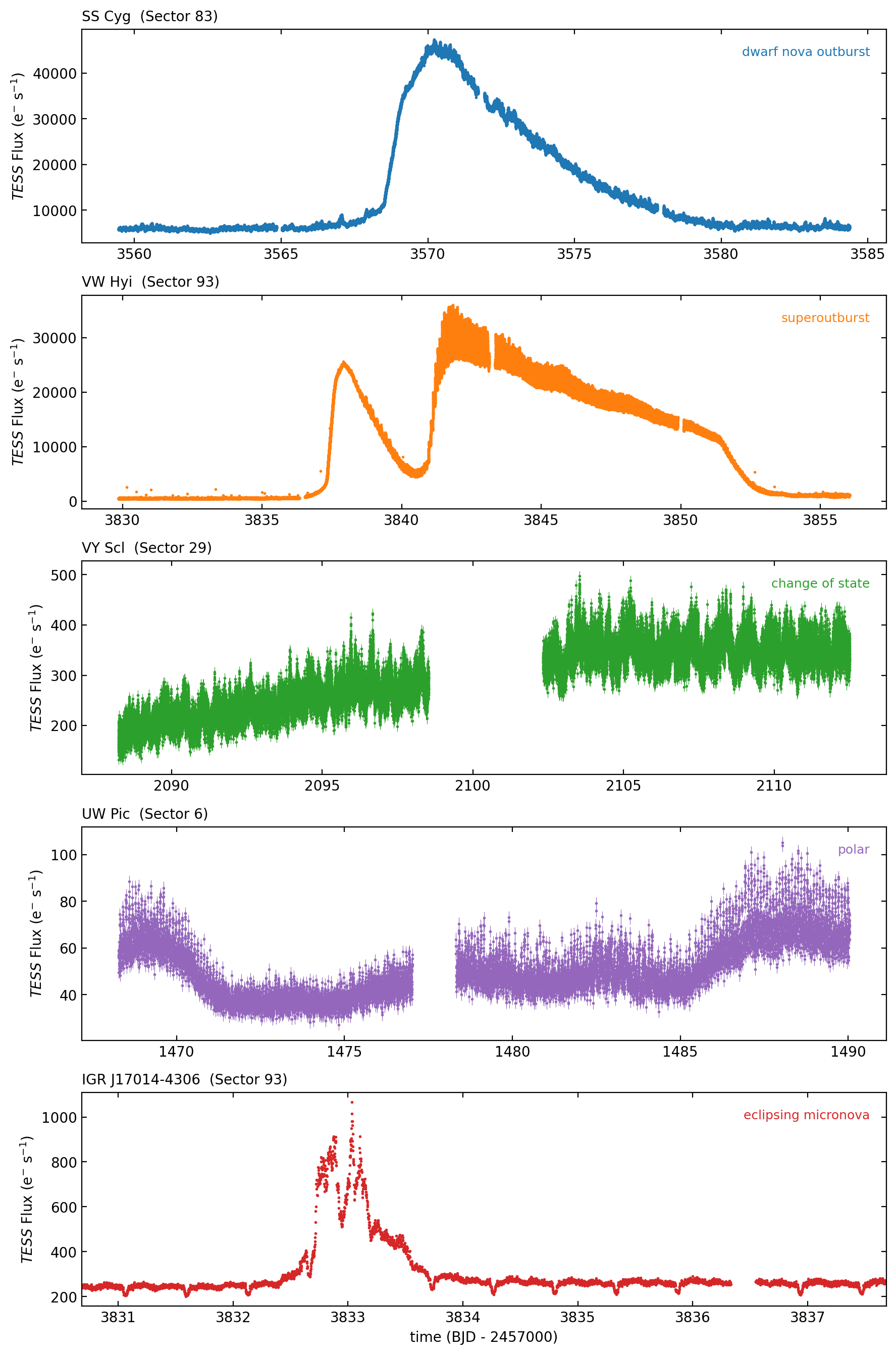}
    \caption{Examples of several CVs as observed by \tess\ showcasing the wide variety of variability and phenomenology observable by \plato. As appearing in the panels from top to bottom are: a dwarf nova outburst in SS Cyg as observed in Sector 83, A dwarf nova superoutburst in VW~Hyi as reported in \citep{Ogunwale2026ApJ..1000..209O}, the novalike VY~Scl ascending from one of its recent low states as seen in Sector 29, the variability of the polar UW~Pic as reported in \citep{Duffy2022MNRAS.516.3144D} and the eclipsing intermediate polar IGR J17014-4306 undergoing a micronova burst \citep{Oliveira2026arXiv260606305O} in Sector 93.}
    \label{cvs_tess_example}
\end{figure}

CVs display behaviour on timescales from seconds (flickering, spin and beat signals, quasi-periodic oscillations) to days and weeks (outbursts, superhumps) and years (state changes, secular period evolution), spanning both non-magnetic, disc-fed systems and magnetic intermediate polars and polars, in which the WD field truncates or entirely suppresses the disc. This breadth is well matched to \plato's 25\,s cadence and its long, uninterrupted multi-year baseline. \tess\ has already demonstrated the value of short-cadence space photometry for CVs, validating and refining orbital, spin and superhump periods \citep{Bruch2022MNRAS.514.4718B,Dag2026MNRAS.548ag514D}, with examples of CV light curves as observed by \tess\ shown in Fig.~\ref{cvs_tess_example}. However, its sector-length coverage limits sensitivity to variability evolving over many weeks to years. \plato\ will extend this legacy from period discovery and phenomenological classification toward long-term, physically interpretable studies of accretion physics, magnetic geometry and binary evolution.

A central science case is the power spectral density (PSD) of broad-band accretion variability. CVs display aperiodic flickering from propagating accretion-rate fluctuations \citep{Lyubarskii1997MNRAS.292..679L,Arevalo2006MNRAS.367..801A,Scaringi2014MNRAS.438.1233S,Veresvarska2023MNRAS.518.5576V}, whose PSD is predicted to show two characteristic break frequencies tied to the inner and outer disc edges. This links directly to the broader question of whether accretion variability is universal across accreting systems, from young stellar objects to X-ray binaries and AGN. The high-frequency inner-disc break has been studied extensively \citep{McHardy2006Natur.444..730M,Kording2007MNRAS.380..301K,Scaringi2015SciA....1E0686S,Dobrotka2025ApJ...993...34D}, but the low-frequency outer-disc break has been detected only once, in the AM~CVn system SDSS J1908+3940 with \kepler\ \citep{Veresvarska2023MNRAS.518.5576V}, at $\sim10^{-7}$\,Hz for standard CVs, below the reach of any previous continuous mission. \plato's two-year baseline reaches $\gtrsim10^{-8}$\,Hz, directly overlapping this predicted break for the first time; \texttt{PlatoSim} simulations \citep{Jannsen2024A&A...681A..18J} confirm it is recoverable for CVs brighter than $\sim$17\,mag in \gaia\ $G$. Combining \plato's cadence and baseline will therefore deliver the full PSD shape for a large CV sample, providing the most comprehensive test of the propagating-fluctuations model to date and constraining $\alpha(H/R)^2$ at the outer disc boundary for the first time in normal CVs.

Beyond the PSD shape itself, simultaneous multi-band photometry offers an independent and largely unexplored probe of disc structure through Fourier phase and time lags between bands, since different wavelengths trace emission from different disc radii. X-ray/UV lags of order 100--200\,s have been measured in AWDs \citep{Balman2012A&A...546A.112B}, and short, high-frequency optical lags between bluer and redder bands have been measured from the ground in novalikes on time-scales of a few seconds \citep{Scaringi2013MNRAS.431.2535S}, too short to be explained by simple reprocessing \citep{Aranzana2018MNRAS.481.2140A} and instead pointing to the intrinsic inward propagation of accretion-rate fluctuations through the disc. The propagating fluctuations model further predicts a reversal in the sign of this lag at low frequencies, encoding a characteristic disc size, by analogy with established X-ray/UV lag behaviour in X-ray binaries and AGN \citep{DeMarco2013MNRAS.436.3782D}; this reversal has never been probed in the optical for an AWD, as existing ground- and space-based light curves do not reach sufficiently low frequencies with the necessary multi-band coverage. \plato\ offers two complementary routes to this measurement: its normal cameras can provide long-baseline photometry which can be used to coordinate simultaneous multi-band campaigns, while selected bright novalikes may also be amenable to dedicated fast-camera monitoring with distinct blue- and red-sensitive channels at sub-minute cadence. A two-year, uninterrupted, two-colour light curve would extend lag measurements to frequencies orders of magnitude below those currently accessible, enabling a search for the predicted lag reversal and a direct, wavelength-resolved test of how disc viscosity and scale height vary with radius.

Most CV discs are transient, cycling between quiescence and outburst as described by the disc instability model (DIM; \citet{Hameury2020AdSpR..66.1004H}), though simplified treatments of the quiescent disc leave open questions about inner-disc truncation \citep{Paice2024MNRAS.531L..82P, Veresvarska2024MNRAS.534.3087V} and mass-transfer bursts \citep{Tampo2026MNRAS.545f1964T}. Beyond classical dwarf-nova and WZ~Sge-type outbursts, space photometry has revealed short-duration (less than a day) phenomena such as magnetically gated accretion events \citep{Scaringi2017Natur.552..210S} and micronovae \citep{Scaringi2022Natur.604..447S, Scaringi2022MNRAS.514L..11S, Ilkiewicz2024ApJ...962L..34I}, rare thermonuclear bursts confined to the magnetic accretion column, analogous to Type~I X-ray bursts, with poorly understood triggers, which are easily missed without continuous, high-cadence monitoring \citep{Mendelsohn2026MNRAS.549ag822M}. Since these cycles span weeks to years, \plato's two-year baseline is well matched to a comprehensive census of both classical and newly discovered transient behaviour, including a sensitive search for micronovae in non-magnetic systems, which would challenge the current model. The same long, dense coverage is well suited to tracking accretion-state transitions in polars and intermediate polars, thought to be driven by magnetic activity cycles on the donor \citep{Kafka2005AJ....130..742K} on timescales of $\sim$100 to several hundred days \citep{Hessman2000A&A...361..952H}, and similar high/low-state behaviour in novalike variables, enabling a direct comparison of state-change behaviour across magnetic and non-magnetic CVs. Recent multiwavelength studies of polars in different accretion states, including AN~UMa, illustrate how long-term optical monitoring and high-energy diagnostics can be combined to constrain the structure, visibility and luminosity-dependent behaviour of magnetically channelled accretion regions \citep{ok+25}.\plato's continuous coverage of eclipsing CVs will further allow orbital period changes to be tracked with high precision via ETVs, providing key input for testing magnetic-braking prescriptions, which recent results suggest may be inadequate \citep{ElBadry_et_al_22,Yates2026MNRAS.547ag358Y,Barraza-Jorquera2026A&A...708L..11B}.

The LOPS2 field contains a sample of CVs spanning novalikes, dwarf novae, nova remnants, magnetic systems (intermediate polars and polars), and candidate micronovae. This sample is expected to substantially exceed what has previously been achievable with \tess\ CVZ data, and combined with multi-wavelength (optical-to-X-ray) follow-up will make CVs an excellent complementary-science case for \plato.

\subsection{Low mass X-ray binaries}

\authors{DdeMartino}

\begin{figure}
    \includegraphics[width=\columnwidth]{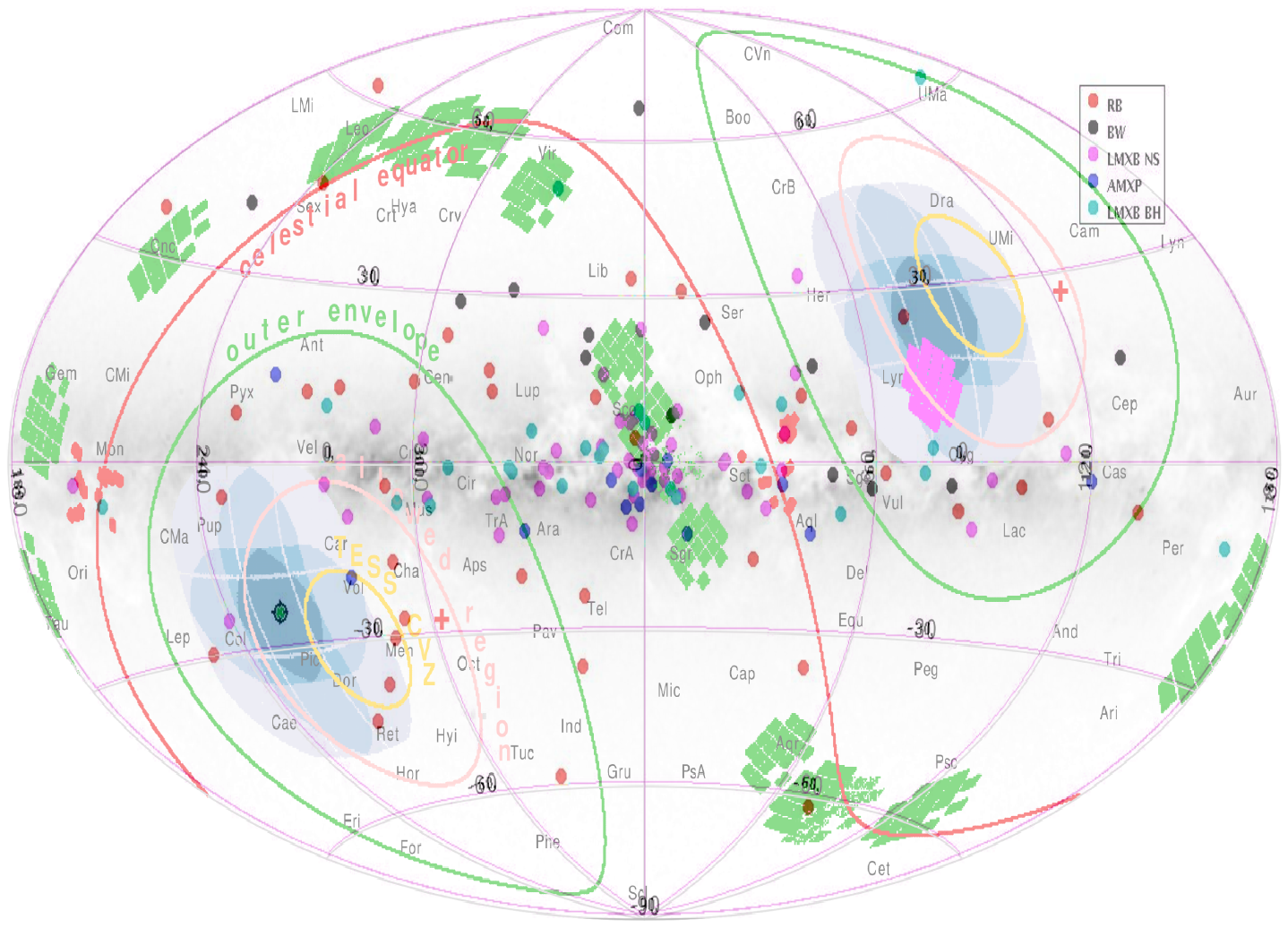}
    \caption{\label{fig:plato_lmxb} All-sky Aitoff projection in galactic coordinates of the \plato\ long pointing fields LOPS2 and LOPN1. Known BH (cyan points) and NS (magenta) LMXBs and accreting MSPs (AMXPs; blue) with optical detection either in outburst or in quiescence are reported. Redback (RB) and black widows (BW) detected by \gaia\ are marked with red and black points.}
\end{figure}

Low-mass X-ray binaries (LMXBs) consist of compact objects (NSs or BHs) in close binaries with low-mass companion stars. They display a wide variety of variability at all wavelengths, from radio to optical up to $\gamma$-rays. State changes from accretion outbursts to deep quiescence signify dramatic variations in the physical conditions  of accretion discs often related to jet launching (see \citealt{2022abn..book.....C} for a review). As of today about 350 LMXBs are known containing either BHs or NSs mainly discovered through high-energy instruments but requiring dedicated follow-up campaigns to fully characterise them \citep{2023A&A...675A.199A, 2024A&A...684A.124F}. In particular the optical domain is crucial to identify the companion star and its physical status as well as the variable accretion disc emission. Monitoring campaigns in the optical have provided important and new aspects of the disc evolution from early rise with precursors to outburst peak as well as the decay morphology including re-flaring (e.g.\ \citealt{2024A&A...692A..16A}) when combined with high energy X-ray/$\gamma$-ray and radio coverage. Such outbursts are generally unpredictable and occur rarely although a few NS LMXBs display outbursts with recurrence of a few years. In this respect \plato\ with its years-long coverage will have a key role in providing first high cadence coverage over quiescence and outburst, allowing us to disentangle the contributions of the companion star and disc irradiation as well as the disc instability mechanism from time lags with respect to the high energy emission. While LOPS2 does not uncover any known galactic BH LMXB, four NS LMXBs are found inside or at the border of LOPS2 (see Fig.~\ref{fig:plato_lmxb}). Three of them are faint during quiescence ($G \sim 20$-21\,mag) but are known to display rare, strong outbursts up to $G \sim 16$-18.5\,mag, within reach of \plato. Interestingly the bursting and eclipsing NS LMXB, UY~Vol, which is in LOPS2, has recently re-emerged from a long 16-yr quiescent period \citep{2024ApJ...977L..17B}, and is known to have several-years long active states, so represents an unique test case to study eclipse and burst activity. The fourth is a bright ($G \sim 16$\,mag) steady X-ray dipper NS LMXB, V395 Car, which is characterised by large amplitude modulation at a period of $\sim$9\,d. The \plato\ 2-yr continuous coverage of these sources will provide the first coverage of short-term and long-term variability of NS LMXBs.

An intriguing class of NS binaries is represented by the so-called spider systems \citep{2013IAUS..291..127R}. They are  millisecond pulsar binaries (MSP) in short ($\leq$  1\,d) orbits and, depending on the companion mass,  are subdivided into ``black widows'' ($\rm \leq 0.1\,M_{\odot}$) and ``redbacks' ($\rm \sim 0.1-0.4\,\,M_{\odot}$). These old NS binaries are believed to be spun-up to very short spin periods during a previous Gyr-long phase of mass accretion from an evolved companion. According to the recycling scenario \citep{1982Natur.300..728A,1982Natur.300..615B} during the accretion phase, MSP binaries were LMXBs and turned into radio and $\gamma$-ray pulsars when mass accretion ceased. The first observational evidence of transitions from a LMXB to a rotation-powered pulsar state was found in the MSP PSR J1023+0038 \citep{2009Sci...324.1411A}. The subsequent detections of state transitions from and/or to a disc state in the M28 globular cluster source IGR\,J1825-2452 \citep{2013Natur.501..517P}, in the Galactic field X-ray source XSS J12270-4859 \citep{2014MNRAS.441.1825B,2014MNRAS.444.3004D} and again in PSR J1023+0038 \citep{2014ApJ...781L...3P} indicate that transitions between accretion-powered and rotation-powered states can occur on timescales much shorter than secular evolution, likely due to changes in the mass transfer rate from the companion star and possibly controlled by the interplay between the pulsar spin-down power and the companion star wind or by its magnetic activity \citep{papitto2021transitional}. These transitional MSP binaries (tMSPs) can linger for years in one or the other state, with  only one system found to undergo an accretion outburst. When in the disc state, tMSPs reach an intermediate luminosity state between full-fledged accretion outburst and rotation-powered states characterised  by extreme peculiar multi-wavelength short-term (seconds to minutes and even hours) variability with low, high and flaring modes \citep{2022ASSL..465..157P}, proposed to be linked to an active rotation-powered pulsar ejecting matter sporadically \citep{2019ApJ...882..104P, 2025ApJ...987L..19B, 2025A&A...694L..19B, 2025MNRAS.539...95K}. While there are only three confirmed tMSPs, new systems are being found through the association of X-ray and $\gamma$-ray sources with optical counterparts displaying typical accretion disc emission lines with a current census of nine candidates \citep{2022ASSL..465..157P,2025ApJ...983..112K}. On the other hand, when in a rotation-powered state, the confirmed systems were found to be redback spiders. Whether all spiders or only the redbacks are tMSPs has still to be established through long-term monitoring campaigns.

In spiders, the interaction of the relativistic pulsar wind with the companion star produces an intra-binary shock, mainly emitting in the X-ray band, where particles are accelerated and evaporate the late-type star \citep{1993ApJ...403..249A}, but also producing eclipses of the radio pulsed emission along the orbit. In the optical band, strong irradiation of the late-type companion is observed in black widows, whilst in redbacks efficient irradiation is not always detected \citep{2019ApJ...872...42S, 2023MNRAS.525.2565T}. The recent discovery of long-term (months-years) variable optical orbital modulations, indicating changes in irradiation and companion star activity (e.g.\ \citep{2019ApJ...872...42S,2020MNRAS.492.5607D}, is intriguing and may suggest systems prone to undergo a state transition.

MSP binaries are growing in number thanks to new generation of radio facilities such as MeerKAT and FAST \citep[e.g.][]{2022A&A...664A..27R, 2024A&A...686A.166P, 2025ApJ...982..117X} as well as to the high energy $\gamma$-ray {\em Fermi}/LAT instrument, which is providing additional and unprecedented MSP discoveries when the pulsars in these binaries are heavily affected by radio eclipses due to intra-binary material \citep{2022ASSL..465...33T, 2023ApJ...958..191S}.

As of today the roster of Galactic confirmed and candidate black widows amounts to 58, while 70 confirmed and candidate redbacks are known\footnote{\url{https://astro.phys.ntnu.no/SpiderCAT/}} \citep{2023MNRAS.525.3963K,2025MNRAS.538..380T,2025ApJ...994....8K}. Long-term monitoring of spiders and tMSPs, both candidates and confirmed, is therefore of utmost importance to catch transitions from one or the other state as well as changes in their variability patterns. \plato's years-long coverage will have a potential role in providing the first high-cadence coverage of these systems. The LOPS2 field (see Fig.~\ref{fig:plato_lmxb}), while not encompassing any confirmed or candidate black widows at a magnitude limit $G \sim 20.5$, covers the location of three redback candidates and two tMSP candidates detected by \gaia\ with $G$ ranging from $\sim$20.2 to 16.4. The high cadence will be crucial to detect the short  mode switches in the tMSPs but also flaring activity in both redbacks and tMSPs.

\subsection{Chemically peculiar mass-transfer products}

A rich zoo of peculiar objects forms when stars with extended convective envelopes, such as AGB stars, interact with a binary companion \citep[e.g.,][and references therein]{M&P2025}. The properties of binary interaction products are essential to understand the interaction history in such systems as well as many physical and chemical processes that concern their progenitors. Prototypical examples of these kinds of objects are barium stars \citep[e.g.,][]{BidelmanKeenan51, Escorza17, Escorza19, Jorissen19}, CH stars \citep[e.g.,][]{Keenan42, Jorissen16} or Carbon-Enhanced Metal-Poor stars polluted with s-process elements \citep[CEMP-s stars; ][]{Jorissen16, Hansen16, ardernarentsen25}. All these families form when an AGB star, which is now a dim WD, pollutes its unevolved companion with material rich in products of AGB nucleosynthesis, i.e.\ products of the slow-neutron-capture process or s-process \citep[e.g.,][]{Kappeler11}. Neither binary evolution models nor nucleosynthesis models fully reproduce the orbital and chemical properties of these chemically peculiar mass-transfer products \citep{Pols03, Izzard10, Cseh2022}, pointing to an important gap in our knowledge about AGB stars and their interactions in binary systems.

While these systems generally have very long orbital periods \citep[see Fig.~9 in][]{Escorza26} and very rarely show eclipses \citep[CI Cygni;][is one of the few s-process polluted stars in an EB, with an orbital period of more than 2~years]{Galan23}, a photometric mission like \plato\ can significantly contribute to this field of research when pulsation timing techniques can be applied (see Sect. \ref{sec:pulsation-timing}). This is because pulsation timing provides the same constraints that RVs do and eliminates the need for long-term binary monitoring from Earth, which is very difficult to get via competitive time. A high-resolution spectroscopic survey targeting the \kepler\ $\delta$~Scuti pulsators for which \citet{murphyetal2018} determined orbits has revealed a handful of newly discovered s-process polluted MS stars (Escorza et al. in prep). Before this survey, fully characterising a new AGB mass-transfer product was very time-consuming, since one needed to monitor the RV variability for years to determine the orbital parameters of a system after confirming its chemical pollution. Now, thanks to missions like \kepler\ and \plato, we can target pulsating binaries with the appropriate orbital parameters and mass-functions and characterise a chemically peculiar mass-transfer product with a single spectrum.

\subsection{Symbiotic binaries}

Symbiotic stars are among the longest-period interacting binaries, consisting of an evolved red giant transferring material to a hot compact companion, most commonly a WD \citep[see, e.g., recent review by][]{2025Galax..13...49M}. With orbital periods typically ranging from a few hundred to several thousand days \citep{2009AcA....59..169G, 2013AcA....63..405G, 2019RNAAS...3...28M, 2019AN....340..598M}, they probe a regime of binary interaction that is complementary to both close PCEBs and wide non-interacting binaries. Their defining characteristic is the coexistence of a cool giant and a hot ionising source, producing composite spectra with contributions from stellar photospheres and nebular emission formed in the circumbinary environment. Mass transfer in symbiotic binaries occurs predominantly via stellar winds \citep{2025A&A...695A..61M, 2025A&A...702A.151B}, although some systems may approach or undergo RLOF or possibly wind RLOF \citep{2007ASPC..372..397M}. The accreted material can power a wide range of phenomena, including stable hydrogen burning on the surface of the WD, thermonuclear nova outbursts, and the formation of collimated jets. These systems have also been proposed as potential progenitors of Type Ia supernovae \citep[see, e.g.,][]{1992ApJ...397L..87M, mikolajewska2011symbiotic, 2019MNRAS.485.5468I} and lithium producers \citep[see, e.g.,][and references therein]{2021MNRAS.505.6121M}.

The photometric variability of symbiotic stars is intrinsically complex and spans a broad range of timescales and amplitudes. It arises from a combination of orbital modulation, pulsations of the red giant (typically semi-regular or Mira-like), long-term changes in the mass-loss rate, and stochastic or quasi-periodic variability associated with accretion processes. This complexity may become more pronounced during or following active phases, when structural changes in the accretion flow and ionised nebula modify the light curves. In \citet{Yardimci26}, long-term photometric monitoring of the prototype binaries AX~Per, CI~Cyg, and Z~And revealed intermediate-timescale periodicities. While the variations in AX~Per and Z~And are broadly consistent with pulsations of the cool giant, the behaviour observed in CI~Cyg suggests that additional structural or ionisation changes within the disc-nebula environment also contribute to the observed modulation. In addition, dust formation episodes in more evolved systems introduce further variability on timescales of years. Disentangling these contributions is essential for constraining the physical properties of the system. A notable fraction of symbiotic stars exhibit eclipses, higher than expected from geometric considerations alone. This is because the eclipsed component is not merely the compact star, but an extended structure comprising its pseudo-photosphere and the densest regions of the surrounding ionised nebula. However, the complexity and variability of this environment make eclipse modelling challenging, as both the shape and timing of eclipses can evolve in response to changes in activity and mass-loss rate \citep[see, e.g.,][]{1998A&A...338..599S, 2001A&A...367..199S, 2022MNRAS.510.1404M}.

One of the key open questions in the field is the true size of the symbiotic star population in the Milky Way. Estimates range from tens of thousands to several hundred thousand systems \citep[e.g.,][]{2006MNRAS.372.1389L,2025A&A...698A.155L}, while only about 300 are currently known \citep[][]{2019ApJS..240...21A,2019RNAAS...3...28M,2019AN....340..598M,merc2026new}, despite extensive searches in large-scale datasets, including \gaia\ and modern photometric and spectroscopic surveys \citep[e.g.,][]{2025ApJ...987..147C,2025MNRAS.542.3097B,2025OJAp....8E.122B,2025MNRAS.543.2292L,2025ApJ...995...14Z,2026MNRAS.546ag105A,2026MNRAS.545f2146M,2026A&A...708A..28C}. A major challenge lies in the identification of so-called accreting-only symbiotic stars, which lack strong optical emission-line signatures and can resemble single red giants at optical and infrared wavelengths. These systems are therefore significantly under-represented in current catalogues, yet may constitute a substantial fraction of the total population \citep[e.g.,][]{2016MNRAS.461L...1M}. They can instead be identified through X-ray emission, ultraviolet excess, or flickering variability associated with accretion discs, most prominently at short wavelengths. Recent work by \citet{2024A&A...683A..84M} has demonstrated that such flickering can also be detected in \tess\ data at longer wavelengths, provided sufficiently high photometric precision. Several of these systems are relatively bright (e.g., Mira, CQ~Dra, BD~Cam), highlighting their observational accessibility. Systematic searches for accretion-related variability among red giants observed by \plato\ will therefore provide a powerful new avenue for uncovering the population of weakly interacting, accreting-only symbiotic binaries.

On the other hand, combining long-term ground-based monitoring with high-cadence space-based photometry is essential for linking long-term binary evolution to rapid accretion-driven variability. Current space-based missions provide discontinuous temporal coverage and/or sparsely sampled data. This results in fragmentation of the dataset and limits the robust characterisation of modulations identified across multiple timescales. By delivering continuous, high-cadence, long-duration observations over extended baselines, PLATO will significantly reduce seasonal or window-function gaps.

Another possibility for exploration of the accreting-only population presents itself through spectroscopic detection of accretion-induced weak H$\alpha$ emission, which is enabled by large-scale spectroscopic surveys of the sky such as GALAH \citep{2015MNRAS.449.2604D}, WEAVE \citep{2024MNRAS.530.2688J}, and 4MOST \citep{deJong2019,Walcher2019}. \cite{2021MNRAS.505.6121M} have shown that varying levels of H$\alpha$ emission can be efficiently detected in GALAH spectra ($R \sim 28\,000$), which, combined with extensive follow-up and confirmation yielded twice the previously known number of such systems. A similar approach with added synergies will be facilitated by observing common targets as agreed between \plato\ and 4MOST.

\subsection{Black hole binaries}

BH binaries are among the most important interacting binary systems because they provide direct observational constraints on stellar-mass BH formation, compact-object accretion and the evolutionary pathways linking massive binaries to gravitational-wave sources. Depending on the evolutionary stage of the donor star, these systems are observed either as persistent or transient X-ray binaries powered by RLOF or stellar winds, or as dormant binaries in which the BH is detected only through its gravitational influence on a non-degenerate companion. Their physical properties provide fundamental constraints on supernova explosions, common-envelope evolution, natal kicks, angular momentum evolution and the final stages of massive binary evolution \citep{Narayan2005,Remillard2006,Kotko2024,Iorio2024}. Most interacting stellar-mass BH binaries are observed as LMXBs, in which mass transfer from a low-mass donor powers the observed X-ray emission and provides an opportunity to investigate both compact-object accretion and binary evolution.

Recent observational advances have substantially changed our understanding of BH binaries. While X-ray observations continue to reveal the physics of accretion and state transitions in interacting systems, precise astrometry from \gaia\ and large spectroscopic surveys have opened a new observational window for discovering dormant BH companions that remain undetectable at high energies \citep{ElBadry2023a,GaiaCollaboration2024,MuellerHorn2026}. At the same time, detailed modelling of ellipsoidal light variations has become one of the principal methods for determining orbital inclination and dynamical BH masses in quiescent systems \citep{Orosz1997,Orosz2001}. These complementary observational approaches have considerably expanded the known population of BH binaries and have demonstrated the importance of combining photometric, spectroscopic and astrometric observations to obtain a consistent picture of their evolution. Long-term high-precision optical monitoring is also expected to provide valuable constraints on the secular behaviour of transient BH X-ray binaries during quiescence, offering new opportunities to investigate variability preceding or following accretion outbursts and to characterise long-term donor-star activity.

Despite this progress, several fundamental questions remain unresolved. The formation efficiency of BH binaries, the role of common-envelope evolution, the distribution of BH masses, and the origin of wide dormant systems are still actively debated \citep{Iorio2024,Kotko2024,Nagarajan2025}. Moreover, photometric analyses of quiescent systems remain vulnerable to starspots and rotational variability, as well as variable accretion-disc light, irradiation and third-light contamination, all of which can mimic, dilute or distort the ellipsoidal modulation used to infer orbital inclination and BH mass \citep{Cantrell2010,Nagarajan2023}. These effects introduce systematic uncertainties into the determination of orbital inclination, component masses and evolutionary status, particularly when only short photometric time series are available. Consequently, obtaining long-duration, homogeneous and ultra-stable photometry has become increasingly important for separating intrinsic stellar variability from genuine orbital signatures.

\plato\ can contribute to these problems through its long uninterrupted observing baseline and high photometric stability. These capabilities will enable precise measurements of orbital modulation, secular variability and long-term changes in donor-star activity that are difficult to obtain with previous space missions. Such observations will improve the modelling of ellipsoidal light curves, facilitate the identification and characterisation of magnetic activity and starspot evolution, and provide more robust orbital parameters for known systems. Combined with \gaia\ astrometry and ground-based spectroscopy, \plato\ photometry will significantly strengthen the determination of orbital inclinations, component masses and evolutionary properties, while helping to distinguish genuine dormant BH systems from photometric false positives \citep{Nagarajan2023,VanDaele2026}.

\plato\ will therefore provide an important observational data set for future studies of stellar-mass BH binaries. These homogeneous observations, combined with \gaia\ astrometry, ground-based spectroscopy and future high-energy surveys, will provide a valuable long-baseline photometric contribution to multi-wavelength studies of interacting and dormant BH binaries, strengthening the observational constraints on binary-evolution models and on pathways leading to compact-object mergers \citep{Barack2019,Cokluk2024,Ozbakir2025,Singh2026}.


\section{Conclusions}
\label{sec:conc}

\authors{JSouthworth}

This work has showcased the enormous variety of scientific goals which can be addressed via binary and multiple stars. Observations of these objects date back millennia, were instrumental in establishing the nature of the evolution of stars, remain important calibrators of theoretical stellar models, and have recently become of even greater value due to the extraordinary new datasets from successive space missions (\corot, \kepler, K2, TESS). The combination of asteroseismology and binarity holds exceptional potential for future advances.

Of similarly great importance is the ability of binary evolutionary processes to manufacture objects which single-star evolution cannot. The list of these includes common-envelope objects, post-common-envelope binaries, cataclysmic variables, X-ray binaries and symbiotics, black-hole binaries, low-mass white dwarfs, subdwarf B-stars, barium stars and other chemically-peculiar objects caused by  mass transfer and loss, short gamma-ray bursts, and gravitational wave events. Five Nobel Prizes for Physics have been awarded for work in astrophysics related to binary stars, which is additionally impressive because no Nobel Prizes were awarded in the area of astrophysics prior to 1974.

The \plato\ mission will transform multiple-star astrophysics due to the new data it will obtain: it is well known that observations covering a new part of parameter space almost inevitably lead to important and unexpected discoveries \citep[e.g.][]{1996dhws.book.....S}. We look forward to finding out what these discoveries will be.


\backmatter

\bmhead{Acknowledgements}

JS, AMoharana and PFLM acknowledge support from STFC under grant number ST/Y002563/1.
OB acknowledges the support by T\"UB{\.I}TAK with the project numbered 122F358 and B{\.I}DEB 2219 Post-Doctoral Research Fellowship Program with the project number 1059B192501422.
PGB acknowledges support by the Spanish Ministry of Science and Innovation with the \textit{Ram{\'o}n\,y\,Cajal} fellowship number RYC-2021-033137-I and the number MRR4032204. 
PGB, RAG and JM acknowledge support from the Spanish Agencia Estatal de Investigación (AEI) with the grant no. PID2023-146453NB-100 (\textit{PLAtoSOnG}).
PGB, HJD and JM acknowledge financial support from AEI through the Severo Ochoa Centre of Excellence accreditation awarded to the Instituto de Astrofísica de Canarias, grant CEX2025-001609-S, funded DMB gratefully acknowledges UK Research and Innovation (UKRI) in the form of a Frontier Research grant under the UK government's ERC Horizon Europe funding guarantee (SYMPHONY; PI Bowman; grant number: EP/Y031059/1), and a Royal Society University Research Fellowship (PI Bowman; grant number: URF{\textbackslash}R1{\textbackslash}231631).
LB gratefully acknowledges support from the European Research Council (ERC) under the Horizon Europe
programme (Calcifer; PI Bugnet; Starting Grant agreement N$^\circ$101165631).\footnotemark[15]
ASC acknowledges support from the Georgia State University Second Century Initiative (2CI) fellowship.
DBdeF acknowledges institutional support from the Federal University of Cear\'a (UFC). The research activities of the STELLAR TEAM at UFC are supported by Brazilian funding agencies. DBdeF also thanks M.Sc. student Lumenna da Silva Siqueira for valuable discussions on the role of binary stars in planetary transits.
This project has received funding from the HUN-REN Hungarian Research Network and ESA PRODEX Experiment through Agreements No. 4000137122 and No. 4000149203.  
AE received support from a fellowship from the ``La Caixa'' Foundation (ID 100010434) with fellowship code LCF/BQ/PI23/11970031.
AG acknowledges support from the Agencia Nacional de Investigaci\'on y Desarrollo (ANID) through FONDECYT Regular grant 1241073.
RAG acknowledges financial support from the Centre national d'\'etudes spatiales (CNES), France (ROR: \url{https://ror.org/04h1h0y33}), within the framework of the \plato\ space mission.
KGH is supported by the Polish National Science Center through grant no. 2023/49/B/ST9/01671.
KK acknowledges support from COST Action CA22133 (PLANETS - Planetary sub-systems: a multi-disciplinary approach to looking for signs of life).
KK acknowledges the support by T\"UB{\.I}TAK with the projects numbered 126F321 and 126F323.
ACK acknowledges the financial support of UK Science and Technology Facilities Council (STFC) and the Faculty of Natural Sciences, Keele University in the form of a PhD studentship.
The research of JM was supported by the Czech Science Foundation (GACR) project no. 24-10608O.
AMiszuda has been supported by the Polish National Science Center grant no. 2023/50/A/ST9/00144.
by MICIU/AEI/10.13039/501100011033. HJD also acknowledges support from AEI through grant PID2023-149439NB-C41.
VBK is grateful for financial support from NASA grant 80NSSC22K0747. MSC acknowledges the support by Funda\c{c}\~ao para a Ci\^encia e Tecnologia FCT-MCTES, Portugal, through national funds by these grants: DOI: 10.54499/UIDB/04434/2020; DOI: 10.54499/UIDP/04434/2020 and the contract with reference CEECIND/02619/2017.
GL acknowledges the support of the Australian Research Council through the DECRA project DE250100773.
DdM acknowledges support from PLATO ASI-INAF agreement no. 2026-30-HH.0 ``PLATO: preparation for the launch and phase E'' and INAF AF2025.
SJM was supported by the Australian Research Council through Future Fellowship FT210100485.
ARM acknowledges support by the Spanish MINECO grant PID2023-148661NB-I00 and by the AGAUR/Generalitat de Catalunya grant SGR-386/2021.
GNP acknowledges support provided by the Polish National Science Center through grant nos.\ 2023/49/B/ST9/01671 and 2024/53/N/ST9/03885.
KP acknowledges support from the European Research Council (ERC) under grant agreement 101170037 (ERC-CoG Evaporator).\footnotemark[15]
JCS and AGH acknowledge support from project PID2023-149439NB-C43 funded by MICIU/AEI/10.13039/501100011033 and ERDF/EU.
NZR acknowledges support from the NASA Hubble Fellowship grant HST-HF2-51589.001-A awarded by the Space Telescope Science Institute, which is operated by the Association of Universities for Research in Astronomy, Inc., for NASA, under contract NAS5-26555.
RSz acknowledges the support from Lend\"ulet resaerch grant of the Hungarian Academy of Sciences project No. LP2025-14/2025, the NKFIH SNN-147362 grant and the KKP-137523 `SeismoLab’ \'Elvonal grant of the Hungarian Research, Development and Innovation Office (NKFIH). This research was supported by the International Space Science Institute (ISSI) in Bern/Beijing through ISSI/ISSI-BJ International Team project ID \#24-603 - “EXPANDING Universe” (EXploiting Precision AstroNomical Distance INdicators in the \gaia\ Universe).
GT acknowledges financial support of the Slovenian Research Agency (research core funding No. P1-0188) and the European Space Agency (Prodex Experiment Arrangement No. 4000143450).

For the purposes of open access, the authors have applied a Creative Commons Attribution (CC-BY) licence to any Accepted Author Manuscript version arising from this submission. 

\footnotetext[15]{Views and opinions expressed are however those of the author(s) only and do not necessarily reflect those of the European Union or the European Research Council Executive Agency. Neither the European Union nor the granting authority can be held responsible for them.}

\section*{Declarations}

\subsection*{Funding}

Sources of funding are given in the Acknowledgements above.

\subsection*{Conflict of interest/Competing interests}

None known.

\subsection*{Ethics approval and consent to participate}

Not applicable.

\subsection*{Consent for publication}

Not applicable.

\subsection*{Data availability}

Not applicable.

\subsection*{Materials availability}

Not applicable.

\subsection*{Code availability}

Not applicable.

\subsection*{Author contributions}

JS conceived and oversaw the creation of this document. All authors contributed text, ideas, discussions and/or references to the document.

\bibliography{MSWG_white_paper}


\end{document}